\documentclass[10pt, fleqn]{article}
\usepackage[paperwidth=576bp,paperheight=826bp,textwidth=380bp,textheight=600bp,top=76bp,centering,footskip=18bp]{geometry}
\usepackage[utf8]{inputenc}
\usepackage{amsthm}
\usepackage{amsmath}
\usepackage{amssymb}
\usepackage{amsfonts}
\usepackage{graphicx}
\usepackage{float}
\usepackage{eucal}
\usepackage{verbatim}
\usepackage{newtxtext}
\usepackage{enumerate}
\usepackage[shortlabels]{enumitem}
\usepackage{tikz}
\usetikzlibrary{arrows.meta}
\usepackage[font=small,labelfont=bf]{caption}
\usepackage{subcaption}
\usepackage{mathtools}
\usepackage{array}
\usepackage{thmtools}
\usepackage{thm-restate}
\usepackage{setspace}
\usepackage{hyperref}
\hypersetup{hidelinks,hypertexnames=false,
  pdftitle={Information Acquisition in Coordination Games with Heterogeneous Players},
  pdfauthor={Omer Edhan and Alessia Isopi}}
\usepackage{cleveref}
\usepackage{natbib}
\DeclareMathOperator{\Var}{Var}
\DeclareMathOperator{\Cov}{Cov}
\DeclareMathOperator{\argmin}{argmin}

\newcommand{\E}{\mathbb{E}}
\newcommand{\R}{\mathbb{R}}

\newcommand{\D}{\Delta}
\newcommand{\calI}{\mathcal I}

\newcommand{\dd}{\,\mathrm{d}}

\numberwithin{equation}{section}
\newtheorem{theorem}{Theorem}
\newtheorem{proposition}[theorem]{Proposition}

\theoremstyle{remark}

\begin{document}

\title{Information Acquisition in Coordination Games with Heterogeneous Players}

\author{Omer Edhan\thanks{Corresponding author.
University of Manchester, Department of Economics,
School of Social Sciences, Arthur Lewis Building 2.016,
Manchester M13 9PL, UK. Email:
\texttt{omeredhan.idan@manchester.ac.uk}}
\hspace{3pt} and
Alessia Isopi\thanks{University of Manchester,
Department of Economics, School of Social Sciences, Arthur Lewis Building,
Manchester M13 9PL, UK. Email:
\texttt{alessia.isopi@manchester.ac.uk}}}

\date{First Draft: March 2025\\ This Draft: November 2026}

\maketitle

\begin{abstract}
We study information acquisition in coordination games with heterogeneous convex attention costs. Players acquire information from multiple public sources, and their observations contain both common and private noise. When strategies respect the symmetry of the information structure, equilibrium exists, is unique and linear, and minimises aggregate loss. A stronger desire to coordinate can lead players to consult more sources, become more specialised and take less similar actions. We characterise when specialisation survives arbitrarily strong coordination. The same source can provide more public information to some groups than to others, and stronger coordination can bring groups' beliefs closer together or further apart without changing how differently they respond to news. We show that standardising how players use information can increase expenditure without improving agreement or accuracy. We quantify the value of specialisation, establish how it can be bounded from observed decisions, and examine the consequences of interventions in attention costs.
\end{abstract}



\makeatletter
\def\ps@headings{%
  \def\@oddhead{}%
  \def\@evenhead{}%
  \def\@oddfoot{\hfil\thepage\hfil}%
  \def\@evenfoot{\hfil\thepage\hfil}%
}
\pagestyle{headings}
\makeatother

\section{Introduction}

A bond fund understands a change in central-bank guidance almost
immediately; a commercial bank takes longer to work out its implications
but reads surveys of firms' orders more easily. Both institutions wish
to assess the same macroeconomic state and act in line with the market,
since the value of their positions depends on how others respond.
Their common objectives draw them towards shared sources; their
different expertise draws them towards different ones. How do these
two forces shape the acquisition and use of information, and what
do institutions gain from using information differently?

\citet{MyattWallace2012} study the first of these forces. When a source
is equally costly to read for everyone, reading what others read helps
players anticipate each other's decisions. With a common linear price
of attention, stronger coordination concentrates information use on
the clearest sources. But what is easy for one player to read may be
difficult for another. Once players differ in expertise, we must
distinguish the information on which they collectively rely from
the differences in how they use it.

We ask three related questions. First, how do players with different
expertise divide their attention and reliance across sources?
Second, does a stronger desire to coordinate bring their portfolios,
decisions and beliefs closer together, and does informational
specialisation survive arbitrarily strong coordination?
Finally, what is it worth to players to use information differently
rather than adopt a common portfolio, as under a shared forecasting
model, and can we measure this value from their decisions?

We retain the information structure of \citet{MyattWallace2012}.
Players learn about an unknown state from several sources.
Each source conveys a message that may itself be inaccurate
(\emph{sender noise}), and each player may misread that message
(\emph{receiver noise}). Spending more on attention improves the
reading but does nothing to correct the original message.
Myatt and Wallace distinguish these two properties of a source,
its accuracy and its clarity. We allow the price of attention to vary
across players and sources. Under linear costs, a source's clarity
and a player's price of attention together determine its
\emph{effective cost} for that player.

This distinction reveals how coordination and expertise interact.
If a central-bank forecast proves wrong and everyone responds to
it in the same way, everyone makes a mistake, but they still agree.
If the bond fund responds more strongly than the bank, the mistake
also drives their decisions apart. We call the first component of
decision error collective error and measure the second by exposure
dispersion. Players also make independent mistakes in reading the
sources, which they can reduce by paying more attention.
Stronger coordination discounts collective error alone.
It makes shared mistakes less costly without making differences
in exposure any less costly.

These incentives give the game a useful property: equilibrium
minimises the players' aggregate loss. We express this loss as a
potential over information portfolios. With a diffuse prior and
general convex attention costs, the potential characterises the
unique equilibrium with finite aggregate conditional expected loss
in the class of translation-equivariant strategies. Equilibrium
decision rules are linear. The potential also measures the cost
of departing from equilibrium, distinguishing changes in what
players collectively rely on from changes in how their reliance
differs. This distinction underlies our analysis of information
acquisition, coordination and the value of specialisation.

Under linear costs, a player has two reasons to rely on a source:
it is inexpensive to read, or others rely on it. The commercial
bank may therefore give considerable weight to central-bank guidance
despite its comparative disadvantage in reading it. Improving the
bond fund's ability to understand that guidance also changes the
bank's incentive to use it. When players use different sets of
sources, such indirect effects can reverse the direction of another
player's response. A proportional reduction in all effective
acquisition costs, by contrast, weakly expands the set of sources
each player acquires.

How much players rely on a source and how carefully they read it
are distinct choices. Adding the same amount to all of a player's
effective costs, holding source characteristics fixed, leaves her
portfolio unchanged but induces less precise readings. Central-bank
guidance may therefore provide a common reference point for bond
funds, which understand it well, while generating much less
correlated readings among commercial banks or between the two
groups. Publicity, the correlation between players' observations
conditional on the fundamental, is thus a property not only of
the source but also of the players observing it.

Does stronger coordination reduce specialisation? With linear costs,
as long as all players continue to use the same set of sources,
they adjust their portfolios by the same amount towards sources
that are relatively inexpensive for the population as a whole.
The bond fund and the bank change what they collectively rely on
without changing the differences in their reliance.
Specialisation remains unchanged.

Things change when some players already rely exclusively on their
preferred source. Consider a small group of commercial banks
specialising in surveys of firms' orders, while the rest of the
market has a comparative advantage in reading central-bank guidance.
If the majority's comparative advantage is sufficiently strong,
stronger coordination draws both groups towards central-bank guidance.
But the pull is too weak to induce the banks to diversify away from
their preferred source. Only the majority adjusts, and the two groups
respond increasingly differently to the same news. Coordination then
produces informational polarisation.

Even an arbitrarily strong desire to coordinate need not eliminate
specialisation. With general convex attention costs, players converge
to a common portfolio if and only if the same portfolio minimises the
combined cost of attention and misreading for almost every player.
Otherwise, near a common choice, a player can save on these costs
at first order by leaning towards the sources she reads well, while
the resulting exposure dispersion costs only at second order.
With linear costs and finitely many groups, specialisation disappears
in the limit precisely when at least one source is cheapest for
everyone. Differences in the ranking of secondary sources alone
are not enough to sustain it.

A stronger desire to agree does not necessarily make decisions more
alike. In general, players accept more collective error in exchange
for a lower combined cost of disagreement and attention.
Under linear costs and a fixed common set of sources, disagreement
weakly falls and fundamental mean-square error weakly rises, as in
the homogeneous benchmark of \citet{MyattWallace2012}.
But when players use different sets of sources, growing differences
in their responses to common errors can outweigh the reduction in
independent misreading. Disagreement can then rise.

Nor do decisions necessarily reveal how beliefs change.
Players choose their actions partly to match others, but their
beliefs depend on how precisely they read the sources.
On a fixed common support under linear costs, stronger coordination
shifts every group's posterior weight towards relatively inexpensive
sources in the aggregate. Belief accuracy weakly deteriorates on
average, although some groups may learn more accurately.
Groups can also become more or less divided in their responses
to the same news while the differences in their decision weights
remain unchanged. A common direction of adjustment need not bring
opinions closer together.

What, then, is the value of specialisation? We compare equilibrium
with the best common portfolio, allowing players to choose how
carefully to read each source under either arrangement.
The loss from requiring common weights is at least the equilibrium
dispersion in exposure to sender noise. With linear costs and a
common support, it is exactly that amount, and the best common
portfolio is the original population-average portfolio.

The reason is instructive. Requiring the bond fund and the bank
to use the same weights eliminates systematic differences in how
they respond to mistakes in the sources. But it also forces them
to rely more heavily on information they find relatively costly
to read. Under linear costs and a common support, the resulting
increase in independent misreading exactly offsets the reduction
in exposure dispersion. Decisions become neither closer nor more
accurate, yet the players spend more on information. More generally,
when attention costs are homogeneous of a common degree of at
least one, common weights can improve agreement only at the
expense of fundamental accuracy.

Different interventions in the cost of reading information also
have different consequences. Narrowing differences in expertise
and reducing all attention prices can reduce specialisation by
the same proportion when all players use every source, yet affect
what players collectively rely on, how accurately they decide
and how much they spend in different ways.
Less polarisation is not, by itself, evidence of a better
information economy.

Finally, the value of specialisation can be bounded using decisions
rather than attention data. Two bond funds with the same information
portfolio disagree because each misreads the sources in her own way.
A bond fund and a commercial bank also disagree because they respond
differently to the same errors in the sources. When misreading is
independent, excess between-group variation separates systematic
differences in exposure from independent misreading. With known
group masses, it identifies exposure dispersion from conditional
action moments if the observed groups capture all differences in
portfolios, and otherwise provides a lower bound. Under the conditions
for equality in our welfare result, full identification of exposure
dispersion also identifies the value of specialisation in units of
normalised aggregate loss.

\subsection{Related literature}

\emph{Information acquisition and publicity.}
The beauty-contest framework with costly attention distinguishes
source accuracy from clarity
\citep{DewanMyatt2008,MyattWallace2012}.
Coordination encourages players to acquire information others
acquire \citep{HellwigVeldkamp2009}, and
\citet{BanerjeeQuZhao2022} provide experimental evidence on the
role of clarity. Differences in information use can arise from
strategic interactions in networks
\citep{MyattWallace2019,Leister2020,Fan2026},
leadership \citep{DewanMyatt2008},
competition for attention \citep{GalpertiTrevino2020,PeregoYuksel2022}
or portfolio choice \citep{VanNieuwerburghVeldkamp2010}.
\citet{QuWilliamsZhaoKwasnica2025} show that sophisticated players
may forgo information to coordinate with players who cannot
understand it. Our players have the same coordination incentives,
but differ in which sources they find easy to read.
These comparative advantages can sustain or intensify specialisation.
Our fixed menu of Gaussian sources complements models of flexible
information acquisition surveyed by
\citet{MackowiakMatejkaWiederholt2023}
and the analysis of belief polarisation through information choice
in \citet{NimarkSundaresan2019}.

\emph{Coordination and welfare.}
\citet{MyattWallace2012} note the efficiency of equilibrium in their
symmetric attention game, and \citet{Pavan2025} identifies its
potential. We use a potential over heterogeneous portfolios to
distinguish the cost of changing collective reliance on information
from the cost of changing relative reliance.
This builds on potential games
\citep{MondererShapley1996,Ui2009}
and relates to work on the efficiency of information acquisition
and use
\citep{AngeletosPavan2007,ColomboFemminisPavan2014,HebertLaO2023}.
Our welfare criterion reflects the players' own objectives;
accuracy alone, as in the contest of \citet{MorrisShin2002},
constitutes a different policy objective.

\emph{Specialisation in organisations.}
Team theory studies efficient decisions by players with common
goals and dispersed information
\citep{Radner1962,MarschakRadner1972}.
\citet{Prat1996} relates the value of shared knowledge to
complementarities in actions. Our players' actions are complementary,
yet their different expertise makes diversified use of common sources
valuable. This connects our analysis to the gains from specialised
processing \citep{BoltonDewatripont1994}, the organisation of
communication and decision authority
\citep{CremerGaricanoPrat2007,Garicano2000,Habermacher2025},
and the trade-off between coordination and local adaptation
\citep{DesseinSantos2006,AlonsoDesseinMatouschek2008,DesseinGaleottiSantos2016}.
We quantify what organisations lose when their members must attach
the same weights to information they process at different costs.

\emph{Information processing and measurement.}
Financial market participants interpret common news differently
\citep{KandelPearson1995,HarrisRaviv1993}, and forecast dispersion
is often used to measure differences of opinion
\citep{DietherMalloyScherbina2002}.
Such dispersion may reflect both systematic differences in
exposure and independent mistakes in reading information.
Separating the two allows us to connect observed decisions to
the value of specialisation. Evidence on the cost of processing
firm disclosures and central-bank messages motivates our assumption
that reading costs depend on both the source and the player
\citep{BlankespoorDeHaanMarinovic2020,BholatEtAl2019}.
Our analysis also relates to the design of central-bank communication
\citep{MyattWallace2014} and the effects of cheaper information
on expectation dispersion \citep{FusterEtAl2022}.

Section~\ref{sec:model} characterises equilibrium.
Section~\ref{sec:groups} studies information acquisition and use,
and Section~\ref{subsec:publicity} examines endogenous publicity.
Sections~\ref{sec:actions} and~\ref{subsec:polarisation}
study actions, beliefs and informational polarisation.
Section~\ref{sec:value} evaluates and measures the value of
specialisation.
Section~\ref{sec:conclusion} concludes.

\section{Model and equilibrium}\label{sec:model}\label{sec:reduction}\label{sec:generalcosts}

Our players share objectives, coordination incentives and available sources, but
differ in how costly they find each source to read. Otherwise we retain the game
and information structure of \citet{MyattWallace2012}.

\paragraph{Notation.}
We use $P$ for potentials, $J$ for value functions and $L$ for losses.
Subscripts identify sources, groups and players, in that order; superscripts
identify components, benchmarks, coordination levels or, with an asterisk, optima.
A quantity varied in a comparative-statics exercise enters as an argument.
A bar denotes a population average, a tilde a deviation from it, a prime a
second object of the same kind, and $\delta$ the change between two states.

\subsection{Players and payoffs}

There is a unit mass of players indexed by $\ell\in[0,1]$, equipped with
Lebesgue measure. Players share an unknown fundamental $\theta\in\R$ and a
diffuse prior over it (Appendix~\ref{app:proofs} states the convention).
Each player simultaneously chooses, ex ante, an attention vector
$z_\ell\in\R_+^n$ and a rule mapping her resulting observations into an action
$a_\ell\in\R$. Let $\bar a=\int_0^1 a_\ell\dd\ell$ denote the population
action. Player $\ell$'s payoff is
\begin{equation}
        u_\ell
        =
        \bar u
        -(1-\gamma)(a_\ell-\theta)^2
        -\gamma(a_\ell-\bar a)^2
        -C_\ell(z_\ell),
        \qquad \gamma\in[0,1).
        \label{eq:payoff}
\end{equation}
As in a beauty contest, a player wants to get the fundamental right and to
agree with others. The coordination motive $\gamma$ measures the weight on
agreement. Raising it reduces the weight on accuracy, $1-\gamma$, rather
than increasing the weight on disagreement while holding accuracy fixed.
Attention cost $C_\ell(z_\ell)$ has unit weight and $\bar u$ is constant.
With a diffuse prior a player needs at least one source to decide with finite
expected loss.

\paragraph{Information sources.}
There are $n$ sources. Source $i$ produces
\[
        \bar x_i=\theta+\eta_i,
        \qquad \eta_i\sim \mathcal N(0,\kappa_i^2),
        \qquad \kappa_i>0,
\]
where $\eta_i$ is sender noise and $1/\kappa_i^2$ is the source's accuracy.
Sender noise is independent across sources and independent of $\theta$.
Player $\ell$ observes
\begin{equation}
        x_{i\ell}=\bar x_i+\varepsilon_{i\ell}
        =\theta+\eta_i+\varepsilon_{i\ell},
        \label{eq:obs}
\end{equation}
where the receiver noise satisfies, for $z_{i\ell}>0$,
\[
        \varepsilon_{i\ell}\sim
        \mathcal N\!\left(0,\frac{\xi_i^2}{z_{i\ell}}\right),
        \qquad \xi_i>0,
\]
and $z_{i\ell}=0$ means that player $\ell$ does not observe source $i$.
Receiver noise is independent across players and sources and independent of
sender noise and $\theta$; it aggregates exactly, so in linear action rules it
averages out of the population action.\footnote{On the Lebesgue unit interval a jointly
measurable process of essentially pairwise independent errors is essentially constant,
so integrals of random action profiles are taken on a Fubini extension of the player
space. \citet{Sun2006} proves the exact law of large numbers there, and
\citet{SunZhang2009} show that the player space can be chosen to extend the Lebesgue
unit interval. Appendix~\ref{app:proofs} states the aggregation conventions.}
A player can read a forecast more carefully but cannot correct the forecast
itself. Attention reduces receiver noise, not sender noise; $1/\xi_i^2$
is the source's clarity, as in \citet{MyattWallace2012}.
Conditional on $\theta$, the variance of $x_{i\ell}$ is
$\kappa_i^2+\xi_i^2/z_{i\ell}$ and the covariance of two distinct players'
observations of source $i$ is $\kappa_i^2$. Their correlation measures the
source's publicity between these players. The more carefully either reads,
the more alike their readings become in this sense.

\paragraph{The cost of attention.}
A player's expertise, language or familiarity with a source determines what
it costs her to read it. Her cost function $C_\ell:\R_+^n\to[0,+\infty]$
satisfies $C_\ell(0)=0$ and is nondecreasing, convex (marginal costs do not
fall), coercive (bounded expenditure bounds attention), and lower
semicontinuous. Almost every player can observe every source at finite cost.
We allow hard resource constraints. Linear costs (Section~\ref{sec:linear})
and fixed attention budgets are special cases. The proof of
Proposition~\ref{prop:interiorneutrality} gives a budget implementation example.
Appendix~\ref{app:proofs} states the measurability conditions and assumes that
some feasible profile has finite aggregate loss.

\paragraph{Action rules.}
Under the diffuse prior we consider translation-equivariant rules: if $x_\ell$
denotes the vector of observations on the sources the player actually observes,
then for every $b\in\R$,
\begin{equation}
 a_\ell(x_\ell+b\mathbf 1)=a_\ell(x_\ell)+b.
 \label{eq:translationequivariance}
\end{equation}
With no reference level in the diffuse prior, shifting the fundamental and all
actions together leaves losses unchanged. Equivariance captures this symmetry
while leaving players free to process differences between observations. We require finite aggregate conditional expected loss at equilibrium,
which for equivariant rules is independent of $\theta$.

We use equivariance throughout. Theorem~\ref{thm:generalcost} establishes linearity
within this class; its proof also treats bounded deviations and constructs nonlinear
equilibria outside both classes with finite aggregate conditional expected loss at every
fundamental. With common costs we recover the linear strategy formulation of
\citet{MyattWallace2012}.

\subsection{Information portfolios}

A player wants to know what others will do as well as what the fundamental is.
Her best action averages these two forecasts with weights $\gamma$ and
$1-\gamma$, respectively. She therefore needs to understand the messages
others rely on, including the mistakes those messages contain. Given a
population portfolio $\bar w\in\D$, her optimal action is linear in her
observations (see the proof of Theorem~\ref{thm:generalcost}):
\begin{equation}
        a_\ell=\sum_{i=1}^n w_{i\ell}x_{i\ell},
        \qquad w_\ell\in\D,
        \qquad
        \D=\left\{w\in\R_+^n:\sum_iw_i=1\right\}.
        \label{eq:linearactindividual}
\end{equation}
Translation equivariance requires the weights of a linear rule to sum to one;
the Bayesian best response to a population portfolio also has nonnegative weights.
Unobserved sources receive zero weight. We call $w_\ell$ her \emph{information portfolio} and
$w_{i\ell}$ her weight on source $i$.

The weights measure how strongly each source influences a player's decision,
whereas attention measures the resources she devotes to reading it.
Write $\bar w_i=\int_0^1w_{i\ell}\dd\ell$; we call $\bar w$ the
\emph{population portfolio}. Since receiver noise averages out,
$\bar a=\theta+\sum_i\bar w_i\eta_i$, so $\bar w_i$ is the population's
exposure to the sender noise of source $i$.

Once a player knows how much she wants to rely on each source, how carefully
should she read it? Her \emph{implementation loss} is the smallest combined
cost of attention and misreading for that portfolio:
\begin{equation}
        J_\ell(w_\ell)
        =\min_{z_\ell\geq0}
        \left\{
        \sum_{i=1}^n w_{i\ell}^2\frac{\xi_i^2}{z_{i\ell}}
        +C_\ell(z_\ell)
        \right\},
        \label{eq:Phi}
\end{equation}
where $0^2/0=0$ and $w^2/0=+\infty$ for $w\neq0$. The first term is the loss
from receiver noise, which falls with attention; the second is the cost of that
attention. Since $C_\ell$ is convex, $J_\ell$ is convex and the minimum is
attained (Appendix~\ref{app:proofs}).

Write $\|y\|_\kappa^2=\sum_i\kappa_i^2y_i^2$. Taking the population portfolio
$\bar w\in\D$ as given, a player's expected loss from a portfolio $w_\ell\in\D$, with
attention chosen optimally, is
\begin{equation}
 L_\ell(w_\ell;\bar w)=(1-\gamma)\|w_\ell\|_\kappa^2+\gamma\|w_\ell-\bar w\|_\kappa^2
               +J_\ell(w_\ell).
 \label{eq:generalQ}
\end{equation}
The player bears sender noise because it leads her away from the fundamental,
and because she may respond to it differently from others. The first two terms
price these losses separately. Misreading affects both motives; its cost, together
with attention expenditure, is included in $J_\ell$.

\subsection{Equilibrium}\label{subsec:equilibrium}
Let $\mathcal W$ be the set of measurable profiles $w$ with $w_\ell\in\D$
almost everywhere, identifying profiles that agree almost everywhere. A tilde denotes
a deviation from the population average: $\tilde w_\ell=w_\ell-\bar w$ for a player
and $\tilde w_g=w_g-\bar w$ for a group. For any square-integrable profile $y$ write
$\|y\|_{L^2_\kappa}^2=\int_0^1\|y_\ell\|_\kappa^2\dd\ell$.
Let $L^c$ denote collective error and $L^e$ exposure dispersion:
\begin{equation}
 L^c(w)=\|\bar w\|_\kappa^2,\qquad
 L^e(w)=\|\tilde w\|_{L^2_\kappa}^2.
 \label{eq:exposurecomponents}
\end{equation}
If the whole market relies on an inaccurate forecast, its decisions may be
wrong together: $L^c$ measures the variance of the population action's error.
If banks and funds rely on that forecast to different degrees, the same mistake
also drives their decisions apart: $L^e$ measures these systematic differences,
even when expected actions coincide. Write
$\bar J(w)=\int_0^1 J_\ell(w_\ell)\dd\ell$ for the aggregate implementation loss.
Averaging \eqref{eq:generalQ} over players and using
$\int_0^1\|w_\ell\|_\kappa^2\dd\ell=L^c+L^e$ gives the aggregate loss
\begin{equation}
 P^\gamma(w)=(1-\gamma)L^c(w)+L^e(w)+\bar J(w).
 \label{eq:potentialJ}
\end{equation}
Private incentives and aggregate loss coincide at the margin: deviations from
the population portfolio sum to zero. Thus aggregate loss is also a potential,
and finding equilibrium amounts to minimising it (Theorem~\ref{thm:generalcost}).

\paragraph{Common and relative curvature.}
For any two square-integrable profiles $w,w'$ with finite implementation loss,
$t\in[0,1]$ and $\gamma\in[0,1]$, the potential satisfies
\begin{equation}
\begin{split}
 P^\gamma((1-t)w+tw')\leq{}&(1-t)P^\gamma(w)+tP^\gamma(w')\\
 &-t(1-t)\big[(1-\gamma)\|\bar w'-\bar w\|_\kappa^2\\
 &\hspace{70pt}+\|\tilde w'-\tilde w\|_{L^2_\kappa}^2\big].
\end{split}
\label{eq:directionalconvexity}
\end{equation}
Indeed, the mean and centring maps are linear. Applying the squared-norm
identity $\|(1-t)x+ty\|^2=(1-t)\|x\|^2+t\|y\|^2-t(1-t)\|x-y\|^2$
to $L^c$ and $L^e$, and convexity to $\bar J$, gives \eqref{eq:directionalconvexity}.
Here $J_\ell$ is convex by the argument following \eqref{eq:Phi}
(see also the proof of Theorem~\ref{thm:generalcost}).

As coordination strengthens, the quadratic loss becomes less curved in the
direction in which everyone changes their weights together, but not in the direction
in which their weights move apart. Implementation loss can add curvature and link
these orthogonal directions without weakening the bounds. With affine implementation
losses the bound is exact. For $\gamma<1$ it implies strong convexity, since
$\|y\|_{L^2_\kappa}^2=\|\bar y\|_\kappa^2+\|\tilde y\|_{L^2_\kappa}^2$.

\begin{theorem}[Equilibrium acquisition and use]\label{thm:generalcost}
Under the assumptions above, for every $\gamma\in[0,1)$:
\begin{enumerate}[label=(\alph*)]
\item $P^\gamma$ has a unique minimiser $w^\gamma$ on $\mathcal W$, with finite
aggregate implementation loss. For every $w\in\mathcal W$ with finite loss,
\begin{equation}
\begin{split}
 P^\gamma(w)-P^\gamma(w^\gamma)\geq{}&
 (1-\gamma)\|\bar w-\bar w^\gamma\|_\kappa^2\\
 &+\|\tilde w-\tilde w^\gamma\|_{L^2_\kappa}^2;
\end{split}
\label{eq:equilibriumgap}
\end{equation}
\item each player's optimal attention given $w^\gamma$ is unique almost
everywhere, and positive exactly on the sources that receive positive weight;
\item the resulting action rules and attention form the unique equilibrium
with finite aggregate conditional expected loss in the class of translation-equivariant
rules, up to equality almost everywhere across players and almost surely in their observations. Every such equilibrium is linear in this sense. Given equilibrium population behaviour, each admissible attention choice has an optimal linear action among all observation-dependent rules. Equilibrium attention and action jointly maximise the player's expected payoff under the diffuse-prior convention of Appendix~\ref{app:proofs}.
\end{enumerate}
\end{theorem}

When players care more about coordination, the bound \eqref{eq:equilibriumgap}
weakens the penalty for a common departure from equilibrium, but not for a
relative departure. This distinction helps explain why stronger coordination
need not make portfolios alike, and underlies our analysis of strong
coordination and the cost of requiring common weights.

\subsection{Loss components and groups}\label{subsec:welfare}
At the chosen attention, let
$L^r=\int_0^1\sum_i w_{i\ell}^2\xi_i^2/z_{i\ell}\dd\ell$ denote receiver-noise loss
and $L^a=\int_0^1C_\ell(z_\ell)\dd\ell$ aggregate attention cost; their sum is the aggregate
implementation loss $\bar J(w)$. Let $L^d$, disagreement, be
the average expected squared distance of individual actions from the population
action, and MSE their mean squared error relative to the state, with
expectations conditional on the fundamental. Then
\begin{equation}
 P^\gamma=(1-\gamma)L^c+L^e+L^r+L^a,\qquad L^d=L^e+L^r,\qquad
 \mathrm{MSE}=L^c+L^d.
 \label{eq:ADK}
\end{equation}
In terms of these decision errors, the aggregate loss in \eqref{eq:potentialJ}
is $(1-\gamma)\mathrm{MSE}+\gamma L^d+L^a=P^\gamma$.
A mistake in a source on which everyone relies equally moves their decisions
and the population action together. It hurts accuracy but not agreement, so
collective error carries weight $1-\gamma$. Differences in exposure to that
mistake and independent misreading hurt both, and carry the full weight
$(1-\gamma)+\gamma=1$. Thus stronger coordination discounts only collective
error, leaving the prices of the other two errors unchanged.

\label{rem:aggregateloss}To assess whether players benefit from changing the way they use information,
we use their own aggregate loss. By Theorem~\ref{thm:generalcost}, equilibrium
minimises it over all portfolios implemented at minimum loss. With costs of attention common
to all players, the coincidence of equilibrium and aggregate loss is noted by
\citet[footnote~6]{MyattWallace2012}, for a finite-player version with a proper prior, and by \citet{Pavan2025}, who observes that their game is a potential game whose potential is utilitarian welfare.

\paragraph{Collective accuracy.}
Even if everyone reads perfectly and agrees, they may all be wrong. Since
sender noise is independent across sources and weights sum to one,
\[
 L^c\geq L^c(w^{\mathrm{mv}})=\Big(\sum_i\kappa_i^{-2}\Big)^{-1},
\]
with equality at the minimum-variance portfolio
$w^{\mathrm{mv}}_i=\kappa_i^{-2}/\sum_{i'}\kappa_{i'}^{-2}$; with $n$ equally accurate
sources $L^c(w^{\mathrm{mv}})=\kappa^2/n$. The largest feasible collective error, from exclusive
reliance on the least accurate source, is $\max_i\kappa_i^2$.
Attention can make a shared source very public while the population remains
exposed to its sender noise.

\paragraph{Groups and observable components.}
Players with similar training, language or familiarity with a platform may
share a reading technology. For several results and the measurement in
Section~\ref{subsec:measurement}, partition the population into finitely many
groups $g$ of mass $\pi_g>0$, $\sum_g\pi_g=1$, with cost function $C_g$ common
within each group. Theorem~\ref{thm:generalcost} and the bound in
Theorem~\ref{thm:specialisationvalue} apply to general player heterogeneity.
Uniqueness makes equilibrium weights and attention constant almost everywhere
within a group. Write $w_g\in\D$ and $z_g$ for these vectors, so that
$\bar w_i=\sum_g\pi_g w_{ig}$. A larger group makes up more of the market
whose decisions everyone tries to predict. Groups need not use information
differently simply because they face different costs: if implementation losses
differ only by additive constants on the simplex, their weights coincide even
when attention differs. Differences in relative implementation costs, rather
than differences in the cost of every portfolio by the same amount, matter for
portfolio choice.

The average decision in group $g$, conditional on the fundamental and the sender noise, is
$\bar a_g=\theta+\sum_iw_{ig}\eta_i$, so
\begin{equation}
        L^e
        =
        \sum_g\pi_g\E[(\bar a_g-\bar a)^2\mid\theta]
        =
        \sum_i\kappa_i^2
        \sum_g\pi_g(w_{ig}-\bar w_i)^2.
        \label{eq:P}
\end{equation}
The remaining deviation of a player from her group's action is receiver noise,
with group loss
\begin{equation}
        L^r_g
        =
        \sum_i w_{ig}^2\frac{\xi_i^2}{z_{ig}},
        \label{eq:Rg}
\end{equation}
and $L^r=\sum_g\pi_gL^r_g$. For any cost functions the average fundamental error
therefore decomposes as
\begin{equation}
 \sum_g\pi_g\E[(a_{g\ell}-\theta)^2\mid\theta]=L^c+L^e+L^r.
 \label{eq:APW}
\end{equation}
\subsection{Linear costs of attention}\label{sec:linear}

The principal specification is linear:
\begin{equation}
  C_\ell(z_\ell)=\sum_{i=1}^n p_{i\ell}z_{i\ell},\qquad p_{i\ell}>0.
  \label{eq:individualcost}
\end{equation}
Here $p_{i\ell}$ is the resource cost of a unit of player $\ell$'s attention
to source $i$, not a payment to the source. Her expenditure is
$\sum_ip_{i\ell}z_{i\ell}$. Unlike $\kappa_i$ and $\xi_i$, the price may vary
across readers of the same source. A source may be costly to use because it
is unclear or because a player's time is costly. Define its \emph{effective cost} by
\begin{equation}
  c_{i\ell}=\xi_i\sqrt{p_{i\ell}}.
  \label{eq:effectivecost}
\end{equation}
At common, normalised prices $c_{i\ell}=\xi_i$, so that $1/c_{i\ell}^2$ is the
clarity of \citet{MyattWallace2012}; with player-specific prices, $c_{i\ell}$
captures the player--source relationship that creates comparative advantage.

A player who leans heavily on a source has much to lose from misreading it, and
so reads it carefully. For a source with positive weight, a marginal unit of
attention saves $w_{i\ell}^2\xi_i^2/z_{i\ell}^2$ in receiver-noise loss and costs
$p_{i\ell}$. Balancing the two gives
\begin{equation}
  z_{i\ell}=\frac{\xi_i w_{i\ell}}{\sqrt{p_{i\ell}}}
  \qquad\text{and}\qquad
  \frac{\xi_i^2w_{i\ell}}{z_{i\ell}}=c_{i\ell},
  \label{eq:zsolutionindividual}
\end{equation}
and $z_{i\ell}=0$ if $w_{i\ell}=0$. Equivalently,
$z_{i\ell}=\xi_i^2w_{i\ell}/c_{i\ell}$ and the receiver-noise precision conditional
on the sender's message is $z_{i\ell}/\xi_i^2=w_{i\ell}/c_{i\ell}$.
Attention is proportional to the weight on the source and inversely proportional
to the square root of its price. The attention vector and the source-weight vector
have the same support. Substituting into \eqref{eq:Phi} gives
\begin{equation}
  J_\ell(w_\ell)=2\sum_ic_{i\ell}w_{i\ell}.
  \label{eq:PhiCommonBenchmark}
\end{equation}
A player chooses her information portfolio much as an investor chooses a
financial portfolio. She diversifies to limit exposure to independent sender
noise (a quadratic cost), trades this against the cost of using each source
($2c_{i\ell}$ per unit of weight), and takes account of the portfolio others
hold. At optimal attention her receiver-noise loss and expenditure both equal
$\sum_i c_{i\ell}w_{i\ell}$, so $L^r=L^a$. A higher price of attention raises
the cost of relying on a source only with its square root: the player reads
less carefully and accepts more misreading. Below we first determine portfolios
using \eqref{eq:PhiCommonBenchmark}, then use \eqref{eq:zsolutionindividual}
to distinguish the effects of changes in weights, prices and clarity on attention,
precision and expenditure.

\section{Information acquisition and use}\label{sec:groups}\label{sec:generaleconomics}

\subsection{Equilibrium source weights}\label{subsec:selection}\label{subsec:levels}\label{subsec:neutrality}\label{subsec:exact}
Central-bank guidance may be costly for the bank to interpret, yet help it predict the bond
fund's decisions. Surveys are easier for the bank to read, but may tell it less about those
decisions. To see how the bank balances these considerations, write each group's portfolio
as the population portfolio plus its relative weight, $w_{ig}=\bar w_i+\tilde w_{ig}$, with
$\sum_g\pi_g\tilde w_{ig}=0$ and $\sum_i\tilde w_{ig}=0$. Similarly, write effective costs as
$c_{ig}=\bar{c}_i+\tilde c_{ig}$, with $\bar{c}_i=\sum_g\pi_gc_{ig}$. For finitely many groups
and linear costs, the potential then separates what players collectively rely on from
how their reliance differs (the proof of Proposition~\ref{prop:interiorneutrality}):
\begin{equation}
\begin{split}
 P^\gamma={}&\underbrace{(1-\gamma)\sum_i\kappa_i^2\bar w_i^2
               +2\sum_i\bar{c}_i\bar w_i}_{\text{common part}}\\
 &+\underbrace{\sum_{i,g}\pi_g\kappa_i^2 \tilde w_{ig}^2
               +2\sum_{i,g}\pi_g\tilde c_{ig}\tilde w_{ig}}_{\text{relative part}}.
\end{split}
\label{eq:commonrelative}
\end{equation}

Players can change what they read together without changing how they differ: $\gamma$ affects
only the common part of the potential. The only link between the choices is $\bar w_i+\tilde w_{ig}\geq0$. When all groups
use the same sources, these constraints are slack on the common support and all other
weights are zero. The two parts can be minimised separately on that face.

On a common support $S$, define $w^{\mathrm{mv}}$ as the minimum-variance portfolio restricted to $S$ and $c^{\mathrm{mv}}=\sum_{i\in S}w_i^{\mathrm{mv}}\bar c_i$. Thus $w_i^{\mathrm{mv}}=\kappa_i^{-2}/\sum_{i'\in S}\kappa_{i'}^{-2}$ on $S$.

\begin{proposition}[Equilibrium source weights]\label{prop:interiorneutrality}\label{cor:levelshift}
Under linear attention costs, with finitely many groups of positive mass and finitely many sources:
\par\smallskip\noindent\textit{(a) Portfolio and selection.} In group $g$ the equilibrium weight is
\begin{equation}
 w_{ig}=\left[\gamma\bar w_i+\frac{\lambda_g-c_{ig}}{\kappa_i^2}\right]_+, \label{eq:groupweightintuition}
\end{equation}
where the shadow price $\lambda_g$ is the normalised multiplier on $\sum_iw_{ig}=1$. A source is active precisely when
\[
 c_{ig}-\gamma\kappa_i^2\bar w_i<\lambda_g.
\]

\par\smallskip\noindent\textit{(b) Common and relative portfolios.} On a fixed common support $S$,
\begin{equation}
 \tilde w_{ig}=\frac{\tilde\lambda_g-\tilde c_{ig}}{\kappa_i^2},\qquad
 \tilde\lambda_g=\frac{\sum_{i'}\tilde c_{i'g}/\kappa_{i'}^2}{\sum_{i'}1/\kappa_{i'}^2},
 \label{eq:comparativeadvantagebody}
\end{equation}
where the sums run over $S$ and $\tilde\lambda_g=\lambda_g-\bar\lambda$, with $\bar\lambda=\sum_g\pi_g\lambda_g$. The population portfolio is
\begin{equation}
 \bar w_i=w_i^{\mathrm{mv}}+\frac{c^{\mathrm{mv}}-\bar c_i}{(1-\gamma)\kappa_i^2},\qquad i\in S.
 \label{eq:acmean}
\end{equation}
On any fixed common support, holding the information environment fixed, relative weights are invariant to $\gamma$, allowing different sender variances. The interval of coordination motives over which the support is fixed depends on the primitives. The common adjustment satisfies
\begin{equation}
 \frac{\dd w_{ig}}{\dd\gamma}=\frac{c^{\mathrm{mv}}-\bar c_i}{(1-\gamma)^2\kappa_i^2},\qquad i\in S.
 \label{eq:weightcoordresponse}
\end{equation}

\par\smallskip\noindent\textit{(c) Levels and comparative costs.} For arbitrary supports, an additive shift $c'_{ig}=c_{ig}+\delta c_g>0$ in every effective cost of group $g$, holding $\xi_i,\kappa_i$ fixed, leaves all equilibrium weights unchanged, including at boundaries.

\par\smallskip\noindent\textit{(d) Uniform cost dominance.} For arbitrary supports, if $c_{ig}\leq c_{jg}$ for every group $g$, then $\kappa_i^2w_{ig}\geq\kappa_j^2w_{jg}$ for every group.
\end{proposition}

The bank finds a source more useful when the market relies on it. In \eqref{eq:groupweightintuition}, that benefit acts like a discount
$\gamma\kappa_i^2\bar w_i$ on its effective cost. It acquires the source if the discounted cost falls below $\lambda_g$, the opportunity
cost of assigning weight to it. How far it then relies on the source also depends on
its accuracy (the proof of Proposition~\ref{prop:interiorneutrality}).

A bank need not read any source more cheaply than a bond fund to have a comparative
advantage. It need only be relatively less disadvantaged on one source than on others.
On a common support, its relative weight is positive when its cost gap is below its
accuracy-weighted average gap $\tilde\lambda_g$, the multiplier on
$\sum_i\tilde w_{ig}=0$. Even a highly capable group may thus have a comparative
disadvantage. Players exploit a given cost advantage more on an accurate source,
because relying on it exposes them to less sender noise.

Making a group uniformly more costly to inform need not change what it relies on.
Adding $\delta c_g$ to every effective cost adds $2\pi_g\delta c_g$ to the potential
regardless of the portfolio. Part (c) therefore holds even at corners: a higher cost
level changes the precision of readings, not the weights. A proportional price change
instead scales comparative advantages (Section~\ref{subsec:proportional}).
On a fixed common support, the centred conditions in \eqref{eq:comparativeadvantagebody} also imply $\sum_{i,g}\pi_g\tilde c_{ig}\tilde w_{ig}=-L^e$ (see the proof). Combining this with the linear implementation rule gives
\begin{equation}
 L^r=\sum_i\bar{c}_i\bar w_i-L^e,\qquad L^d=\sum_i\bar{c}_i\bar w_i.
 \label{eq:interiorD}
\end{equation}
Players who exploit their comparative advantages read more accurately for a given
population portfolio. The saving in receiver-noise loss exactly matches the dispersion
in their exposure to sender noise. Among common-support equilibria with the same
population portfolio and average effective costs, disagreement is therefore independent
of the dispersion of relative weights. We will use this identity to study expenditure,
decision errors and the value of specialisation.
\paragraph{The common-cost benchmark.}
With common prices of attention, $p_{i\ell}=p_i$, the equilibrium portfolio is the same
for every player and \eqref{eq:groupweightintuition} becomes the characterisation of
\citet[Propositions~2 and~3]{MyattWallace2012}:\footnote{With the same price $p$ for every source, as in their Proposition~2, their threshold $K$ equals $\lambda/\sqrt p$.}
\begin{equation}
        w_i=\frac{(\lambda-c_i)_+}{(1-\gamma)\kappa_i^2},
        \qquad
        \sum_i\frac{(\lambda-c_i)_+}{\kappa_i^2}=1-\gamma.
        \label{eq:MWbenchmarkweights}
\end{equation}
Why might players ignore a highly accurate forecast? At zero weight, sender noise has
no marginal cost, but reading the source does. A source enters only if its effective
cost is below $\lambda$. Once players use it, they weigh the saving $\lambda-c_i$
against the rate at which its sender noise becomes costly, $(1-\gamma)\kappa_i^2$.
As in \citet{MyattWallace2012}, cost determines entry, accuracy determines how far
players rely on an active source. A clear but inaccurate source may receive substantial
weight, while a costly but accurate one may be ignored. As coordination strengthens,
the adding-up condition makes $\lambda$ weakly decrease. Players successively abandon
the most costly sources and eventually rely exclusively on the uniquely cheapest one,
if there is one (Section~\ref{subsec:stronggeneral} gives the threshold).

With heterogeneous costs, what others read changes the discount on each source and
can therefore change the order of entry. The discount depends on both population
weights and sender-noise variance.
\paragraph{Implementation curvature.}
Players need not face linear costs for this neutrality to survive. If implementation
losses have the same quadratic curvature on a fixed common face, changing the population
portfolio changes every group's marginal costs by the same amount for each source.
Relative marginal costs stay fixed. If marginal costs instead respond differently across
groups, moving together changes their comparative advantages even without entry or exit.
The proof of Proposition~\ref{prop:interiorneutrality} gives a class of costs with common
quadratic curvature and illustrates heterogeneous curvature with fixed attention resources.

\subsection{Comparative statics of source weights}\label{subsec:sourceprimitives}\label{subsec:activecomparative}
If the bond fund becomes better at reading central-bank guidance, how does that affect
the bank's incentive to read it? A change in one group's technology can alter the value
of information to others even when their own costs are unchanged. The following local
derivatives hold at fixed $\gamma$ along perturbations preserving a common support $S$;
they are ordinary derivatives in the interior of such a regime.

\begin{proposition}[Comparative statics of source weights]\label{prop:sourceprimitives}
Under linear attention costs, with finitely many groups of positive mass and finitely many sources:
\par\smallskip\noindent\textit{(a) Cross-group cost responses.} On a fixed common support $S$, holding $\gamma$ and sender variances fixed, for $i,j\in S$, a change in the effective costs of source $i$ across groups gives
\begin{equation}
 \dd w_{jg}=\frac{w_i^{\mathrm{mv}}-\mathbf{1}_{\{j=i\}}}{\kappa_j^2}
 \left(\dd c_{ig}+\frac{\gamma}{1-\gamma}\dd\bar c_i\right).
 \label{eq:sourcecostderivative}
\end{equation}
\par\smallskip\noindent\textit{(b) Accuracy.} Under linear attention costs, for $i,j\in S$, varying the sender-noise variance of
source $i$ alone gives
\begin{equation}
 \frac{\partial w_{jg}}{\partial\kappa_i^2}
 =\frac{w_{ig}}{\kappa_j^2}
 \left(w_i^{\mathrm{mv}}-\mathbf{1}_{\{j=i\}}\right).
 \label{eq:sourceaccuracyderivative}
\end{equation}
With at least two active sources, improving a source's accuracy raises its weight in every group and lowers the weights on the other active sources. Weights outside $S$ remain zero.

\par\smallskip\noindent\textit{(c) Own-cost monotonicity.} Across arbitrary supports a reduction in $c_{ig}$ alone weakly raises $w_{ig}$.

\par\smallskip\noindent\textit{(d) Different supports.} For arbitrary fixed group supports $S_g$, the differential of the active conditions in
\eqref{eq:groupweightintuition}, together with the group adding-up constraints, uniquely
determines the portfolio response at fixed group masses. Eliminating the group multipliers
reduces the system to the population weight responses; the system is given in the proof.
\end{proposition}

When one group reads a source more cheaply, others respond even at unchanged costs. The terms in
\eqref{eq:sourcecostderivative} distinguish this common response from the direct cost
change. For a cost change confined to group $g'$ on the same common support,
\begin{equation}
 \frac{\partial w_{jg}}{\partial c_{ig'}}
 =\frac{w_i^{\mathrm{mv}}-\mathbf{1}_{\{j=i\}}}{\kappa_j^2}
 \left(\mathbf{1}_{\{g=g'\}}+\frac{\gamma\pi_{g'}}{1-\gamma}\right).
 \label{eq:crossgroupcostderivative}
\end{equation}
With at least two active sources, a lower cost for one group makes it rely more on
that source. If $\gamma>0$, every other group does so too, giving less weight to the
other active sources. The spillover grows with the improving group's mass and $\gamma/(1-\gamma)$: the source
becomes more useful for predicting others' actions. The size of a group's weight response to an accuracy improvement instead depends on
its initial reliance on the source. Own weight weakly rises even without common support, by the optimality inequalities in (c). But when
groups read different sources, their responses can travel through other portfolios and
reverse direction, as the next example shows.

\paragraph{Acquisition spillovers through overlapping portfolios.}\label{ex:spilloverchain}
Take three unit-variance sources, masses $(0.1,0.8,0.1)$ and $\gamma=0.9$. Costs and equilibrium
weights (rows index groups) are
\[
 (c_{ig})_{g,i}=\begin{pmatrix}.59&.905&2\\2&.905&.905\\.59&2&.905\end{pmatrix},\qquad
 (w_{ig})_{g,i}=\begin{pmatrix}.5&.5&0\\0&.5&.5\\.5&0&.5\end{pmatrix}.
\]
Reducing $c_{11}$ by $\varepsilon$ gives, at $\varepsilon=0$,
\[
 \frac{\dd(w_{ig})_{g,i}}{\dd\varepsilon}=
 \begin{pmatrix}4772/8131&-4772/8131&0\\0&-9/94&9/94\\-72/8131&0&72/8131\end{pmatrix}.
\]
Group 1 reads source 1 more and source 2 less. That makes source 2 less useful to group 2,
which shifts towards source 3. Group 3 follows, reducing its reliance on source 1 even
though that is the source group 1 has become better at reading. Through overlapping
portfolios, the technology improvement produces opposite responses in groups 1 and 3.

\subsection{Source selection and support transitions}\label{subsec:supportpaths}\label{sec:comparative}
A group cannot reduce a zero weight even if others reduce theirs. Portfolios can then
move apart or together without entry or exit. This is a
constraint on what players can do, rather than a change in their comparative costs as
under heterogeneous implementation curvature. Proposition~\ref{prop:interiorneutrality} reveals why stronger coordination and cheaper
information affect the choice of sources differently.
\begin{proposition}[Source selection and support transitions]\label{prop:nestedsupports}
Under linear attention costs, with finitely many groups of positive mass and finitely many sources:
\par\smallskip\noindent\textit{(a) Support paths.} A change
in effective costs affine in a scalar parameter (at fixed $\gamma$ and sender variances)
produces a continuous piecewise-affine portfolio path. A change in $\gamma$ at fixed costs
and variances produces a continuous piecewise-rational path. On each path there are finitely
many support transitions. The transition points are determined by a weight reaching zero or
an inactive source's selection inequality reaching equality; an equality is a candidate
transition, with actual entry or exit determined by feasibility on the next interval.

\par\smallskip\noindent\textit{(b) Coordination.} Starting from a common support $S$, the first support transition as $\gamma$ increases, if one occurs, is an exit of at least one source from at least one group. Along the initial regime, only sources with $\bar c_i>c^{\mathrm{mv}}$ lose weight.

\par\smallskip\noindent\textit{(c) Acquisition technology.} Let effective costs be
$t c_{ig}$, $t>0$, at fixed $\gamma<1$ and sender variances. For $0<t'<t$,
\[
 S_g(t)\subseteq S_g(t')\qquad\text{for every group }g.
\]
For sufficiently small positive $t$, all groups acquire every source.
A proportional fall in prices or receiver-noise scales therefore expands the support of every
group weakly. A proportional improvement in sender accuracy contracts it weakly: multiplying
all sender variances by a common factor is equivalent for portfolios to dividing effective
costs by that factor.
\par\smallskip\noindent\textit{(d) Limiting portfolios and quadratic loss.} Under the scaling in (c), as $t\downarrow0$, every group converges to the minimum-variance portfolio on the full menu. The weighted quadratic loss $(1-\gamma)L^c+L^e$ weakly falls as $t$ falls.
\end{proposition}

For part (b), Proposition~\ref{prop:interiorneutrality}(b) gives the multiplier
\[
 \lambda_g=\frac{1-\gamma}{\sum_{i\in S}\kappa_i^{-2}}+
 \sum_{i\in S}w_i^{\mathrm{mv}}c_{ig}.
\]
As coordination strengthens, a source that nobody reads becomes harder to justify:
its population weight is zero and the entry threshold $\lambda_g$ falls. Among sources
already used, average costs determine which lose weight, by \eqref{eq:weightcoordresponse};
comparative advantage determines who stops using them first.

Cheaper information works differently. With zero costs, every group would put positive
weight on every source available on its face of the simplex. Lowering costs moves the
restricted optimum towards that portfolio, keeping existing weights positive until a
new source becomes worth reading. This gives the nesting result (see the proof of
Proposition~\ref{prop:nestedsupports}). Section~\ref{subsec:equalisation} compares the
loss and expenditure responses to cost interventions.
\paragraph{The two-group crossed-cost economy.}\label{sec:example}
Consider two groups, $M$ and $N$, and two sources, 1 and 2. Source 1 is
clearer:
\begin{equation}
        \xi_1<\xi_2.
        \label{eq:intrinsicclearer}
\end{equation}
Prices of attention are crossed:
\begin{equation}
        p_{1M}=p_{2N}=p^L
        <
        p^H=p_{2M}=p_{1N}.
        \label{eq:crossedcosts}
\end{equation}
Group $M$ has both advantages: source 1 is clearer and cheaper for it to process. For
group $N$, the lower price of attention to source 2 compensates for its lower
clarity precisely when
\begin{equation}
 \frac{p^H}{p^L}>\left(\frac{\xi_2}{\xi_1}\right)^2.
 \label{eq:rankingreversal}
\end{equation}
The square appears because effective cost absorbs the price through a square root. With
identical sender-noise variances $\kappa^2$, define the groups' cost advantages
\begin{equation}
 \alpha_M=(c_{2M}-c_{1M})/\kappa^2,\qquad
 \alpha_N=(c_{1N}-c_{2N})/\kappa^2.
 \label{eq:deltas}
\end{equation}
A positive cost advantage favours source 1 for $M$ and source 2 for $N$. Let
$d_g=w_{1g}-w_{2g}$ be the difference between group $g$'s weights on the two sources, so
$d_M=1$ means exclusive use of source 1 and $d_N=-1$ exclusive use of source 2. The gap
between the groups' portfolios is $d_M-d_N=2(\tilde w_{1M}-\tilde w_{1N})$, twice the difference between
their relative weights on source 1. The
crossed-cost primitives separate two forces:
\begin{equation}
\begin{split}
 \alpha_M-\alpha_N&=\frac{(\xi_2-\xi_1)(\sqrt{p^H}+\sqrt{p^L})}{\kappa^2},\\
 \alpha_M+\alpha_N&=\frac{(\xi_1+\xi_2)(\sqrt{p^H}-\sqrt{p^L})}{\kappa^2}.
\end{split}
\label{eq:crossedforcesbody}
\end{equation}
The clarity advantage of source 1 determines which source the population favours when
the groups are equally large: $\bar d=(d_M+d_N)/2$. The difference in attention prices,
scaled by $\xi_1+\xi_2$, determines how far the groups' portfolios differ. Both expressions
are positive here. In the interior, $d_M-d_N=\alpha_M+\alpha_N$ and
$\bar d=(\pi_M\alpha_M-\pi_N\alpha_N)/(1-\gamma)$. As coordination strengthens, the
market leans further towards the source it already favours, but the groups remain just
as far apart.

The equilibrium conditions take the clipped form
\[
 d_M=[\gamma\bar d+\alpha_M]_{[-1,1]},\quad d_N=[\gamma\bar d-\alpha_N]_{[-1,1]},\qquad \bar d=\pi_M d_M+\pi_N d_N.
\]
When $M$ is at its source-1 corner and $N$ is interior, the solution of the clipped conditions is
\begin{equation}
 1-d_N=\frac{1+\alpha_N-\gamma}{1-(1-\pi_M)\gamma},\qquad
 L^e=\tfrac12\kappa^2\pi_M(1-\pi_M)(1-d_N)^2.
 \label{eq:minoritygap}
\end{equation}
In this one-sided corner, the gap widens with coordination precisely when
$\alpha_N>\pi_M/(1-\pi_M)$, which requires $\pi_M<1/2$, by \eqref{eq:minoritygap}.
The majority's expertise shapes the market both groups seek to match. When its
cost advantage outweighs the pull of the minority's mass, stronger coordination
shifts both groups' unconstrained weights towards source 2. But the pull is too
weak to induce $M$ to diversify away from source 1. Only $N$ adjusts, so the
corner turns a common adjustment into a widening gap. Both groups' exposures
move further from the population exposure, although the majority's receiver-noise
loss falls as it relies more on the source it reads cheaply. Neither group changes
its set of sources.

Group size also governs complete segregation. Opposite corners are optimal precisely when
\begin{equation}
    \alpha_M\geq1-(2\pi_M-1)\gamma,
    \qquad
    \alpha_N\geq1+(2\pi_M-1)\gamma.
    \label{eq:unequalmasssegregation}
\end{equation}
A player who reads only her preferred source gives up a cost advantage if she diversifies,
but reduces her exposure to its errors and moves closer to the population action. The
coordination gain is larger for members of a small group. With equal masses the two
gains sum to the same number at every $\gamma$; with unequal masses they move in opposite
directions. When $\pi_M<1/2$ and the majority favours source 2, stronger coordination
can make the majority abandon source 1 altogether. When $\pi_M>1/2$, it can instead
induce a source-2 minority to begin reading source 1. For example, $\pi_M=4/5$ makes
$N$ the minority. With $\alpha_M=3/2$ and $\alpha_N=11/10$, the groups remain fully
segregated up to $\gamma=1/6$, after which $N$ diversifies and dispersion
falls.\footnote{These cost advantages are attainable with $\kappa^2=1$, $\xi_1=1$,
$\xi_2=11/10$, $\sqrt{p^L}=29/21$ and $\sqrt{p^H}=55/21$.}

Group $N$ goes from one source to two even though the population acquires the same
menu throughout. Stronger coordination can therefore induce a player to read more sources.

The proof of Proposition~\ref{prop:nestedsupports} establishes the unequal-mass comparisons and the proof of Proposition~\ref{prop:outgroup} the equal-mass comparisons used below. These same portfolios will be used to analyse decision errors and polarisation.

\paragraph{Entry of a previously unused source.}\label{ex:populationentry}
Take three unit-variance sources, masses $(0.9,0.1)$, and effective costs
$c_M=(1,1.49,3)$ and $c_N=(3,1,1.905)$. At $\gamma=1/2$ the equilibrium is
$w_M=(0.9,0.1,0)$, $w_N=(0,1,0)$. On the regime immediately to the left,
$\dd w_{2M}/\dd\gamma=-31/55$ and $\dd\lambda_N/\dd\gamma=7/110$.
At the boundary $\lambda_N=c_{3N}=1.905$. The restricted solution would violate the
inactive inequality for source 3 as $\gamma$ rises further. The other inactive inequalities
are strict and positive weights persist by continuity, so group $N$ begins acquiring source 3.
The majority's withdrawal from source 2 makes the minority's exclusive reliance on it less
attractive; the minority diversifies into a source previously unused throughout the population.

\subsection{Attention, acquired precision and expenditure}\label{subsec:acquisitionmeasures}
The implementation rule \eqref{eq:zsolutionindividual} distinguishes raw attention,
acquired receiver precision and expenditure:
\[
 z_{ig}=\frac{\xi_i^2}{c_{ig}}w_{ig},\qquad
 \frac{z_{ig}}{\xi_i^2}=\frac{w_{ig}}{c_{ig}},\qquad
 L^a_g=L^r_g=\sum_i c_{ig}w_{ig}.
\]
At fixed technology, attention and receiver precision move in the same direction as
source weights. In particular, combining the implementation rule with
\eqref{eq:weightcoordresponse} on a fixed common support gives
\begin{equation}
 \frac{\dd z_{ig}}{\dd\gamma}=\frac{\xi_i^2}{c_{ig}}\frac{\dd w_{ig}}{\dd\gamma}.
 \label{eq:acresponse}
\end{equation}
Players therefore devote more attention to sources with average effective costs below
$c^{\mathrm{mv}}$ and less to those above it. How much more time they spend depends on
their processing technology. On a fixed common support of at least two sources, improving
a source's accuracy similarly draws attention towards it and away from other active
sources (Proposition~\ref{prop:sourceprimitives}(b)).

A cheaper hour of attention and a clearer message have different effects. When attention
becomes cheaper, a group weakly increases both its reliance on the source and the time
spent per unit of weight (Proposition~\ref{prop:sourceprimitives}(c)). Its attention weakly
rises on any support, strictly if it was already reading the source. On a fixed common
support with at least two sources, the spillover in \eqref{eq:crossgroupcostderivative}
induces other groups to read it more too if $\gamma>0$; groups with a strict weight response
read the other active sources less. A clearer message, by contrast, takes less time to
read for a given weight, yet attracts more weight on such a support. Players acquire
more precise readings even on a singleton support, but may spend more or less time
reading the message.

\begin{proposition}[Attention, precision and expenditure]\label{prop:acquisitionmeasures}
\par\smallskip\noindent\textit{(a) Cost levels.} For the additive shift of Proposition~\ref{cor:levelshift}(c), on an active source,
 \[z'_{ig}=\frac{\xi_i^2w_{ig}}{c_{ig}+\delta c_g}.\]
 The group's receiver-noise loss and attention expenditure each change by $\delta c_g$;
 a higher cost level reduces attention and acquired precision.

\par\smallskip\noindent\textit{(b) Coordination on a fixed common support.} Aggregate attention expenditure satisfies
\begin{equation}
 \frac{\dd L^a}{\dd\gamma}=-\frac{1}{(1-\gamma)^2}\sum_{i\in S}\frac{(\bar c_i-c^{\mathrm{mv}})^2}{\kappa_i^2}\leq0.
 \label{eq:acexpenditure}
\end{equation}
Expenditure falls strictly if average effective costs differ across $S$. Group expenditure
and raw attention can each rise or fall; the same holds for aggregate raw attention.

\par\smallskip\noindent\textit{(c) Clarity.} On a fixed common support, raw attention obeys
\begin{equation}
 \frac{\partial z_{ig}}{\partial\xi_i}=
 \frac{1}{\sqrt{p_{ig}}}\left[w_{ig}-\frac{1-w_i^{\mathrm{mv}}}{\kappa_i^2}
 \left(c_{ig}+\frac{\gamma}{1-\gamma}\bar c_i\right)\right].
 \label{eq:claritythreshold}
\end{equation}
A marginal improvement in clarity increases raw attention precisely when
$\kappa_i^2w_{ig}<(1-w_i^{\mathrm{mv}})(c_{ig}+\gamma\bar c_i/(1-\gamma))$.
The source's weight is affine in $\xi_i$ on this regime, so raw attention is a concave
quadratic in $\xi_i$, strictly concave when at least two sources are active.

\par\smallskip\noindent\textit{(d) Different supports.} Aggregate expenditure can rise while aggregate raw attention falls, as in the illustration below.
\end{proposition}

On a fixed common support, \eqref{eq:interiorD} and neutrality give
$\dd L^a/\dd\gamma=\sum_i\bar c_i\dd\bar w_i/\dd\gamma$; substituting
\eqref{eq:weightcoordresponse} yields \eqref{eq:acexpenditure}. The market saves on
attention by shifting towards sources that are cheaper on average, even if some groups
find them more costly. Total expenditure and time move together when everyone pays the
same unit price, but can move apart when prices differ. Similarly, whether a clearer
message attracts more attention depends on whether the increase in reliance outweighs
the saving in reading time per unit of weight. Initial reliance and comparative
advantage determine that turning point.

\paragraph{Coordination raises aggregate expenditure while reducing raw attention.}\label{ex:acquisitioncorner}
Set $\pi_M=\pi_N=1/2$, $\kappa_1^2=\kappa_2^2=1$, $\xi_1=1$, $\xi_2=2$, $p^L=1/9$, $p^H=49/36$ with the crossed prices in \eqref{eq:crossedcosts}. Then $c_M=(1/3,7/3)$, $c_N=(7/6,2/3)$, $\alpha_M=2$ and $\alpha_N=1/2$. Group $M$ is at its source-1 corner and $N$ is interior throughout $0\leq\gamma<1$ (verified in the proof of Proposition~\ref{prop:acquisitionmeasures}); substituting these primitives into \eqref{eq:minoritygap} gives $d_N=(\gamma/2-1/2)/(1-\gamma/2)$. As $\gamma$ rises from zero towards one, aggregate expenditure increases from $9/16$ to $5/8$, while raw attention falls from $27/7$ to $45/14$. Group $N$ reallocates towards the intrinsically clearer source that is more costly per unit of influence for it. Attention and expenditure consequently move in opposite directions.

\subsection{Strong coordination}\label{subsec:stronggeneral}
If players care almost exclusively about matching the market, must they read the same
sources? They still have to pay to understand those sources, and different portfolios
still expose them to different errors. Call a portfolio a common implementation optimum
if it minimises every player's combined cost of attention and misreading, $J_\ell$.
\begin{theorem}[Strong coordination and common implementation optima]\label{thm:stronggeneral}
\noindent\textit{(a) General costs.} As $\gamma\uparrow1$, the equilibrium portfolios converge strongly in $L^2$ to a unique
limit $w^1$. In particular,
\begin{equation}
 \lim_{\gamma\uparrow1}L^e(w^\gamma)=0
 \quad\Longleftrightarrow\quad
 \exists q\in\D:\ q\in\argmin_{\D}J_\ell
 \text{ for almost every }\ell.
 \label{eq:strongiff}
\end{equation}
If a common implementation optimum exists, the limiting portfolio minimises collective
error among the common optima. Otherwise limiting exposure dispersion is positive.
\par\smallskip\noindent\textit{(b) Linear costs and common cheapest sources.}\label{cor:commoncheapest}
For finitely many positive-mass groups with linear costs,
\[
 L^e(w^1)>0\quad\Longleftrightarrow\quad
 \bigcap_g\arg\min_ic_{ig}=\varnothing.
\]
\end{theorem}
As players come to care almost exclusively about coordination, collective error costs
arbitrarily little. They minimise $P^1=L^e+\bar J$, with the vanishing price of collective
error selecting the most accurate collective portfolio among the minimisers. By
\eqref{eq:directionalconvexity} at $\gamma=1$, those minimisers all have the same
relative weights. Why might specialisation survive? At a common portfolio the first variation of $L^e$ is zero. A player who can save on reading and
misreading by shifting towards her preferred sources does so at first order, whereas
the resulting differences in exposure cost only at second order. Convergence to common weights therefore
requires compatible implementation optima (the proof of Theorem~\ref{thm:stronggeneral}).

With linear costs the implementation loss $J_\ell(q)=2\sum_ic_{i\ell}q_i$ is minimised on the
cheapest sources, and compatibility becomes a condition on source rankings.

The groups need not agree on how they rank every source. Both institutions might find market prices cheapest to read, despite opposite rankings
of guidance and surveys. That suffices for convergence. If they have no cheapest source in common,
specialisation survives.

With $n\geq2$ sources and a strictly cheapest source $i^*$ shared by finitely many groups,
all players concentrate on that source exactly when
\begin{equation}
 \gamma\geq\gamma_{i^*}=1-\frac{\min_{g,i'\ne i^*}(c_{i'g}-c_{i^*g})}{\kappa_{i^*}^2}.
 \label{eq:commonvertexthreshold}
\end{equation}
The threshold is set by the group and alternative source for which the cost advantage
of the common source is smallest. At the common vertex, the marginal
saving in weighted collective error must not exceed the marginal implementation cost.
Cancelling the common factor two gives $(1-\gamma)\kappa_{i^*}^2$ and the cost gap,
respectively. If $\gamma_{i^*}\leq0$, everyone relies exclusively on the source even at
$\gamma=0$. The proof of Theorem~\ref{thm:stronggeneral} also treats a continuum of cost
functions.

The quantitative bound on convergence is in the proof of Theorem~\ref{thm:stronggeneral}. The result concerns the diffuse-prior economy, in which agreement is achieved through the choice of external information portfolios.

\section{Endogenous publicity}\label{subsec:publicity}

\subsection{Publicity within and between groups}\label{app:publicity}
How much does a bond fund's reading of central-bank guidance tell it about a bank's
reading of the same message? The more carefully both read, the greater the share of common error.
Independent misreading makes their observations less alike.
Conditional on the fundamental, their covariance is $\kappa_i^2$, but their variances
depend on attention. The correlation of two readings within group $g$ is
\begin{equation}
        \rho_{i,gg}
        =
        \frac{\kappa_i^2}{\kappa_i^2+\xi_i^2/z_{ig}},
        \label{eq:withinpub}
\end{equation}
and between groups $g$ and $g'$ it is
\begin{equation}
        \rho_{i,gg'}
        =
        \frac{\kappa_i^2}
        {\sqrt{
        \left(\kappa_i^2+\xi_i^2/z_{ig}\right)
        \left(\kappa_i^2+\xi_i^2/z_{ig'}\right)}}.
        \label{eq:crosspub}
\end{equation}
\label{prop:publicity}Publicity as defined by \citet[equation (6)]{MyattWallace2012} now depends on the group pair. Between-group publicity is the geometric mean
of the two within-group coefficients. For unobserved sources we use the continuous-limit
convention: if $z_{ig}>0$ and $z_{ig'}=0$, then $\rho_{i,gg}>0$ and $\rho_{i,gg'}=0$.
If both groups omit the source, all corresponding coefficients are zero
under this convention.

Between-group publicity lies between the two within-group coefficients. Even a fund that reads guidance well learns less about
a bank's reading if the bank reads poorly. A message may thus serve as a focal point
within one community but less so between communities. Under linear costs, the implementation rule
of Section~\ref{subsec:acquisitionmeasures} gives $\xi_i^2/z_{ig}=c_{ig}/w_{ig}$ on active sources.
Cheap reading and heavy reliance both raise publicity:
\begin{equation}
        \rho_{i,gg}
        =
        \frac{\kappa_i^2}{\kappa_i^2+c_{ig}/w_{ig}},
        \label{eq:withinpublinear}
\end{equation}
\begin{equation}
        \rho_{i,gg'}
        =
        \sqrt{\rho_{i,gg}\rho_{i,g'g'}}.
        \label{eq:crosspublinear}
\end{equation}

Equal weights need not imply equally correlated readings. Publicity measures correlation
of readings conditional on the fundamental, not reliance or correlation of actions.
\citet{MyattWallace2019} obtain differences in publicity from strategic positions;
here differences in reading costs suffice.

\subsection{Ranking and comparative statics of publicity}\label{subsec:publicitytechnology}
With effective costs common across players, the publicity of an active source is
\begin{equation}
        \rho_i
        =
        \frac{\kappa_i^2}{\kappa_i^2+c_i/w_i}
        =
        \frac{\lambda-c_i}{\lambda-\gamma{c}_i},
        \label{eq:MWbenchmarkpublicity}
\end{equation}
so cheaper active sources are more public. With common unit prices this recovers
the clarity ordering of \citet{MyattWallace2012}. But the additive cost shift in
Proposition~\ref{cor:levelshift}(c) changes how carefully a group reads, not what it relies on.

Take two groups with unit sender-noise variances and effective costs $(0.5,0.5)$ and
$(1.5,1.5)$. Both hold the portfolio $(1/2,1/2)$ because the cost difference is additive.
The within-group publicities of the first source are $1/2$ and $1/4$ and between-group
publicity is $1/\sqrt8$. Both groups respond identically to sender noise, but the second reads less precisely.
Our welfare comparison therefore allows individually chosen attention even under common weights.

\begin{proposition}[Endogenous publicity]\label{prop:publicityranking}\label{cor:publicitytechnology}
\par\smallskip\noindent\textit{(a) Ranking.} Under linear attention costs, on a common support $S$ the publicity of an active source
within group $g$ satisfies
\begin{equation}
 \rho_{i,gg}=1-\frac{(1-\gamma)c_{ig}}
 {\bar\lambda-\gamma\bar c_i+(1-\gamma)\tilde\lambda_g}.
 \label{eq:publicityranking}
\end{equation}
If $i,j\in S$, $c_{ig}\leq c_{jg}$ and $\bar c_i\leq\bar c_j$, then
$\rho_{i,gg}\geq\rho_{j,gg}$. More generally, allowing arbitrary supports, if
$c_{ig}\leq c_{jg}$ for every group $g$, then
$\rho_{i,gg'}\geq\rho_{j,gg'}$ for every pair of groups.

\par\smallskip\noindent\textit{(b) Cost levels.} For the additive shift of Proposition~\ref{cor:levelshift}(c), on each active source $\rho'_{i,gg}=\kappa_i^2/[\kappa_i^2+(c_{ig}+\delta c_g)/w_{ig}]$. A rise in a group's cost level lowers its publicity within and across groups.

\par\smallskip\noindent\textit{(c) Coordination.} On a fixed common support, \eqref{eq:weightcoordresponse} determines the direction of the publicity response. In particular,
\[
 \frac{\dd\rho_{i,gg}}{\dd\gamma}=\frac{\kappa_i^2c_{ig}}{(\kappa_i^2w_{ig}+c_{ig})^2}\frac{\dd w_{ig}}{\dd\gamma}.
\]
The geometric-mean identity implies that all group-pair publicity coefficients for a given active source move in the same direction, determined by $c^{\mathrm{mv}}-\bar c_i$. The cost-weighted average of the within-group publicity odds is
\begin{equation}
 \sum_g\frac{\pi_gc_{ig}}{\bar c_i}\frac{\rho_{i,gg}}{1-\rho_{i,gg}}
 =\frac{\kappa_i^2\bar w_i}{\bar c_i}
 =\frac{1}{1-\gamma}\left(\frac{\bar\lambda}{\bar c_i}-1\right).
 \label{eq:aggregatepublicityodds}
\end{equation}
Acquisition and publicity strictly increase with coordination precisely for the sources whose weighted odds exceed $(\bar\lambda/c^{\mathrm{mv}}-1)/(1-\gamma)$.

\par\smallskip\noindent\textit{(d) Information technology.} Under linear attention costs on a fixed common support $S$, holding $\gamma$ fixed, for all $i,j\in S$,
\begin{equation}
 \frac{\partial\rho_{j,gg}}{\partial\kappa_i^2}
 =\frac{c_{jg}w_i^{\mathrm{mv}}w_{ig}}
 {(\kappa_j^2w_{jg}+c_{jg})^2}>0.
 \label{eq:publicityaccuracyderivative}
\end{equation}
An improvement in one source's accuracy lowers the publicity of every active source
within and between groups. A decrease in the effective cost of one source for one or
more groups weakly raises the publicity of that source and weakly lowers the publicity
of other active sources, for every group pair. If $\gamma>0$ and there are at least two
active sources, these cost responses are strict for a strict cost reduction in any group.
\end{proposition}

With coordination, a group reads a source carefully not only because it is cheap for its
own members, but also because other groups find it cheap and rely on it. When everyone finds one
source cheaper than another, the publicity ranking holds even if some groups omit a
source, by the scalar fixed-point representation of \eqref{eq:groupweightintuition}
(the proof of Proposition~\ref{prop:interiorneutrality}). When cost rankings differ,
so can the sources around which groups coordinate.

\paragraph{Different focal sources for different groups.}\label{ex:publicitycrossed}
Consider equal masses, unit sender-noise variances, $c_M=(0.8,1.2)$ and $c_N=(1.2,0.8)$. The active KKT conditions give $w_M=(0.7,0.3)$ and $w_N=(0.3,0.7)$ for all $\gamma<1$: average costs coincide, so the population portfolio is $(1/2,1/2)$ and the relative weights are fixed. The implied publicity coefficients are
\begin{center}
\begin{tabular}{lcc}\hline
 & Source 1 & Source 2\\\hline
 Within $M$ & $7/15$ & $1/5$\\
 Within $N$ & $1/5$ & $7/15$\\
 Between $M,N$ & $\sqrt{7/75}$ & $\sqrt{7/75}$\\\hline
\end{tabular}
\end{center}
Source 1 is more public within $M$ and source 2 within $N$, but neither is more
public between the groups.

Which messages become more public under stronger coordination? On a fixed common support,
Part (c) ranks sources by weighted within-group publicity odds, inversely ordered by
population-average effective costs.
Even if groups disagree on which source is most public, its publicity changes in the same
direction for every pair. When supports change, a group entering a source also creates
positive publicity with groups already reading it, as in Section~\ref{sec:comparative}.

Does a better forecast also become more public? Making the forecast more accurate
removes some of the error its readers share. On a fixed common support, players may lean
more heavily on it, but any improvement in reception cannot offset the loss of common
noise. They read any other active sources less carefully. All active sources become less public.

Making a forecast easier or cheaper to read works differently. On a fixed common
support containing at least two sources, players read the improved source more precisely
and the other sources less precisely (weakly if costs are unchanged in their group).
With positive coordination, the improved source becomes more public even between
players whose costs have not changed: they rely on it more because others do. With different supports, the spillover can reverse. In the overlapping-portfolio
example in Section~\ref{subsec:sourceprimitives}, source 1 becomes more public within group 1
but less public within group 3.

\section{Equilibrium actions and beliefs}\label{sec:actions}
A mistaken central-bank forecast can lead the market astray ($L^c$), affect institutions
differently ($L^e$), and be misread independently ($L^r$). The relative prices in
Section~\ref{subsec:welfare} govern how these three components of \eqref{eq:ADK} respond
to coordination.
\subsection{Coordination, agreement and accuracy}\label{subsec:coordprice}

Does a stronger desire to agree actually make decisions more alike? Holding information
technology and costs fixed, players become more willing to make common mistakes to save
on disagreement and attention taken together. They may spend less rather than agree
more. The equilibrium gap \eqref{eq:equilibriumgap} ensures a regular path even when
players change sources. With general convex costs, the following derivatives hold almost
everywhere (see the proof for the regularity and envelope arguments).

\begin{proposition}[Coordination and collective error]\label{prop:differential}
For general convex attention costs, almost everywhere,
\begin{align}
 \frac{\mathrm dL^c}{\mathrm d\gamma}&\geq0,\label{eq:monotone}\\
 \frac{\mathrm d(L^d+L^a)}{\mathrm d\gamma}
 & =-(1-\gamma)\frac{\mathrm dL^c}{\mathrm d\gamma},\label{eq:differentialtradeoff}\\
 \frac{\mathrm dP^0(w^\gamma)}{\mathrm d\gamma}
 &=\gamma\frac{\mathrm dL^c}{\mathrm d\gamma}.\label{eq:differentialmandate}
\end{align}
Equivalently, the derivative of $L^e+\bar J$ equals the right-hand side of \eqref{eq:differentialtradeoff}. For any $0\leq\gamma_1<\gamma_2<1$, writing $\delta$ for the change between the two equilibria,
\begin{equation}
 \delta L^c\geq0,\qquad
 -(1-\gamma_1)\delta L^c\leq\delta(L^d+L^a)\leq-(1-\gamma_2)\delta L^c\leq0.
 \label{eq:tradeoff}
\end{equation}
\end{proposition}

Players accept additional collective error at price $1-\gamma$ in return for savings in
disagreement and attention. Disagreement itself can rise if they save enough on
attention. The finite-change bounds \eqref{eq:tradeoff} apply even as players enter or
leave sources. An evaluator who cares only about accuracy and attention costs would use
$P^0=\mathrm{MSE}+L^a$: this criterion weakly worsens as coordination strengthens.

\subsection{Properties of equilibrium actions}\label{subsec:actualminority}\label{subsec:actioncorrelation}
With linear costs, spending on attention equals the loss from misreading ($L^r=L^a$). By
\eqref{eq:differentialtradeoff}, collective error and exposure dispersion then determine
all aggregate loss responses. Two institutions may also comove more closely without
agreeing more. For distinct players $\ell,\ell'$ from groups $g,g'$, respectively,
\begin{align}
 \Cov(a_{g\ell},a_{g'\ell'}\mid\theta)&=\sum_i\kappa_i^2w_{ig}w_{ig'},
 \label{eq:actioncovariance}\\
 \Var(a_{g\ell}\mid\theta)&=\sum_i\kappa_i^2w_{ig}^2+L^r_g.
 \label{eq:actionvariance}
\end{align}
Two members of the same group have the same exposure to sender noise, but their
independent misreading adds to individual variance, not covariance.

If we sample two distinct players independently, their conditional covariance is $L^c$,
and either player's conditional variance is MSE. Their correlation, $L^c/\mathrm{MSE}$,
is a population statistic, not the average of group-pair correlations.

\begin{proposition}[Properties of equilibrium actions]\label{cor:differentiallinear}\label{prop:actualminority}\label{prop:groupactions}\label{cor:populationcorrelation}
\par\smallskip\noindent\textit{(a) Differential loss components.} Under linear attention costs, $L^r=L^a=\bar J/2$. All the individual loss components are then locally Lipschitz, and almost everywhere,
\begin{align}
 2\frac{\mathrm dL^r}{\mathrm d\gamma}
 &= -\frac{\mathrm dL^e}{\mathrm d\gamma}-(1-\gamma)\frac{\mathrm dL^c}{\mathrm d\gamma},\label{eq:receiver}\\
 2\frac{\mathrm dL^d}{\mathrm d\gamma}
 &= \frac{\mathrm dL^e}{\mathrm d\gamma}-(1-\gamma)\frac{\mathrm dL^c}{\mathrm d\gamma},\label{eq:disagreement}\\
 2\frac{\mathrm d\mathrm{MSE}}{\mathrm d\gamma}
 &= \frac{\mathrm dL^e}{\mathrm d\gamma}+(1+\gamma)\frac{\mathrm dL^c}{\mathrm d\gamma}.\label{eq:differentialaccuracy}
\end{align}
On a fixed common support, disagreement and expenditure weakly fall and fundamental MSE weakly rises with coordination.

\par\smallskip\noindent\textit{(b) Population correlation.} Under linear attention costs, almost everywhere along the equilibrium path,
\begin{align}
 2\mathrm{MSE}^2\frac{\dd}{\dd\gamma}\left(\frac{L^c}{\mathrm{MSE}}\right)
 ={}&\left[2L^d+(1-\gamma)L^c\right]\frac{\dd L^c}{\dd\gamma}
 -L^c\frac{\dd L^e}{\dd\gamma}.
 \label{eq:populationcorrelationresponse}
\end{align}
In particular, on a fixed common support the population action correlation is
nondecreasing in $\gamma$.

\par\smallskip\noindent\textit{(c) Group covariance and variance.} Under linear costs on a fixed common support, holding the information environment
fixed, the derivatives of conditional action covariance and variance satisfy
\begin{align}
 \frac{\dd}{\dd\gamma}\Cov(a_{g\ell},a_{g'\ell'}\mid\theta)
 &=\gamma\frac{\dd L^c}{\dd\gamma}-\frac{\dd(L^r_g+L^r_{g'})}{\dd\gamma},
 \label{eq:groupcovresponse}\\
 \frac{\dd}{\dd\gamma}\Var(a_{g\ell}\mid\theta)
 &=\gamma\frac{\dd L^c}{\dd\gamma}-\frac{\dd L^r_g}{\dd\gamma}.
 \label{eq:groupvarresponse}
\end{align}
The first identity includes the case $g=g'$ for two distinct players.

\par\smallskip\noindent\textit{(d) Disagreement in the one-sided corner.} In the one-sided corner regime ($M$ uses source 1 exclusively and $N$ is interior, as in \eqref{eq:minoritygap}), disagreement increases with $\gamma$ precisely
when $\alpha_N>\pi_M/(1-\pi_M)$ and $2\pi_M(1-d_N)>\alpha_N$.
Whenever exposure dispersion increases, fundamental accuracy strictly deteriorates locally.

\par\smallskip\noindent\textit{(e) Cost levels.} Under the additive shift of Proposition~\ref{cor:levelshift}(c), collective error and exposure dispersion stay fixed, while aggregate $L^d$ and MSE each change by $\sum_g\pi_g\delta c_g$.
\end{proposition}

When exposure dispersion grows, aggregate expenditure and receiver-noise loss fall, but
decisions become less accurate. They disagree more if and only if $\dd
L^e/\dd\gamma>(1-\gamma)\dd L^c/\dd\gamma$: the extra cost of responding differently to
common errors exceeds the saving in receiver noise. On a fixed common support, exposure
dispersion stays constant (Proposition~\ref{prop:interiorneutrality}(b)), so we recover
the homogeneous benchmark's signs despite specialisation. By \eqref{eq:interiorD},
disagreement and expenditure then change by the same amount. The proof of
Proposition~\ref{prop:differential} also gives finite-change bounds for each component.
With different supports, less dispersion can instead improve accuracy: in the equal-mass
crossed-cost example, MSE falls from $11/8$ to $49/36$ as $\gamma$ rises from zero to
$1/2$.

Part (b) follows by the quotient rule. Greater collective error raises population
correlation, all else equal; growing exposure dispersion can offset this effect. On a
fixed common support, collective error governs the direction of the population response,
but group-pair correlations can move differently.

Part (c) explains why. A group that spends less on reading reinforces the increase in
its action variance and within-group covariance due to collective error. A group that
spends sufficiently more can instead reduce both. Between-group covariance depends on
the combined expenditure response of the two groups. These identities follow from
neutrality and the first-order conditions (see the proof of
Proposition~\ref{cor:differentiallinear}).

Can minority isolation make the market disagree more, or does it merely change who
reacts to which source? In the crossed-cost economy of Section~\ref{sec:example},
\eqref{eq:minoritygap} determines the portfolio gap; part (d) asks whether its effect on
disagreement outweighs the saving in reception. Substituting the portfolio into the
linear implementation loss gives
\[
 L^r=L^a=\pi_Mc_{1M}+(1-\pi_M)c_{1N}-\tfrac12\kappa^2(1-\pi_M)\alpha_N(1-d_N),
\]
where the first two terms give receiver-noise loss and expenditure if both groups rely
exclusively on source 1. As the portfolio gap widens, the majority saves on reception.
Receiver-noise loss falls linearly in the gap, whereas exposure dispersion rises
quadratically by \eqref{eq:minoritygap}. The marginal saving is constant but the
marginal dispersion cost grows. Once the gap passes the threshold in part (d), the
latter dominates: since $L^d=L^e+L^r$, stronger coordination then worsens both agreement
and accuracy.

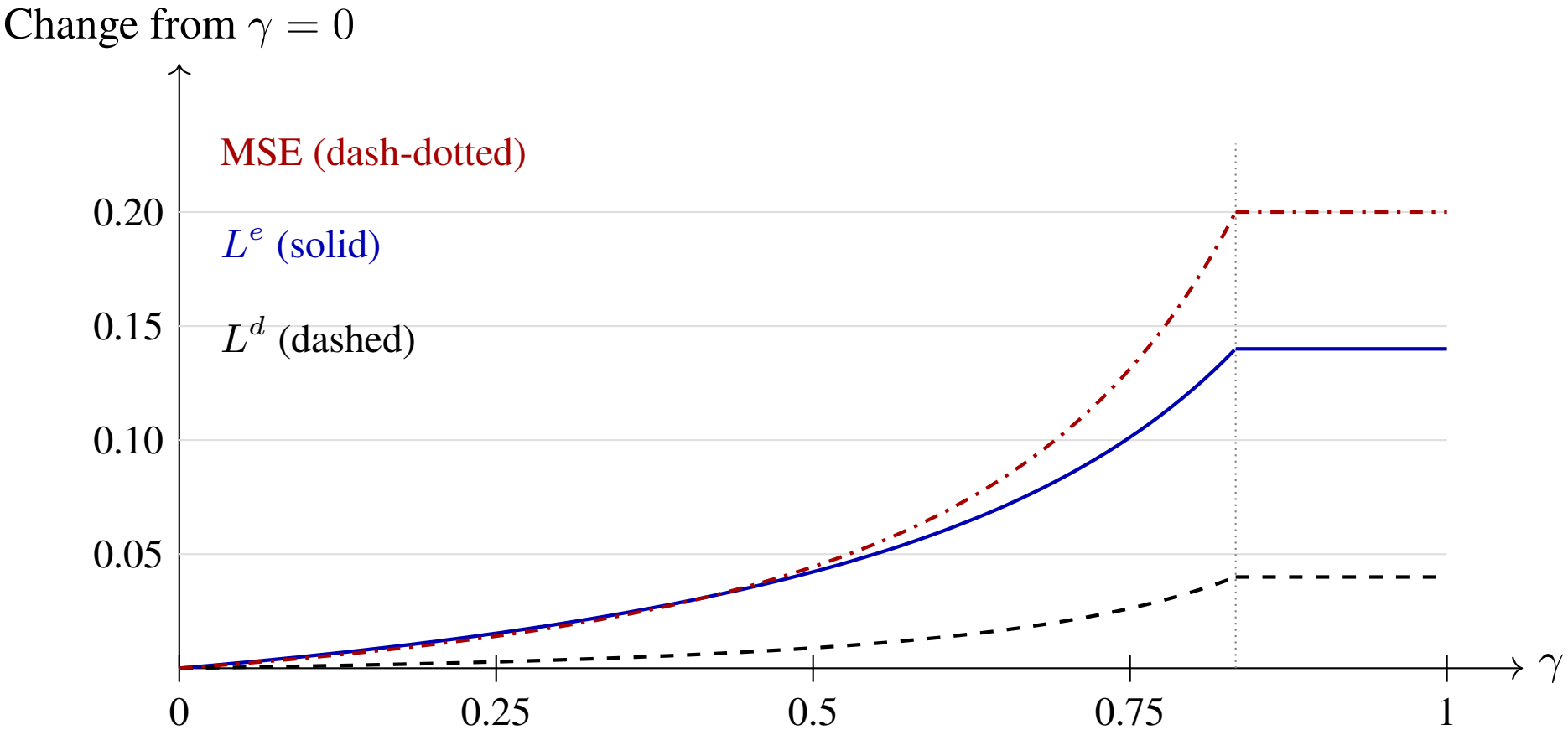
\begin{figure}[htbp]
\centering
\begin{tikzpicture}[x=10cm,y=18cm]
\begin{scope}
\draw[->] (0,0)--(1.06,0) node[right] {$\gamma$};
\draw[->] (0,0)--(0,0.265) node[above] {Change from $\gamma=0$};
\foreach \x in {0,0.25,0.5,0.75,1} {\draw (\x,0.006)--(\x,-0.006) node[below,font=\small] {\x};}
\foreach \y in {0.05,0.10,0.15,0.20} {\draw[gray!25] (0,\y)--(1,\y);\node[left,font=\small] at (0,\y) {\y};}
\draw[gray,densely dotted] (0.8333333,0)--(0.8333333,0.23);
\draw[thick,blue!70!black] plot[domain=0:0.8333333,samples=100] (\x,{0.08*((1.5-\x)/(1-0.8*\x))^2-0.18});
\draw[thick,blue!70!black] (0.8333333,0.14)--(1,0.14);
\draw[thick,dashed,black] plot[domain=0:0.8333333,samples=100] (\x,{0.08*((1.5-\x)/(1-0.8*\x))^2-0.2*((1.5-\x)/(1-0.8*\x))+0.12});
\draw[thick,dashed,black] (0.8333333,0.04)--(1,0.04);
\draw[thick,red!65!black,dashdotted] plot[domain=0:0.8333333,samples=100] (\x,{0.5*(1+(1-0.8*((1.5-\x)/(1-0.8*\x)))^2)+0.08*((1.5-\x)/(1-0.8*\x))^2+1-0.2*((1.5-\x)/(1-0.8*\x))-1.4});
\draw[thick,red!65!black,dashdotted] (0.8333333,0.20)--(1,0.20);
\node[font=\small,anchor=west,red!65!black] at (0.02,0.225) {MSE (dash-dotted)};
\node[font=\small,anchor=west,blue!70!black] at (0.02,0.185) {$L^e$ (solid)};
\node[font=\small,anchor=west] at (0.02,0.145) {$L^d$ (dashed)};
\end{scope}
\end{tikzpicture}
\caption{Changes in exposure dispersion, disagreement and fundamental
mean-square error in the one-fifth-minority example. All curves are changes relative
to $\gamma=0$; Table~\ref{tab:minoritybody} reports the levels at the three benchmark values. All three
increase until complete segregation, after which they are constant.}
\label{fig:disagreement}
\end{figure}

Take the primitives of the illustration ``\nameref{ex:acquisitioncorner}'', but let
$\pi_M=1/5$ and $\pi_N=4/5$. The majority leans further towards the source it reads
cheaply until it uses that source alone at $\gamma=5/6$. Table~\ref{tab:minoritybody}
traces the changes (rounded values).
\begin{table}[htbp]
\centering
\caption{Minority isolation, resource savings and decision errors.}
\label{tab:minoritybody}
\small
\begin{tabular}{lrrr}
\hline
 & $\gamma=0$ & $\gamma=1/2$ & $\gamma=5/6$\\
\hline
Collective error $L^c$ & 0.520 & 0.556 & 0.680\\
Exposure dispersion $L^e$ & 0.180 & 0.222 & 0.320\\
Receiver-noise loss $L^r$ & 0.700 & 0.667 & 0.600\\
Aggregate attention cost $L^a$ & 0.700 & 0.667 & 0.600\\
Disagreement $L^d$ & 0.880 & 0.889 & 0.920\\
Fundamental MSE & 1.400 & 1.444 & 1.600\\
\hline
\end{tabular}
\end{table}
Why accept more disagreement? Exposure dispersion rises by $0.14$ while receiver-noise
loss falls by $0.10$, so disagreement rises by $0.04$. They nevertheless save $0.10$ on
attention. The combined cost of disagreement and attention falls by $0.06$ while
collective error rises by $0.16$. At complete segregation, each group reacts exclusively
to its preferred source. The savings make greater disagreement worthwhile at the new
relative price of collective error. Figure~\ref{fig:disagreement} shows the path; the
proof of Proposition~\ref{cor:differentiallinear} gives the full decomposition.

A cost-level change instead alters reception at fixed exposure: part (e) translates
Proposition~\ref{prop:acquisitionmeasures}(a) into decision errors.

\paragraph{Population and group comovement.}\label{ex:groupcorrelation}
Let $\kappa_1^2=\kappa_2^2=1$, $\pi_M=3/4$, $\pi_N=1/4$,
$c_M=(0.6,1)$ and $c_N=(1.2,0.8)$. At $\gamma=0$ the interior portfolios are
$w_M=(0.7,0.3)$ and $w_N=(0.3,0.7)$. The common derivative of the weights is
$(0.1,-0.1)$ from the right. Both groups remain interior for sufficiently small positive
$\gamma$. The resulting conditional action variances and covariances and their
right derivatives are
\begin{center}
\begin{tabular}{lrr}\hline
 & Value at $\gamma=0$ & Derivative at $\gamma=0$\\\hline
 Variance, $M$ & $1.30$ & $0.04$\\
 Variance, $N$ & $1.50$ & $-0.04$\\
 Within-group covariance, $M$ & $0.58$ & $0.08$\\
 Within-group covariance, $N$ & $0.58$ & $-0.08$\\
 Between-group covariance & $0.42$ & $0$\\
 Population covariance & $0.52$ & $0.04$\\
 Population variance & $1.35$ & $0.02$\\\hline
\end{tabular}
\end{center}
\begingroup\sloppy
Within-group correlation rises in $M$ and falls in $N$. Between-group correlation,
$0.42/\sqrt{1.30\times1.50}$ at zero, falls: covariance is locally unchanged to first
order, but the product of the two variances increases. Population correlation rises. The
market thus comoves more even as its two groups comove less, without any change in
exposure dispersion.
\par\endgroup

\subsection{Properties of equilibrium beliefs}\label{subsec:beliefs}
Two institutions may take similar decisions because they anticipate the same market
reaction, even if their forecasts of the fundamental differ. How well do players learn
from the information they acquire to coordinate? Under the diffuse prior, an observed
source has precision $\psi_{ig}=1/(\kappa_i^2+\xi_i^2/z_{ig})$, and an unobserved one
has zero precision (see the proof of Theorem~\ref{thm:generalcost}). By optimal
attention in \eqref{eq:zsolutionindividual}, under linear costs
$\psi_{ig}=w_{ig}/(\kappa_i^2w_{ig}+c_{ig})$. Players form their posterior means by
weighting observations by precision, with weights $w^b_{ig}=\psi_{ig}/\sum_j\psi_{jg}$
and population mean weights $\bar w^b_i=\sum_g\pi_gw^b_{ig}$. Under linear costs,
conditional belief variance is
\begin{equation}
 \Var(\E[\theta\mid\calI_\ell]\mid\theta)
 =\left(\sum_i\frac{w_{ig}}{\kappa_i^2w_{ig}+c_{ig}}\right)^{-1},
 \qquad \ell\text{ in group }g,
 \label{eq:beliefvariance}
\end{equation}
where inactive sources contribute zero. The posterior mean is conditionally
unbiased, so this is also its mean-square error about the fundamental.

For distinct players, conditional covariance and correlation of posterior means are
respectively
\begin{align}
 \frac{\sum_i\kappa_i^2\psi_{ig}\psi_{ig'}}{(\sum_i\psi_{ig})(\sum_i\psi_{ig'})},
 \qquad
 \frac{\sum_i\kappa_i^2\psi_{ig}\psi_{ig'}}{\sqrt{(\sum_i\psi_{ig})(\sum_i\psi_{ig'})}}.
 \label{eq:beliefcovcorr}
\end{align}
The population covariance, sampling groups independently, is
\begin{equation}
 \sum_i\kappa_i^2(\bar w^b_i)^2.
 \label{eq:beliefpopcov}
\end{equation}
Like $L^c$ for actions, this measures exposure to common errors, now in inference. The
following result considers finitely many groups: accuracy on a fixed common support, and
covariance also across different supports.
\begin{proposition}[Properties of equilibrium beliefs]\label{prop:beliefaccuracy}\label{prop:beliefglobal}\label{prop:beliefcov}
\par\smallskip\noindent\textit{(a) Group accuracy.} Under linear costs on a fixed common support and fixed information primitives,
\begin{equation}
 \frac{\dd}{\dd\gamma}\Var(\E[\theta\mid\calI_\ell]\mid\theta)
 =-\frac{\displaystyle\sum_{i\in S}
 \frac{c_{ig}}{(\kappa_i^2w_{ig}+c_{ig})^2}\frac{\dd\bar w_i}{\dd\gamma}}
 {\displaystyle\left(\sum_{i\in S}
 \frac{w_{ig}}{\kappa_i^2w_{ig}+c_{ig}}\right)^2}.
 \label{eq:beliefresponse}
\end{equation}
If the common-support regime includes $\gamma=0$, the right derivative there is
\begin{equation}
 \left.\frac{\dd}{\dd\gamma}\Var(\E[\theta\mid\calI_\ell]\mid\theta)\right|_{0+}
 =-\left.\frac{\dd L^r_g}{\dd\gamma}\right|_{0+}.
 \label{eq:beliefresponsezero}
\end{equation}
Consequently, the right derivative of the population-average belief variance at zero
is $\tfrac12\left.\dd L^c/\dd\gamma\right|_{0+}\geq0$.

\par\smallskip\noindent\textit{(b) Population accuracy.} Under linear costs, population-average conditional belief variance is nondecreasing in
$\gamma$ on any fixed common support. It is strictly increasing if population-average effective
costs differ across the active sources.

\par\smallskip\noindent\textit{(c) Population covariance.} Under linear costs, the right derivative of \eqref{eq:beliefpopcov} at $\gamma=0$ is nonnegative,
and strictly positive if equilibrium weights change to first order. With two sources,
population belief covariance is nondecreasing on $[0,1)$, including across support changes. With three sources and different group supports, population belief covariance can instead decrease locally as coordination strengthens.
\end{proposition}

Which groups learn more accurately? At $\gamma=0$, a group's belief accuracy improves to
first order precisely when expenditure increases to first order. In
``\nameref{ex:groupcorrelation}'', the initial derivatives of belief variance are $0.04$
in $M$ and $-0.04$ in $N$. The minority learns more accurately and the majority less
accurately; population-average belief variance rises at rate $0.02$ (see the proof of
Proposition~\ref{prop:beliefaccuracy}).

On a fixed common support, losses in belief accuracy at least offset gains in the
population average (by convexity along the portfolio path in $\gamma/(1-\gamma)$; see
the proof). When groups use different sources, changing specialisation can instead
improve average inference.

\paragraph{Improved inference under specialisation.}\label{ex:beliefimprovement}
Take two unit-variance sources, masses $(3/4,1/4)$, $\gamma=1/2$,
$c_M=(1/2,2)$ and $c_N=(37/32,11/32)$. The equilibrium is $w_M=(1,0)$,
$w_N=(1/4,3/4)$. The majority's weights are locally constant and
$\dd w_N/\dd\gamma=(5/14,-5/14)$. Differentiation of \eqref{eq:beliefvariance} gives
$\dd\Var(\E[\theta\mid\calI_\ell]\mid\theta)/\dd\gamma=-2305/16184$ in $N$, and zero in $M$.
Coordination improves the minority's inference and population-average belief accuracy.

Do players also come to share more of the same forecasting errors? At zero, optimal
posterior weights and the curvature of the portfolio problem imply the initial
covariance result. With two sources, all adjusting groups shift their decision weights
away from the minimum-variance population portfolio in the same direction. Their
posterior weights move in that direction too. With three sources and different supports
this need not raise population belief covariance, as the counterexample in the proof of
Proposition~\ref{prop:beliefaccuracy} shows.

Even within a common support, beliefs and decisions can comove differently. In
``\nameref{ex:groupcorrelation}'', between-group belief covariance and correlation
initially rise, while action correlation falls. More closely correlated forecasts need
not imply more closely correlated decisions. Section~\ref{subsec:polarisation} isolates
systematic differences between groups from independent misreading.

\subsection{Composition and concentration of beliefs}\label{subsec:beliefcomposition}
On a fixed common support, stronger coordination shifts decision weights towards sources
with population-average effective costs below $c^{\mathrm{mv}}$
(Proposition~\ref{prop:interiorneutrality}(b)). All groups read these sources more
precisely. But posterior weights depend on relative precision, which varies by group. Do
beliefs shift in the same direction, and does population inference become more
concentrated?

To describe concentration, put
$y_i=\kappa_i^2\bar w^b_i$ on $S$. The population covariance in \eqref{eq:beliefpopcov}
is $\sum_{i\in S}\kappa_i^{-2}y_i^2$. A weighted majorisation comparison holds when
$\sum_i\kappa_i^{-2}(y_i-u)_+$ increases for every threshold $u$; the weights
$\kappa_i^{-2}$ and the weighted mean are fixed. With equal sender variances this
is ordinary majorisation of the population posterior portfolio. We obtain the following
sufficient conditions for this stronger concentration property.

\begin{proposition}[Composition and concentration of beliefs]\label{prop:beliefdirection}\label{prop:beliefmajorisation}
\par\smallskip\noindent\textit{(a) Common direction.} Under linear costs on a fixed common support,
\begin{align}
 \frac{\dd}{\dd\gamma}\sum_{i\in S}\bar c_i w^b_{ig}&\leq0,
 \label{eq:beliefcostdirection}\\
 \frac{\dd}{\dd\gamma}\sum_{i\in S:\,\bar c_i<c^{\mathrm{mv}}}w^b_{ig}&\geq0.
 \label{eq:beliefcheapmass}
\end{align}
Both inequalities are strict when the population-average effective costs differ across
active sources. The results hold for every group.

\par\smallskip\noindent\textit{(b) Concentration.} Under linear costs and a fixed common support, the right directional derivative of
$\sum_{i\in S}\kappa_i^{-2}(y_i-u)_+$ is nonnegative for every fixed $u$ in each of the
following cases:
\begin{enumerate}[(i)]
\item at $\gamma=0$, when the common-support regime includes zero;
\item throughout a common-support regime if the groups share the cost ranking
$\bar c_i\leq\bar c_j\Rightarrow c_{ig}\leq c_{jg}$ for every $g$ and $i,j\in S$;
\item in a sufficiently small neighbourhood (in the cost matrix, holding group masses and
sender variances fixed) of any strictly positive common-support profile with equal
population-average costs across $S$, at any fixed $\gamma<1$.
The neighbourhood can be chosen uniformly over compact coordination intervals on which
that profile retains strictly positive weights on $S$.
\end{enumerate}
\end{proposition}

Every group puts more posterior weight in total on the relatively inexpensive sources
when average effective costs differ across active sources, and the posterior-weighted
average population cost falls. Groups can thus shift their beliefs in the same direction
without necessarily becoming less divided.

Covariance alone does not establish concentration on the leading sources. In the
four-source example in the proof of Proposition~\ref{prop:beliefdirection}, population
belief covariance rises even as the three leading sources lose posterior weight in total.
Part (b) gives conditions under which concentration holds in the stronger sense of
weighted majorisation.

\section{Informational polarisation}\label{subsec:polarisation}
A bank and a bond fund may have common objectives and conditionally unbiased beliefs
and actions, yet respond differently to the same announcement. We call such
systematic differences in responses \emph{informational polarisation}. For actions,
exposure dispersion $L^e$ in \eqref{eq:exposurecomponents} measures it; for beliefs the
corresponding distance between two groups is
\begin{equation}
 \sum_i\kappa_i^2(w^b_{ig}-w^b_{ig'})^2.
 \label{eq:beliefpolarisation}
\end{equation}
Its population measure is half the population-weighted sum of these distances.
Correlation also depends on independent misreading and the scale of aggregate variation.
Polarisation isolates differences in responses to shared errors.

\subsection{Action polarisation}
How can we tell whether banks and bond funds respond differently to the same news,
rather than simply misread it? A comparison of repeated comparable decisions within
and between groups separates these channels. The action of a player in group $g$ is
\[
        a_{g\ell}
        =
        \theta+
        \sum_i w_{ig}\eta_i+
        \sum_i w_{ig}\varepsilon_{i\ell}.
\]
Within a group, players attach the same weights to messages but misread them
independently, so
\begin{equation}
        \E[(a_{g\ell}-a_{g\ell'})^2\mid\theta]
        =
        2L^r_g.
        \label{eq:ingroup}
\end{equation}
Between a bank and a bond fund, different weights on the same forecast also
contribute to disagreement:
\begin{equation}
        \E[(a_{g\ell}-a_{g'\ell'})^2\mid\theta]
        =
        L^r_g+L^r_{g'}+
        \sum_i (w_{ig}-w_{ig'})^2\kappa_i^2.
        \label{eq:outgroup}
\end{equation}
Subtracting average within-group variation isolates systematic differences in responses:

\begin{proposition}[Action polarisation]\label{prop:outgroup}\label{prop:minorityisolation}
\par\smallskip\noindent\textit{(a) Measurement.} For any two groups \(g\) and \(g'\), let $X_{gg'}$ denote the excess of between-group
variation over the average of the corresponding within-group variations,
\[
X_{gg'}=\E[(a_{g\ell}-a_{g'\ell'})^2\mid\theta]
-\frac12\E[(a_{g\ell}-a_{g\ell''})^2\mid\theta]
-\frac12\E[(a_{g'\ell'}-a_{g'\ell'''})^2\mid\theta].
\]
Then
\[
X_{gg'}=\sum_i (w_{ig}-w_{ig'})^2\kappa_i^2.
\]
The population-weighted variance identity gives
\begin{equation}
 L^e=\frac12\sum_{g,g'}\pi_g\pi_{g'} X_{gg'},
 \label{eq:pairdispersion}
\end{equation}

\par\smallskip\noindent\textit{(b) Coordination and comparative advantage.} Under linear costs, in the two-group crossed-cost economy with unequal masses, exposure dispersion $L^e$ increases strictly with $\gamma$ in the one-sided corner regime of \eqref{eq:minoritygap} if and only if $\alpha_N>\pi_M/(1-\pi_M)$, requiring $\pi_M<1/2$ in that regime. At opposite corners, characterised by \eqref{eq:unequalmasssegregation}, $X_{MN}=2\kappa^2$. On any fixed common support $L^e$ is constant in $\gamma$. In the two-group crossed-cost economy with equal masses, $L^e$ is weakly decreasing (constant in the interior and terminal regimes and strictly decreasing in the one-sided corner).

\end{proposition}

Equally precise groups can respond differently to the same news. Under general convex
costs, limiting action polarisation is positive unless a common portfolio minimises
the cost of attention and misreading for almost every player
(Theorem~\ref{thm:stronggeneral}).

The minority can stay at its preferred source while the majority moves further towards
its own, even on unchanged supports (Section~\ref{sec:groups}). Equal masses rule out
this widening gap in the crossed-cost economy. Whether disagreement also rises
depends on the saving in misreading (Proposition~\ref{prop:actualminority}(d)).

\subsection{Belief polarisation}
\begin{proposition}[Belief polarisation]\label{prop:polarisation}
Under linear costs:
\begin{enumerate}[label=(\alph*)]
\item On a fixed common support, action polarisation is constant, while belief polarisation
can be amplified or attenuated as coordination strengthens.
\item In the two-source one-sided corner regime of Proposition~\ref{prop:minorityisolation}(b),
if $\alpha_N>\pi_M/(1-\pi_M)$, both action and belief polarisation strictly increase with
$\gamma$ while group $N$ remains interior. For positive $\gamma$ the pairwise action
polarisation strictly exceeds belief polarisation in this regime. If the groups reach
opposite corners, both measures equal $2\kappa^2$.
\end{enumerate}
\end{proposition}
Does the widening gap reflect beliefs, or only decisions? As the majority reads its
preferred source more carefully, it gives it more weight in forecasts too, but relies
on it even more in decisions, because the market relies on it too. Once both groups
reach opposite corners, the two
measures coincide.

Can forecasts become more divided even when the groups' decision weights remain
just as far apart? Return to ``\nameref{ex:groupcorrelation}'' and compare it with the
economy $c_M=(0.8,1.2)$, $c_N=(1,0.6)$, holding all other primitives fixed. By
Proposition~\ref{cor:levelshift}(c), the two economies have identical action portfolios
for every $\gamma$. At zero, pairwise belief and action polarisation is $0.32$ in both.
As coordination initially strengthens, action polarisation stays fixed in both,
but belief polarisation falls in the first and rises in the second. Identical decision weights across economies conceal different reading precisions,
and hence different belief responses. In both economies all groups shift
posterior weight towards relatively inexpensive sources
(Proposition~\ref{prop:beliefdirection}(a)). Even as posterior weights shift in a common direction, their differences can grow. The proof of
Proposition~\ref{prop:polarisation} gives the exact derivatives.

Different responses reflect comparative advantages in reading information. The next
section asks what players lose if required to respond alike.

\section{Welfare and the value of informational specialisation}\label{sec:value}
\subsection{The value of freedom to specialise}\label{subsec:commonportfolio}
Would banks and bond funds be better off using the same forecasting model?
Suppose every player must attach the same weights to the sources, as under an
industry standard or an organisational decision rule. We call this a common
portfolio. Players may still read each source with different precision: under either
arrangement they choose how to implement their weights at minimum loss.
Let $q\in\D$ denote both a portfolio and the constant profile $w_\ell=q$. The value of
informational specialisation is the reduction in aggregate loss that the freedom to choose
different portfolios permits:
\begin{equation}
 J^q(\gamma)=\inf_{q\in\D}P^\gamma(q)-P^\gamma(w^\gamma).
 \label{eq:specialisationvalue}
\end{equation}
Because the equilibrium minimises aggregate loss (Section~\ref{subsec:welfare}),
$J^q(\gamma)$ is the cost of a constraint on information use.\footnote{If no common
portfolio has finite aggregate implementation loss, $J^q(\gamma)=+\infty$; otherwise the
restricted minimum is attained, and with finitely many groups the finite-cost
assumptions guarantee a feasible common portfolio.} The constraint is on how players use information, not on how carefully they read it.
Given the attention that implements $q$, a player's Bayesian use of her observations
would generally differ from $q$ (Appendix~\ref{app:proofs}). The decision rule itself
must therefore be imposed, as in a mandated forecasting model or scoring rule. The value is in units of normalised loss: multiplying all
losses and attention costs by the same positive factor leaves behaviour and observables
unchanged but scales $J^q(\gamma)$ by that factor.
\begin{theorem}[The value of informational specialisation]\label{thm:specialisationvalue}
Under the general assumptions of Theorem~\ref{thm:generalcost}, every common
portfolio $q\in\D$ satisfies
\begin{equation}
 P^\gamma(q)-P^\gamma(w^\gamma)\geq
 L^e(w^\gamma)+(1-\gamma)\|q-\bar w^\gamma\|_\kappa^2.
 \label{eq:specialisationbound}
\end{equation}
Consequently $J^q(\gamma)\geq L^e(w^\gamma)$, with $J^q(\gamma)=0$ if and only if
$L^e(w^\gamma)=0$. With finitely many groups and linear costs of attention, if every
group assigns positive equilibrium weight to the same set of sources (in particular,
if every equilibrium source weight is strictly positive), the bound is exact and the
best common portfolio $q^*$ is the population portfolio:
\begin{equation}
 J^q(\gamma)=L^e(w^\gamma),\qquad q^*=\bar w^\gamma.
 \label{eq:specialisationexact}
\end{equation}
In that case $q^*$ preserves collective error, disagreement and fundamental mean-square
error, while receiver-noise loss and aggregate attention cost each rise by $L^e(w^\gamma)$.
\end{theorem}

Why is the freedom to respond differently worth at least the dispersion it creates?
A common portfolio removes all relative weights, so the directional gap
\eqref{eq:equilibriumgap} gives the bound. With linear costs and a common support,
the relative part of \eqref{eq:commonrelative} is $-L^e$ by
Proposition~\ref{prop:interiorneutrality}(b): players save twice the dispersion penalty
in the combined cost of attention and misreading. Giving up those savings to remove
exposure dispersion costs $L^e$ on balance. The loss identities \eqref{eq:interiorD}
show where the loss comes from. Consider the equal-mass economy with unit sender
variances and $c_M=(0.8,1.2)$, $c_N=(1.2,0.8)$
(Section~\ref{subsec:publicitytechnology}).
\begin{table}[H]
\centering
\caption{The value of informational specialisation: two equally sized groups.}
\label{tab:valueexample}
\small
\begin{tabular}{lrr}
\hline
 & Specialised portfolios & Common portfolio \\
\hline
Collective error $L^c$ & 0.50 & 0.50\\
Exposure dispersion $L^e$ & 0.08 & 0\\
Receiver-noise loss $L^r$ & 0.92 & 1.00\\
Disagreement $L^d$ & 1.00 & 1.00\\
Fundamental MSE & 1.50 & 1.50\\
Aggregate attention cost $L^a$ & 0.92 & 1.00\\
\hline
\end{tabular}
\end{table}
When both groups use the population portfolio, they respond identically to sender
noise. Each now relies more on the source it finds expensive to read, and by
\eqref{eq:interiorD} the dispersion removed reappears exactly as receiver noise.
They disagree just as much and make equally accurate decisions, but spend $0.08$
more on attention. Even players with identical goals gain from responding differently
when their expertise differs.
\subsection{Common portfolios and decision errors}\label{subsec:protocol}
Why does standardisation fail to improve agreement in the example? With linear
costs, half the implementation loss is receiver noise and half is expenditure
(Section~\ref{sec:linear}). With other costs, players may bear a different
share of the loss through misreading. Call the costs of attention \emph{homogeneous
of a common degree $\beta\geq1$} if $C_\ell(tz)=t^\beta C_\ell(z)$ for all $t>0$ and
almost every $\ell$: the degree is common, while cost functions may differ across
players. Linear costs have $\beta=1$, and $C_\ell(z)=\sum_ip_{i\ell}z_i^\beta$
is an example. Write $\delta$ for the change from equilibrium $w^\gamma$ to a
common portfolio $q$, with attention optimised in both cases.
\begin{proposition}[Common portfolios, agreement and accuracy]\label{prop:protocol}
With costs of attention homogeneous of a common degree $\beta\geq1$, optimal attention gives $L^r=\beta L^a$
for every portfolio profile of finite loss. For every common portfolio $q\in\D$ of finite loss,
\begin{equation}
 \delta{L^d}\geq\frac{\beta-1}{\beta+1}L^e(w^\gamma)
 +\frac{\beta(1-\gamma)}{\beta+1}\Big(\|q-\bar w^\gamma\|_\kappa^2-\delta L^c\Big).
 \label{eq:protocolbound}
\end{equation}
\begin{enumerate}[label=(\alph*)]
\item If the common portfolio $q=\bar w^\gamma$ has finite aggregate implementation loss, it leaves $L^c$ unchanged and satisfies
$\delta{L^d}=\delta\mathrm{MSE}\geq(\beta-1)L^e(w^\gamma)/(\beta+1)$, which is strictly
positive when $\beta>1$ and $L^e(w^\gamma)>0$.
\item A common portfolio that reduces disagreement raises collective error and
fundamental mean-square error: if $\delta{L^d}<0$, then $\delta L^c>0$ and
$\delta\mathrm{MSE}\geq(1+\beta\gamma)\delta L^c/(1+\beta)>0$.
\end{enumerate}
\end{proposition}

Requiring the population portfolio saves the players the exposure dispersion, but
costs at least twice as much in attention and misreading (Theorem~\ref{thm:specialisationvalue}).
The split $\beta:1$ tells us how much of that extra loss appears in decisions.
With linear costs, half becomes receiver noise, at least offsetting the dispersion
removed and exactly offsetting it on a common support. When $\beta>1$, players bear
more of the increase through misreading. If exposure dispersion is positive and
$\bar w^\gamma$ has finite aggregate implementation loss, requiring it strictly
worsens agreement and accuracy. Linear costs are the boundary case.
A different common portfolio may improve agreement, for example when some groups use
different sources. Part~(b) shows what the players must give up: more accurate decisions.\footnote{Both directions
arise in the crossed-cost economies of Section~\ref{sec:comparative}. With equal group masses
and $\gamma=1/2$, group $M$ is at its source-1 corner and the best common portfolio is
exclusive reliance on source 1: disagreement falls from $29/36$ to $3/4$, whereas
MSE rises from $49/36$ to $7/4$, with $J^q(\gamma)=1/3>L^e=2/9$. With a one-fifth
minority and $\gamma=5/6$ the groups are segregated, and the best common portfolio $(1/2,1/2)$
instead raises disagreement from $0.92$ to $1$ and lowers MSE from $1.6$ to $1.5$.}

\subsection{The effects of attention-cost interventions}\label{subsec:equalisation}\label{sec:extensions}\label{subsec:proportional}
Besides changing coordination incentives, a manager can change the costs of
reading information. Should she narrow differences in expertise or make all
information cheaper to read? First consider a mean-preserving compression of
effective costs, which narrows group differences without changing source averages,
\begin{equation} c_{ig}(t)=\bar{c}_i+t\tilde c_{ig},\qquad 0\leq t\leq1,
\label{eq:equalise}
\end{equation}
where $t=1$ is the original economy and $t=0$ eliminates differences across groups.
Hold accuracy, clarity, group masses and $\gamma$ fixed. To implement the change,
set prices to $p_{ig}(t)=(c_{ig}(t)/\xi_i)^2$: some prices fall and others rise.
Total spending on attention is determined by the players' response.

Alternatively, cut every price $p_{ig}$ by the same proportion, multiplying it by
$t^2$ and thus multiplying $c_{ig}$ by $t$. Both interventions scale the cost
deviations $\tilde c_{ig}$ by $t$; by \eqref{eq:comparativeadvantagebody}, players'
relative weights contract by the same factor. But only the price cut also lowers
average costs and moves the population portfolio towards the minimum-variance
portfolio (\eqref{eq:acmean}). Both paths preserve full support if they start there
(as shown in the proof). How do these changes affect decisions and expenditure?
Let $w^{\mathrm{mv}}$ be the minimum-variance portfolio on the full menu and
$c^{\mathrm{mv}}=\sum_i w_i^{\mathrm{mv}}\bar c_i$ in the original economy.
\begin{proposition}[The effects of attention-cost interventions]\label{prop:equalise}\label{prop:proportional}
\par\smallskip\noindent\textit{(a) Mean-preserving compression.} Suppose the initial linear-cost equilibrium is fully interior. For every
$t\in[0,1]$, the new equilibrium is fully interior and
\begin{equation}
\begin{aligned}
 \bar w(t)&=\bar w(1),&\tilde w_g(t)&=t \tilde w_g(1),&L^e(t)&=t^2L^e(1),\\
 L^r(t)&=L^r(1)+(1-t^2)L^e(1),&L^a(t)&=L^r(t),\\
 L^c(t)&=L^c(1),&L^d(t)&=L^d(1),&\mathrm{MSE}(t)&=\mathrm{MSE}(1).
\end{aligned}
 \label{eq:equaliseeffects}
\end{equation}
Aggregate loss at the equilibrium of each modified economy
increases by $(1-t^2)L^e(1)$ relative to $t=1$ (excluding intervention costs).

\par\smallskip\noindent\textit{(b) Proportional price changes.} Suppose the initial linear-cost equilibrium is fully interior, and multiply every
price of attention by $t^2$, $t\in(0,1]$, holding $\xi_i$, $\kappa_i$, masses and $\gamma$
fixed. The new equilibrium is fully interior, with
$w_g(t)=w^{\mathrm{mv}}+t\,(w_g(1)-w^{\mathrm{mv}})$, and
\begin{equation}
\begin{aligned}
 L^e(t)&=t^2L^e(1),\\
 L^c(t)&=L^c(w^{\mathrm{mv}})+t^2\big[L^c(1)-L^c(w^{\mathrm{mv}})\big],\\
 L^d(t)&=t\,c^{\mathrm{mv}}-t^2(1-\gamma)\big[L^c(1)-L^c(w^{\mathrm{mv}})\big],\\
 \mathrm{MSE}(t)&=L^c(w^{\mathrm{mv}})+t\,c^{\mathrm{mv}}+t^2\gamma\big[L^c(1)-L^c(w^{\mathrm{mv}})\big],\\
 L^r(t)=L^a(t)&=t\,c^{\mathrm{mv}}-t^2\big[(1-\gamma)\big(L^c(1)-L^c(w^{\mathrm{mv}})\big)+L^e(1)\big].
\end{aligned}
 \label{eq:proportionaleffects}
\end{equation}
A proportional price cut weakly lowers $L^e$ and $L^c$, strictly if $L^e(1)>0$ and $L^c(1)>L^c(w^{\mathrm{mv}})$
respectively, and strictly lowers MSE. A small cut raises disagreement if and only if $(1-\gamma)\big[L^c(1)-L^c(w^{\mathrm{mv}})\big]>L^d(1)$.
\end{proposition}

If differences in effective costs are halved, three quarters of exposure dispersion
disappears. Yet average costs and hence the population portfolio are unchanged.
By \eqref{eq:interiorD}, more misreading exactly replaces the dispersion removed.
The central bank sees more similar responses to its announcements, but decisions
are no closer or more accurate, and players spend more in the modified economy.
At $t=0$ the aggregate effects match those of imposing $\bar w^\gamma$ in
Theorem~\ref{thm:specialisationvalue}, though imposing weights leaves costs fixed
and can affect groups differently.
Making all information cheaper instead also changes what players collectively read,
improving accuracy. Can they nevertheless disagree more? As they diversify towards
sources that are harder to read, they may make more reading mistakes despite the
lower prices, particularly when the initial population portfolio is far from
$w^{\mathrm{mv}}$.\footnote{With unit sender-noise variances, $\gamma=1/2$ and common effective
costs $(0.10,0.55)$ for every group, the equilibrium portfolio moves from $(0.95,0.05)$ to
$(0.86,0.14)$ and $L^d$ rises from $0.1225$ to $0.1304$ when every price falls by 36 per
cent ($t=0.8$), with $L^e=0$ throughout. With two equal groups and group-specific effective
costs $(0.13,0.52)$ and $(0.07,0.58)$, which have the same averages, $L^d$ follows the same
path, while $L^e$ falls from $0.0018$ to $0.00115$.}
Even players who hold identical portfolios can disagree more after a price cut.
In \eqref{eq:proportionaleffects}, $L^d$ depends only on $c^{\mathrm{mv}}$,
$L^c(1)-L^c(w^{\mathrm{mv}})$ and $\gamma$, and thus on average costs and the
coordination motive. What specialisation adds is a reduction in the systematic
differences in responses, $L^e(t)=t^2L^e(1)$. Spending can also rise or fall:
it rises in the example with common weights but tends to zero as $t$ tends to zero.
Survey experiments in which cheaper information preserves or increases the dispersion
of expectations \citep{FusterEtAl2022} are qualitatively consistent with this effect.
To distinguish the mechanisms, we need evidence on exposure and reception separately.

Table~\ref{tab:interventions} summarises the interventions in the linear economy,
holding other primitives fixed. Outside the interior, support constraints can link
the components again. The appropriate intervention depends on whether the policymaker
wants more uniform responses, closer decisions or more accurate ones.
\begin{table}[H]
\centering
\caption{Interventions and the components of decision error (linear costs).}
\label{tab:interventions}
\small
\renewcommand{\arraystretch}{1.18}
\begin{tabular}{>{\raggedright\arraybackslash}p{0.28\linewidth}>{\raggedright\arraybackslash}p{0.28\linewidth}>{\raggedright\arraybackslash}p{0.34\linewidth}}
\hline
Change & Invariant & Economic consequence\\
\hline
Higher $\gamma$ (fixed common support) & Relative weights, $L^e$ & $L^c$ weakly rises; $L^d$ and $L^a$ weakly fall; MSE weakly rises\\
Mean-preserving compression of effective costs (fully interior) & Population portfolio, $L^c$, $L^d$, MSE & $L^e$ falls quadratically; $L^r$ and $L^a$ rise by the reduction in $L^e$\\
Equal additive reduction in a group's effective costs & All weights, $L^c$, $L^e$ & Less receiver noise, more publicity; lower $L^r,L^a,L^d$, MSE\\
Proportional price cut (fully interior) & Direction of each $w_g-w^{\mathrm{mv}}$ & $L^e$ falls in proportion to prices; $L^c$ weakly and MSE strictly fall; $L^d$ can rise\\
\hline
\end{tabular}
\end{table}

\subsection{Measuring the value from action data}\label{subsec:measurement}\label{subsec:actiondata}\label{sec:measurement}
Can we value specialisation without knowing how much banks and bond funds spend on
reading information? The excess of between-group over average within-group action
variation isolates their systematic differences in responses
(Proposition~\ref{prop:outgroup}(a)). Combining \eqref{eq:pairdispersion} and
Theorem~\ref{thm:specialisationvalue} gives
\begin{equation}
 J^q(\gamma)\geq \frac12\sum_{g,g'}\pi_g\pi_{g'} X_{gg'}.
 \label{eq:measurablegain}
\end{equation}
With known group masses and independent receiver noise, conditional action moments
identify the right-hand side. To estimate it from repeated comparable decisions,
we also need suitable sampling and stability assumptions. If costs are linear,
groups share a support and we observe the groups of Section~\ref{subsec:welfare},
the bound gives the value itself in units of normalised aggregate loss. With two
equal-sized groups $X_{MN}=4L^e$. \paragraph{Coarse groups.}
What if the observed banks differ in expertise among themselves? The bound remains
valid even when observed groups contain several underlying groups.
Suppose each observed group $\mathcal G,\mathcal G',\ldots$ is a union of
the groups of Section~\ref{subsec:welfare}, with masses $\pi_{\mathcal G}$ and mean portfolios $\bar w_{\mathcal G}$, receiver
noise is independent across members, and within-group comparisons draw two members at
random. The excess between-group variation is then
$\widehat{X}_{\mathcal G\mathcal G'}=\|\bar w_{\mathcal G}-\bar w_{\mathcal G'}\|_\kappa^2$, and
\[
 \widehat{L}^e=\frac12\sum_{\mathcal G,\mathcal G'}\pi_{\mathcal G}\pi_{\mathcal G'}\widehat{X}_{\mathcal G\mathcal G'}
 =L^e-\sum_{\mathcal G}\pi_{\mathcal G}\sum_{g\subseteq \mathcal G}\frac{\pi_g}{\pi_{\mathcal G}}\|w_g-\bar w_{\mathcal G}\|_\kappa^2\leq{L^e}\leq J^q(\gamma).
\]
If banks respond differently from one another, some systematic variation is counted
within groups rather than between them. The amount subtracted from $L^e$ is exactly
the exposure dispersion hidden within observed groups (the proof of
Proposition~\ref{prop:outgroup}). We obtain a more conservative lower bound. The first inequality is an equality
exactly when observed groups hide no exposure dispersion. Recovering the value itself
also requires equality in the welfare bound, as under the linear-cost common-support
conditions of Theorem~\ref{thm:specialisationvalue}.
The statistical identity under independent receiver noise also captures exposure
dispersion arising from other mechanisms. If members of a group share reading
mistakes, those errors contribute to between-group variation and require separate
treatment.
\section{Conclusion}\label{sec:conclusion}
Banks and bond funds may wish to match the same market and still find it worth
reading different sources: what each reads well need not be what best predicts
the market. Stronger coordination can change what they read together, but with
linear costs and a fixed common support it leaves the
differences in their reliance unchanged. When only some players can adjust,
coordination can drive their portfolios further apart. Even arbitrarily strong
coordination eliminates specialisation only if the same portfolio minimises
the cost of attention and misreading for almost every player.

Do more similar responses to news mean better decisions? Players can respond
more alike without agreeing more or learning more accurately. Collective error,
exposure dispersion and independent misreading account for different parts of
decision error. Beliefs depend on reading precision as well, so polarisation
in beliefs can change even when differences in decision weights do not. Policies
that reduce action polarisation by the same amount can have different effects
on agreement and accuracy.

Requiring common weights costs players at least their equilibrium exposure
dispersion. With linear costs and a common support, the best common portfolio
costs exactly that much in extra attention expenditure, without improving
agreement or accuracy.
With independent receiver noise, excess between-group action variation bounds
this value without attention data. For organisations with common goals but
different expertise, more uniform responses need not be better responses.

\clearpage

\appendix
\small 

\section{Omitted proofs}\label{app:proofs}
\paragraph*{Proof of Theorem~\ref{thm:generalcost}.}

In addition to the assumptions in Section~\ref{sec:model}, assume that $(\ell,z)\mapsto C_\ell(z)$ is a measurable normal integrand, with finite-loss feasibility:
\begin{equation}
 \bar J(w^{\mathrm f})<\infty\qquad\text{for some }w^{\mathrm f}\in\mathcal W.
 \label{eq:aggregateproperness}
\end{equation}
Convexity and finite-cost observation of each source ensure a strictly positive feasible attention vector. All individual claims hold almost everywhere across players; action rules are identified up to almost-sure equality under the distribution of their observations conditional on the fundamental. Under the diffuse-prior convention, actions minimise posterior expected loss under the improper uniform prior, and attention choices are compared through the resulting expected loss conditional on $\theta$. For equivariant rules this loss is independent of $\theta$; in the nonlinear example below attention is optimal at every $\theta$. Since $\gamma<1$, finite aggregate conditional expected loss implies square-integrable action errors. On the Fubini extension specified in Section~\ref{sec:model}, the exact law of large numbers conditional on the common shocks gives, for finite-loss deterministic linear portfolios, $\int_0^1w_{i\ell}\varepsilon_{i\ell}\dd\ell=0$ almost surely.

For rules of the form \eqref{eq:linearactindividual}, independence and exact aggregation give
\begin{align*}
 \E[(a_\ell-\theta)^2\mid\theta]
   &=\sum_i w_{i\ell}^2(\kappa_i^2+\xi_i^2/z_{i\ell}),\\
 \E[(a_\ell-\bar a)^2\mid\theta]
   &=\sum_i w_{i\ell}^2\xi_i^2/z_{i\ell}
     +\sum_i\kappa_i^2(w_{i\ell}-\bar w_i)^2.
\end{align*}
Combining them with their respective payoff weights yields the expected
quadratic loss, conditional on $\theta$, given $w_\ell,z_\ell,\bar w$:
\begin{equation}
        \sum_{i=1}^n
        \left[
        w_{i\ell}^2\left((1-\gamma)\kappa_i^2
                         +\frac{\xi_i^2}{z_{i\ell}}\right)
        +\gamma(w_{i\ell}-\bar w_i)^2\kappa_i^2
        \right].
        \label{eq:lossindividual}
\end{equation}

\emph{Gaussian best responses.}
The posterior first-order condition from \eqref{eq:payoff} is
\begin{equation}
        a_\ell
        =(1-\gamma)\E[\theta\mid\calI_\ell(z_\ell)]
        +\gamma\E[\bar a\mid\calI_\ell(z_\ell)].
        \label{eq:actionFOC}
\end{equation}

For every observed source, define
\[
    \sigma_{i\ell}^2=\kappa_i^2+\frac{\xi_i^2}{z_{i\ell}},
    \qquad
    \psi_{i\ell}=\frac{1}{\sigma_{i\ell}^2}.
\]
For an unobserved source set $\psi_{i\ell}=0$; then $\sum_i\psi_{i\ell}>0$.
Thus $0\leq \kappa_i^2\psi_{i\ell}\leq1$.

Given a conjectured population portfolio $\bar w\in\D$ and any admissible attention vector, Gaussian updating under the diffuse prior gives
\[
    \E[\theta\mid\calI_\ell]
      =\frac{\sum_i \psi_{i\ell}x_{i\ell}}{\sum_i\psi_{i\ell}},
\]
and, for each observed source,
\[
    \E[\eta_i\mid\calI_\ell]
      =\kappa_i^2\psi_{i\ell}
       \left(
       x_{i\ell}
       -\frac{\sum_{i'} \psi_{i'\ell}x_{i'\ell}}{\sum_{i'}\psi_{i'\ell}}
       \right).
\]
The conditional mean of the sender noise from an
unobserved source is zero.

Substitution into \eqref{eq:actionFOC} yields
$a_\ell=\sum_iw_{i\ell}(\bar w)x_{i\ell}$, where
\begin{equation}
\begin{aligned}
    w_{i\ell}(\bar w)
       &=\gamma \kappa_i^2\psi_{i\ell}\bar w_i+\psi_{i\ell}\lambda_\ell(z_\ell;\bar w),\\
    \lambda_\ell(z_\ell;\bar w)
       &=\frac{1-\gamma\sum_i \kappa_i^2\psi_{i\ell}\bar w_i}{\sum_i\psi_{i\ell}}.
\end{aligned}
\label{eq:fixedAttentionDirectWeights}
\end{equation}
Since $\kappa_i^2\psi_{i\ell}\leq1$ and $\gamma<1$, the multiplier is positive. The weights therefore lie in $\D$ and are positive precisely when $\psi_{i\ell}>0$.

The same formula uniquely minimises the fixed-attention
quadratic loss \eqref{eq:lossindividual}, given 
population portfolio $\bar w$, over the affine hyperplane $\sum_iw_i=1$,
with zero weights on unobserved sources: since $\psi_{i\ell}=1/\sigma_{i\ell}^2$, the first line of
\eqref{eq:fixedAttentionDirectWeights} is its first-order condition
$\sigma_{i\ell}^2w_{i\ell}-\gamma\kappa_i^2\bar w_i=\lambda_\ell(z_\ell;\bar w)$, and
$\lambda_\ell(z_\ell;\bar w)$ is the normalised multiplier of the adding-up constraint.

The conditional minimisation of quadratic loss is strictly convex in the
action, so this Gaussian response is optimal among all observation-dependent
rules. This holds for each admissible attention choice, including deviations
from equilibrium attention.

\emph{The potential.}
At a realised state and action profile with finite losses, aggregate quadratic loss is
\begin{equation}
 P^\gamma(a;\theta)=(1-\gamma)\int_0^1(a_\ell-\theta)^2\dd\ell
       +\frac{\gamma}{2}\int_0^1\int_0^1(a_\ell-a_{\ell'})^2\dd\ell'\dd\ell.
 \label{eq:actionpotential}
\end{equation}
Its first variation is $2(1-\gamma)(a_\ell-\theta)+2\gamma(a_\ell-\bar a)$, since $\int(a_\ell-\bar a)\dd\ell=0$. This coincides with the marginal private loss in \eqref{eq:payoff}; individual costs add separable terms.

Taking the conditional expectation and adding attention costs gives
\begin{equation}
\begin{split}
 P^\gamma(w,z)={}&\int_0^1\|w_\ell\|_\kappa^2\dd\ell
        -\gamma\|\bar w\|_\kappa^2\\
 &+\int_0^1\left[\sum_i\frac{\xi_i^2 w_{i\ell}^2}{z_{i\ell}}
                           +C_\ell(z_\ell)\right]\dd\ell.
\end{split}
\label{eq:jointpotential}
\end{equation}
The expression also holds for finite-loss signed linear rules with weights summing to one. Minimising in $z$ by \eqref{eq:Phi} yields \eqref{eq:potentialJ}, or equivalently
\begin{equation}
 P^\gamma(w)=\int_0^1\|w_\ell\|_\kappa^2\dd\ell-\gamma\|\bar w\|_\kappa^2+\bar J(w).
 \label{eq:reducedpotential}
\end{equation}
The measurable selection established below justifies the minimisation over attention profiles. The reduced individual loss \eqref{eq:generalQ} is strongly convex with modulus $2\min_i\kappa_i^2$. Its simplex conditions are
\begin{equation}
 \kappa_i^2(w_{i\ell}-\gamma\bar w_i)+\tfrac12 s_{i\ell}
 \begin{cases}=\lambda_\ell,&w_{i\ell}>0,\\\geq \lambda_\ell,&w_{i\ell}=0,\end{cases}
 \qquad s_\ell\in\partial J_\ell(w_\ell).
 \label{eq:generalKKT}
\end{equation}
Here $2\lambda_\ell$ is the multiplier on total source weight. Averaging the conditional losses above and decomposing the squared portfolio norm into its mean and centred parts gives \eqref{eq:ADK} and \eqref{eq:potentialJ}.

\emph{Properties of the implementation loss.}
The closed perspective in \eqref{eq:Phi} is jointly lower semicontinuous and convex.
Adding $C_\ell$ preserves these properties. The positive feasible vector gives
finite objective at every $w\in\R^n$. Coercivity of $C_\ell$ and nonnegativity
of the noise terms give bounded sublevel sets in $z$; thus lower semicontinuity
implies attainment. Partial minimisation of the jointly convex objective gives
convexity, and finiteness on $\R^n$ gives continuity. The objective is a
measurable normal integrand in $(w,z)$; measurable minimisation over the finite
dimensional attention space \citep[Ch.~14]{RockafellarWets1998}, with nonempty compact
argmin sets, gives a
measurable value and measurable minimisers when composed with any measurable
$w_\ell$. Equivalently the value integrand is measurable in $\ell$ and
continuous in $w$. Integration of nonnegative functions preserves convexity.
Norm lower semicontinuity follows from Fatou's lemma along an almost-everywhere
convergent subsequence of any norm-convergent sequence with finite liminf;
convexity then gives weak lower semicontinuity of $\bar J$ on $L^2$.

\emph{Optimal implementation.}
For any admissible fixed $z_\ell$, the explicit Gaussian response
\eqref{eq:fixedAttentionDirectWeights} is the unique affine-linear optimum,
and it belongs to $\D$. Hence allowing signed weights cannot lower the optimum
relative to minimisation over $\D$. For an optimal reduced response on $\D$
choose any attaining attention vector. If the
weights were not the fixed-attention Gaussian optimum, replacing them by that
optimum would strictly improve the joint objective and thereby contradict
optimality of the reduced response. The positivity of the Gaussian formula
establishes the claimed support equality. The same argument applies to any
affine optimum since every fixed-attention minimisation is unique.

\emph{Linearity under translation equivariance.}
Fix attention and let $D_\ell$ collect the differences between the observed signals and the first observed signal. Equivariant rules are that signal plus a function of $D_\ell$; their action errors therefore depend only on noises. Under the flat prior, changing variables from $\theta$ to the reference signal leaves the noise law unchanged, so the posterior law of the noises is their ordinary probability law conditional on $D_\ell$. Equation~\eqref{eq:actionFOC} preserves equivariance and gives the unrestricted posterior optimum.

For any two equivariant profiles $a,a'$ with square-integrable errors, the difference of their best responses is $\gamma\E[\bar a'-\bar a\mid D_\ell]$. Jensen's inequality twice gives
\begin{equation}
 \int_0^1\E[(\gamma\E[\bar a'-\bar a\mid D_\ell])^2]\dd\ell
 \leq\gamma^2\E[(\bar a'-\bar a)^2]
 \leq\gamma^2\int_0^1\E[(a'_\ell-a_\ell)^2]\dd\ell.
 \label{eq:equivariantcontraction}
\end{equation}
Expectations here are under the ordinary noise law, not the improper prior.

Let $a$ be a finite-loss equilibrium and start the fixed-attention best-response iteration from the posterior mean $a'_\ell=\sum_i\psi_{i\ell}x_{i\ell}/\sum_i\psi_{i\ell}$. Its Gaussian error has mean zero and is independent of $D_\ell$ (their covariance vanishes). Since $a_\ell-a'_\ell$ depends only on $D_\ell$,
\[
 \E[(a_\ell-\theta)^2]=1/\sum_i\psi_{i\ell}+\E[(a_\ell-a'_\ell)^2].
\]
The starting errors are thus square integrable.
All iterates have simplex-valued linear rules by \eqref{eq:fixedAttentionDirectWeights}, and \eqref{eq:equivariantcontraction} gives convergence to $a$ in the aggregate error $L^2$ norm.
Along a subsequence, convergence holds in each player's noise $L^2$ space for almost every player. At fixed attention, simplex-valued linear rules on the observed sources form a compact, hence closed, subset of that space. Thus $a$ itself has linear rules with weights in $\D$.
\emph{Potential and existence.}
For any two finite-loss profiles $w,w'$ of linear rules whose weights sum to
one, expansion of \eqref{eq:reducedpotential} and \eqref{eq:generalQ} gives
\begin{equation}
\begin{split}
 P^\gamma(w')-P^\gamma(w)={}&\int_0^1
   [L_\ell(w'_\ell;\bar w)-L_\ell(w_\ell;\bar w)]\dd\ell\\
 &-\gamma\|\bar w'-\bar w\|_\kappa^2.
\end{split}
\label{eq:potentialDeviationIdentity}
\end{equation}
This is the finite-variation counterpart of the potential property established
above. The set $\mathcal W$ is closed, convex and bounded in
$L^2([0,1];\R^n)$, hence weakly compact. By weak lower semicontinuity of $\bar J$ and
weak continuity of the mean, $P^\gamma$ is weakly lower semicontinuous;
\eqref{eq:directionalconvexity} gives strong convexity with modulus
$2(1-\gamma)\min_i\kappa_i^2$ in the standard $L^2$ norm. Assumption
\eqref{eq:aggregateproperness} ensures a finite minimum, so there is a unique
minimiser $w^\gamma$ on $\mathcal W$. For any $w\in\mathcal W$ of finite loss,
apply \eqref{eq:directionalconvexity} to $(1-t)w^\gamma+tw$ and use minimality
of $w^\gamma$. Dividing by $t>0$ and letting $t\downarrow0$ gives
\eqref{eq:equilibriumgap}.

\emph{Bayesian optimality.}
At $w=w^\gamma$, let $w'_\ell$ be the unique minimiser of
$L_\ell(\cdot;\bar w)$ on $\D$. It is measurable by the normal-integrand
property and compactness of $\D$, and has finite aggregate loss because its
individual loss is no larger than that at $w_\ell$.
If $w'\ne w$ on a set of positive measure, the integral in
\eqref{eq:potentialDeviationIdentity} is strictly negative, contradicting
minimality. Thus almost every $w_\ell$ is a reduced best response.
Choose measurable implementing attention as above.
By optimal implementation, the resulting weights are positive exactly
on the observed sources. Exact aggregation makes the population action
consistent with $\bar w$. For any admissible attention deviation,
the Gaussian response \eqref{eq:fixedAttentionDirectWeights} gives the unique optimal action among all
observation-dependent rules, with weights in $\D$. Reduced optimality
therefore rules out every such joint deviation. This establishes existence
in the original game, not merely optimality within the linear class.

\emph{Linearity and uniqueness.}
Let $(a,z)$ be any equilibrium with finite aggregate conditional expected loss
in the translation-equivariant class. Holding its attention profile fixed,
its action rules must be a fixed-attention Bayesian equilibrium. By the fixed-attention contraction argument, they are linear with weights in $\D$.
Each player's attention must minimise her implementation loss, and her weights
must minimise $L_\ell(\cdot;\bar w)$ on the full affine hyperplane of weights
summing to one: any alternative there can be implemented by an attaining
attention vector and used as a linear deviation. The individual loss is
$\|w_\ell\|_\kappa^2$ plus a convex function, so the segment argument used
above gives
\[
 L_\ell(w'_\ell;\bar w)-L_\ell(w_\ell;\bar w)
 \geq\|w'_\ell-w_\ell\|_\kappa^2.
\]
Substituting into \eqref{eq:potentialDeviationIdentity} and decomposing the
squared norm into its mean and centred parts gives
\begin{equation}
\begin{split}
 P^\gamma(w')-P^\gamma(w)\geq{}&
 (1-\gamma)\|\bar w'-\bar w\|_\kappa^2
 +\|\tilde w'-\tilde w\|_{L^2_\kappa}^2.
\end{split}
\label{eq:strongbound}
\end{equation}
The constructed equilibrium is optimal against signed linear deviations, so
this bound applies in both directions between it and any other equivariant
equilibrium with finite aggregate loss, whose rules we have just shown to be
linear. Adding the inequalities forces both the mean and the centred differences
to vanish. Thus every such equilibrium has portfolio $w^\gamma$.
A reduced equilibrium on $\D$ has finite loss by pointwise comparison with
$w^{\mathrm f}$ in \eqref{eq:aggregateproperness}, since the quadratic terms
are bounded on $\D$. By optimal implementation and the Gaussian best-response
formula, its implementing attention and actions form an equilibrium of the
original game, so the same uniqueness conclusion applies.

Finally, if two attention vectors implement the same equilibrium portfolio,
their midpoint is feasible. Strict convexity of $\xi_i^2w_{i\ell}^2/z_{i\ell}$
on every active coordinate, together with convexity of the other terms,
forces agreement on all active coordinates. The support equality forces both attention vectors to vanish elsewhere, giving uniqueness
almost everywhere. The convex subgradient conditions on the simplex are
\eqref{eq:generalKKT}, by finiteness and continuity of $J_\ell$ and the
convex sum rule.

\emph{Group reduction.}
For given $\bar w$, all members of a group solve the same strictly convex
problem \eqref{eq:generalQ}; Theorem~\ref{thm:generalcost} ensures a unique
implementing attention vector at equilibrium. If two groups' implementation losses differ
only by a constant on the simplex, their problems \eqref{eq:generalQ} have the same
minimiser for every $\bar w$, so their equilibrium weights coincide.

\emph{Scope of uniqueness: bounded deviations from linearity.}
The bounded-deviation restriction of \citet{DewanMyatt2008}, discussed by \citet[footnote~6]{MyattWallace2012}, gives the same unique equilibrium. With two or more observations the two classes are non-nested: equivariance permits unbounded nonlinear responses to signal differences, while bounded deviations permit bounded nonlinear responses to the absolute level. Replace the fixed-attention contraction argument by the following. Write $a_\ell=a'_\ell+\delta a_\ell$, where $a'_\ell$ is linear and the measurable residual satisfies $\int_0^1\|\delta a_\ell\|_\infty\dd\ell<\infty$.
The comparison coefficients are integrable: at $\theta=0$, the conditional first absolute moment of a linear Gaussian rule bounds its coefficient norm below by a positive constant, and $a_\ell$ and the residual have integrable first moments. Thus $\bar a'$ is linear and $\delta\bar a$ is bounded. Gaussian updating preserves both properties, so the unrestricted posterior optimum also belongs to the bounded-deviation class. In \eqref{eq:actionFOC}, equating the linear and bounded parts (a bounded linear function on the full signal space vanishes) yields $\delta a_\ell=\gamma\E[\delta\bar a\mid\calI_\ell]$. Replace the $L^2$ estimate \eqref{eq:equivariantcontraction} by
\[
 \int_0^1\|\delta a_\ell\|_\infty\dd\ell
 \leq\gamma\int_0^1\|\delta a_\ell\|_\infty\dd\ell.
\]
The residual vanishes. Summing the linear coefficients in \eqref{eq:actionFOC} gives their sum as $1-\gamma+\gamma\sum_i\bar w_i$; averaging gives $\sum_i\bar w_i=1$, hence each rule is equivariant. The preceding linearity and uniqueness arguments now apply unchanged. Existence follows from the same linear equilibrium.

\emph{Nonlinear equilibria.} For $0<\gamma<1$, take one source with $\kappa_1=\xi_1=1$ and cost
\[
 C_\ell(z_\ell)=\begin{cases}0,&0\leq z_\ell\leq1,\\+\infty,&z_\ell>1.\end{cases}
\]
This satisfies the general-cost assumptions and admits a finite-loss linear profile. Put $k=\sqrt{\log(1/\gamma)}$. For each $b\geq0$ consider
\begin{equation}
 z_\ell=1,\qquad a_\ell(x_{1\ell})=x_{1\ell}+b\exp(kx_{1\ell}).
 \label{eq:nonlinearexample}
\end{equation}
\emph{Optimal actions.} Suppress the source index. Exact aggregation gives $\bar a=\bar x+b\exp(k\bar x+k^2/2)$, where $\bar x=\theta+\eta$. Under the diffuse prior, $\bar x\mid x_\ell\sim\mathcal N(x_\ell,1)$ and $\E[\theta\mid x_\ell]=x_\ell$. The posterior optimum \eqref{eq:actionFOC} is therefore $x_\ell+\gamma b\exp(kx_\ell+k^2)=a_\ell(x_\ell)$, since $\gamma\exp(k^2)=1$.

\emph{Optimal attention.} For a unilateral attention deviation $0<z'_\ell\leq1$, put $v=1/z'_\ell\geq1$. The posterior optimum against the unchanged population is $x_\ell+\gamma b\exp(kx_\ell+k^2(1+v)/2)$. Completing the square in \eqref{eq:payoff}, the only attention-dependent action loss is the squared distance to $(1-\gamma)\theta+\gamma\bar a$. For fixed $\theta$ set $h=\gamma b\exp(k\theta+k^2/2)$. The deviation's error relative to this target is
\[
 (1-\gamma)\eta+\varepsilon_\ell+h\exp(k\eta)\big(\exp(k\varepsilon_\ell+k^2v/2)-1\big).
\]
Here $\eta\sim\mathcal N(0,1)$ and $\varepsilon_\ell\sim\mathcal N(0,v)$ are independent. Gaussian exponential moments give the conditional expected squared error
\begin{align*}
 &(1-\gamma)^2+v\\
 &\quad+2hk\exp(k^2/2)\big[(1-\gamma)(\exp(k^2v)-1)+v\exp(k^2v)\big]\\
 &\quad+h^2\exp(2k^2)\big[\exp(3k^2v)-2\exp(k^2v)+1\big].
\end{align*}
This is finite for each $\theta,v$ and strictly increasing in $v$: $h\geq0$ and the derivative of the last bracket is $k^2\exp(k^2v)(3\exp(2k^2v)-2)>0$. Thus $z'_\ell=1$ minimises conditional loss at every $\theta$; zero attention is inadmissible.

\emph{Admissibility and multiplicity.} All rules in \eqref{eq:nonlinearexample} are equilibria with finite aggregate conditional losses at every fundamental. For $b>0$ they violate both restrictions and their losses are not uniformly bounded over $\theta$; $b=0$ is the linear equilibrium, unique in the equivariant class by the preceding argument.

\paragraph*{Proof of Proposition~\ref{prop:interiorneutrality}.}

For linear costs, $c_{i\ell}\in L^2([0,1])$ for all $i$ suffices for finite aggregate implementation loss. Writing $e_{i\ell}=p_{i\ell}z_{i\ell}$, \eqref{eq:effectivecost} gives $\Var(\varepsilon_{i\ell})=c_{i\ell}^2/e_{i\ell}$. Substituting \eqref{eq:PhiCommonBenchmark} into \eqref{eq:generalKKT} gives the marginal-loss operator $\kappa_i^2(w_{i\ell}-\gamma\bar w_i)+c_{i\ell}$, strongly monotone by the directional gap. Solving the complementary-slackness conditions gives \eqref{eq:groupweightintuition}.
This proves (a). The zero population means of the centred quantities eliminate the cross terms in the linear implementation term, giving \eqref{eq:commonrelative}.

\emph{Common and relative portfolios.} On a fixed common support $S$, average and subtract the active conditions:
\begin{equation*}
 (1-\gamma)\kappa_i^2\bar w_i=\bar\lambda-\bar c_i,
 \qquad \kappa_i^2\tilde w_{ig}=\tilde\lambda_g-\tilde c_{ig}.
\end{equation*}
The adding-up constraints give
\[
 \bar\lambda=c^{\mathrm{mv}}+\frac{1-\gamma}{\sum_{i\in S}\kappa_i^{-2}},
 \qquad \tilde\lambda_g=\sum_{i\in S}w_i^{\mathrm{mv}}\tilde c_{ig}.
\]
These yield \eqref{eq:acmean} and \eqref{eq:comparativeadvantagebody}. In particular, the relative weights and $L^e$ are constant throughout the fixed-support regime, and differentiating the mean gives \eqref{eq:weightcoordresponse}. Multiplying the centred conditions by $\pi_g\tilde w_{ig}$ and summing gives $\sum_{i,g}\pi_g\tilde c_{ig}\tilde w_{ig}=-L^e$, because $\sum_i\tilde w_{ig}=0$. Substitution into $L^r=\sum_{i,g}\pi_gc_{ig}w_{ig}$ gives \eqref{eq:interiorD}.

\emph{Part (c).} The shift adds the constant $2\sum_g\pi_g \delta c_g$ to the reduced potential on the
product of simplexes. Its unique weights are unchanged. The optimal attention
formula and $L^r_g=\sum_ic_{ig}w_{ig}=L^a_g$ give the stated changes. Publicity
follows from the conditional observation variances; inactive sources remain inactive.

\paragraph{Global cost dominance (part d).}
For arbitrary supports, \eqref{eq:groupweightintuition} gives
\[
 \kappa_i^2w_{ig}=[\gamma\kappa_i^2\bar w_i+\lambda_g-c_{ig}]_+.
\]
Hold the equilibrium multipliers $\lambda_g$ fixed and average over groups. The
mapping of a nonnegative scalar $t$ to $\sum_g\pi_g[\gamma t+\lambda_g-c_{ig}]_+$
is monotone and is a contraction with constant $\gamma<1$. Its unique fixed point is
$\kappa_i^2\bar w_i$. If $c_{ig}\leq c_{jg}$ for all $g$, the mapping for $i$ dominates
that for $j$ pointwise. Iterating the former from the fixed point for $j$ yields an
increasing sequence converging to the fixed point for $i$. Thus
$\kappa_i^2\bar w_i\geq\kappa_j^2\bar w_j$, and the group first-order conditions give
$\kappa_i^2w_{ig}\geq\kappa_j^2w_{jg}$.

\paragraph{Common-cost benchmark.}
Symmetry and uniqueness give $w_{i\ell}=\bar w_i=w_i$; setting these equal in \eqref{eq:groupweightintuition} gives \eqref{eq:MWbenchmarkweights}.
The left-hand side of
\(\sum_i(\lambda-c_i)_+/\kappa_i^2=1-\gamma\) is continuous and strictly
increasing in \(\lambda\) whenever the active set is non-empty, whereas the right-hand
side decreases in \(\gamma\). Hence \(\lambda\) is weakly decreasing and sources can
leave, but cannot enter, as coordination strengthens. If \(c_{i^*}\) is the
unique minimum, then \(\lambda\downarrow{c}_{i^*}\) as \(\gamma\to1\), implying
\(w_{i^*}\to1\) and \(w_{i'}\to0\) for \(i'\neq i^*\).

\paragraph{Common quadratic curvature.}
A common quadratic curvature preserves the separation in \eqref{eq:commonrelative}.
Suppose the implementation loss on the simplex has the form
$J_g(w)=w^\top H w+2\phi_g^\top w$ plus a constant, with the same symmetric positive-semidefinite
matrix $H$ for every group. Over a range of $\gamma$ on which all groups share a fixed
support, the relative weights $\tilde w_g$ are again independent of $\gamma$ (with $H$ restricted to
that face). Indeed,
$\sum_g\pi_g w_g^\top H w_g=\bar w^\top H\bar w+\sum_g\pi_g \tilde w_g^\top H \tilde w_g$;
the linear terms separate as before, and the relative part is strictly convex
and independent of $\gamma$; its solution is linear in $\tilde\phi_g=\phi_g-\sum_{g'}\pi_{g'}\phi_{g'}$,
so the constraint $\sum_g\pi_g \tilde w_g=0$ is automatically satisfied by the solution. Such implementation losses arise, for example, from
the separable costs $C_g(z)=\sum_i\phi_{ig}^2z_i/(\xi_i^2-H_{ii}z_i)$ when $H_{ii}z_i<\xi_i^2$ for every $i$
(and $+\infty$ otherwise), with $\phi_{ig}>0$ and $H_{ii}\ge0$. These yield
$J_g(w)=\sum_i(H_{ii}w_i^2+2\phi_{ig}w_i)$, a diagonal $H$, and optimal attention
$z_{ig}=\xi_i^2w_{ig}/(\phi_{ig}+H_{ii}w_{ig})$; $H=0$ returns the linear specification
with $\phi_{ig}=c_{ig}$.

\paragraph{Fixed attention resources.}

A fixed budget of listening time is the specification of \citet{DewanMyatt2008}. For group $g$, suppose attention resources
satisfy $\sum_i p_{ig}z_{ig}\leq B_g$, with $B_g>0$. In this budget-only model the
implementation loss is
\begin{equation}
 J^B_g(w_g)=\frac{(\sum_ic_{ig}w_{ig})^2}{B_g}.
 \label{eq:budgetbody}
\end{equation}
The budget is exhausted to minimise receiver noise, and each active source receives the
following share of it:
\begin{equation}
 \frac{p_{ig}z_{ig}}{B_g}=\frac{c_{ig}w_{ig}}{\sum_{i'}c_{i'g}w_{i'g}}.
 \label{eq:budgetshare}
\end{equation}
A weighted resource constraint has a marginal-cost interpretation via its Lagrange multiplier: for $\sum_i h_{i\ell}z_{i\ell}\leq B_\ell$, the multiplier $\mu_\ell$ gives shadow prices $p_{i\ell}=\mu_\ell h_{i\ell}$ at an optimum. Unlike the unconstrained cost functions above, the fixed-budget cost is the indicator of the compact convex set $\{z\geq0:\sum_i p_{ig}z_{ig}\leq B_g\}$. With $e_{ig}=p_{ig}z_{ig}$, Cauchy--Schwarz gives $\sum_i(c_{ig}w_{ig})^2/e_{ig}\geq(\sum_i c_{ig}w_{ig})^2/\sum_i e_{ig}$, with equality at the allocation in \eqref{eq:budgetshare}. This yields \eqref{eq:budgetbody}. The general equilibrium theorem applies for strictly positive budgets and prices. For example, take equal group masses, $\kappa_1^2=\kappa_2^2=1$, $B_M=B_N=4$ and effective costs $c_M=(1,3)$ and $c_N=(3/2,5/2)$. With $d_g=w_{1g}-w_{2g}$ and $\bar d=(d_M+d_N)/2$, the interior first-order conditions from \eqref{eq:budgetbody} are $d_M=\tfrac23(1+\gamma\bar d)$ and $d_N=\tfrac49+\tfrac89\gamma\bar d$. The gap falls from $2/9$ at zero to $16/87$ at $\gamma=1/4$ (where $d_M=68/87$, $d_N=52/87$). Both solutions are strictly interior; heterogeneous implementation curvature changes relative weights without a support transition.

\paragraph*{Proof of Proposition~\ref{prop:sourceprimitives}.}

Use the common and relative active conditions established in the proof of Proposition~\ref{prop:interiorneutrality}.
For a perturbation of $\kappa_i^2$ at fixed costs and $\gamma$, differentiation and
addition show that $\dd(\kappa_j^2w_{jg})$ is independent of $j\in S$ for each $g$.
Since $\sum_{j\in S}\dd w_{jg}=0$, writing
$\dd w_{jg}=(\dd(\kappa_j^2w_{jg})-\mathbf{1}_{\{j=i\}}w_{ig}\dd\kappa_i^2)/\kappa_j^2$
and summing gives
\[
 \dd(\kappa_j^2w_{jg})=w_i^{\mathrm{mv}}w_{ig}\dd\kappa_i^2.
\]
This proves \eqref{eq:sourceaccuracyderivative}. For a perturbation of the costs of
source $i$ at fixed variances, the adding-up conditions yield
$\dd\bar\lambda=w_i^{\mathrm{mv}}\dd\bar c_i$ and
$\dd\tilde\lambda_g=w_i^{\mathrm{mv}}\dd\tilde c_{ig}$. Hence
\begin{align*}
 \dd\bar w_j&=\frac{w_i^{\mathrm{mv}}-\mathbf{1}_{\{j=i\}}}{(1-\gamma)\kappa_j^2}\dd\bar c_i,\\
 \dd\tilde w_{jg}&=\frac{w_i^{\mathrm{mv}}-\mathbf{1}_{\{j=i\}}}{\kappa_j^2}\dd\tilde c_{ig}.
\end{align*}
Adding and using $\dd\tilde c_{ig}=\dd c_{ig}-\dd\bar c_i$ proves
\eqref{eq:sourcecostderivative}; \eqref{eq:crossgroupcostderivative} follows from
$\dd\bar c_i=\pi_{g'}\dd c_{ig'}$ for a change confined to group $g'$. On a support
with at least two sources, $0<w_i^{\mathrm{mv}}<1$, giving the stated signs.

For a reduction in one effective cost, compare the optimality inequalities for the two linear potentials before and after the change. Adding them yields $(c'_{ig}-c_{ig})(w'_{ig}-w_{ig})\leq0$ (the positive group mass cancels), giving global own-weight monotonicity. 

\paragraph{Fixed supports.}
Differentiating the active conditions of \eqref{eq:groupweightintuition} on a fixed
support profile $S_g$ gives, holding group masses fixed,
\begin{align}
 \kappa_i^2(\dd w_{ig}-\gamma\dd\bar w_i)
 &=\dd\lambda_g-\dd c_{ig}+\kappa_i^2\bar w_i\dd\gamma
 -(w_{ig}-\gamma\bar w_i)\dd\kappa_i^2,\qquad i\in S_g,\label{eq:activecomparative}\\
 \sum_{i\in S_g}\dd w_{ig}&=0,\qquad
 \dd\bar w_i=\sum_{g:i\in S_g}\pi_g\dd w_{ig}.\notag
\end{align}
Divide \eqref{eq:activecomparative} by $\kappa_i^2$ and sum over $S_g$.
The group multiplier response is
\[
 \dd\lambda_g=\frac{\displaystyle\sum_{i\in S_g}\left[
 \frac{\dd c_{ig}}{\kappa_i^2}-\gamma\dd\bar w_i-\bar w_i\dd\gamma
 +(w_{ig}-\gamma\bar w_i)\frac{\dd\kappa_i^2}{\kappa_i^2}\right]}
 {\displaystyle\sum_{i\in S_g}\kappa_i^{-2}}.
\]
Substitute this expression in \eqref{eq:activecomparative} and average by source to obtain
a system with one unknown per population weight. The Hessian of the potential restricted
to the group adding-up constraints is positive definite for $\gamma<1$. The original
system and its eliminated form therefore determine the same unique response.

\paragraph*{Proof of Proposition~\ref{prop:nestedsupports}.}

On a given face, the coefficients of the level system depend affinely on $\gamma$, with
constant right-hand side at fixed costs. Its unique solution is rational in $\gamma$;
at fixed $\gamma$ it is affine in costs. The inequalities defining that face are rational
or affine in the varying scalar. After clearing nonvanishing denominators, each has finitely
many roots unless identically zero; an identically binding inequality imposes a constant
condition rather than generating further transitions. Finitely many faces thus give a finite
partition into intervals and endpoints. Continuity follows from strict convexity and compactness
of the feasible portfolio set. The examples in Section~\ref{subsec:activecomparative} and
the illustration ``\nameref{ex:populationentry}'' follow by substitution in this system and the inactive inequalities.

For (b), the multiplier formula in the proof of Proposition~\ref{prop:interiorneutrality}(b) decreases with $\gamma$. Outside a common support $\bar w_i=0$, so the selection inequalities remain satisfied. Within the support, \eqref{eq:weightcoordresponse} identifies the weights that fall; the first transition must therefore be an exit.

Fix a support profile $S_g$ and restrict the potential to its face. Write the objective as
$(1-\gamma)L^c+L^e+2t\sum_{i,g}\pi_gc_{ig}w_{ig}$, with the $c_{ig}$ fixed at their
original levels. At $t=0$ the optimum on the face satisfies
$w_{ig}=[\gamma\bar w_i+\lambda_g/\kappa_i^2]_+$ for $i\in S_g$.
If $\lambda_g\leq0$, summation gives $1\leq\gamma\sum_{i\in S_g}\bar w_i\leq\gamma<1$.
Thus $\lambda_g>0$ and the optimum is strictly positive on each allowed support.
The equality-constrained optimum on this face is affine in $t$. Starting from a global
optimum at $t_0>0$ on this face, the equality-constrained solution for $0\leq t<t_0$ is the
convex combination with coefficients $t/t_0$ and $1-t/t_0$ of that optimum and the zero-cost
restricted optimum. It therefore retains all positive weights. Until an inactive inequality
is violated, this is the global optimum. At a transition continuity preserves the old
positive weights, and the same argument applies to the enlarged face on the next interval
(using the limiting optimum there, which may have zero weights on the newly entering sources).
Finiteness of transitions establishes nesting. At $t=0$ on the full menu, the unique minimiser
of the quadratic potential is the common minimum-variance portfolio; continuity gives
convergence and full support for sufficiently small $t$. Finally, comparing the two
optimality inequalities at $t'<t$ shows that the unscaled linear cost term is weakly higher
at $t'$ and that the quadratic part is weakly lower.

Scaling all sender variances multiplies the quadratic part of the potential by the same factor; division by that factor gives the equivalent effective-cost scaling in (c).
\paragraph{Unequal-mass regime conditions.} For the one-sided corner of \eqref{eq:minoritygap}, the precise conditions are
\begin{equation}
   \gamma-1<\alpha_N<1-(1-2\pi_M)\gamma,
   \qquad \alpha_M+\alpha_N+d_N\geq1.
   \label{eq:unequalmassregime}
\end{equation}

The restrictions $-1<d_N<1$ give the two strict bounds on $\alpha_N$
in \eqref{eq:unequalmassregime}. Group $M$ remains at source 1 when
$\alpha_M+\gamma\bar d\geq1$; substituting
$\gamma\bar d=d_N+\alpha_N$ gives the remaining condition.
Since $1-d_N>0$, differentiating yields
\[
   \operatorname{sgn}\frac{\mathrm dL^e}{\mathrm d\gamma}
      =\operatorname{sgn}\bigl((1-\pi_M)\alpha_N-\pi_M\bigr).
\]
If $\pi_M\geq1/2$, interiority requires
$\alpha_N<1+(2\pi_M-1)\gamma\leq2\pi_M
\leq\pi_M/(1-\pi_M)$, so strict growth is impossible.
For complete segregation, $\bar d=2\pi_M-1$ and the corner
conditions are $\alpha_M+\gamma\bar d\geq1$ and
$-\alpha_N+\gamma\bar d\leq-1$, giving
\eqref{eq:unequalmasssegregation}.

\paragraph{Verification of the two-group entry illustration.}
For the crossed-cost economy in Section~\ref{sec:example}, at opposite corners $(d_M,d_N)=(1,-1)$, $\bar d=3/5$. The first corner condition always holds, and the second is $3\gamma/5-11/10\leq-1$, i.e. $\gamma\leq1/6$. For $\gamma>1/6$,
\[
 d_M=1,\qquad d_N=\frac{(4/5)\gamma-11/10}{1-\gamma/5}.
\]
This value is strictly between $-1$ and $1$, and $M$'s corner condition holds because $\bar d\geq3/5$ and $\alpha_M>1$. Thus the minority's support expands from one source to two and the mass-weighted number of sources acquired increases from $1$ to $6/5$.

\paragraph*{Proof of Proposition~\ref{prop:acquisitionmeasures}.}

Part (a) follows from the additive-cost comparison in the proof of Proposition~\ref{cor:levelshift}(c). On a fixed common support, \eqref{eq:acresponse} follows by differentiating the optimal attention formula using \eqref{eq:weightcoordresponse}. The expenditure and precision identities give the coordination responses in (b).
Writing $L^a_g=C_g(z_g)=\sum_i c_{ig}w_{ig}$ for group expenditure at optimal attention, differentiation gives
\begin{align*}
 \frac{\dd L^a_g}{\dd\gamma}&=\frac{1}{(1-\gamma)^2}\sum_{i\in S}\frac{c_{ig}(c^{\mathrm{mv}}-\bar c_i)}{\kappa_i^2},\\
 \frac{\dd(\sum_i z_{ig})}{\dd\gamma}&=\frac{1}{(1-\gamma)^2}\sum_{i\in S}\frac{\xi_i^2(c^{\mathrm{mv}}-\bar c_i)}{c_{ig}\kappa_i^2}.
\end{align*}
Averaging the first across groups replaces $c_{ig}$ by $\bar c_i$. The identity $\sum_{i\in S}(c^{\mathrm{mv}}-\bar c_i)/\kappa_i^2=0$ then gives \eqref{eq:acexpenditure}.

For the absence of a sign, take two equally sized groups, $\kappa_1^2=\kappa_2^2=1$, $\xi_1=\xi_2=1$, $c_M=(0.9,1.1)$ and $c_N=(1.1,0.8)$. At $\gamma=0$ both groups are interior and remain so for a sufficiently small positive interval by continuity. Here $\bar c=(1,0.95)$, so weight shifts toward source 2. Thus $L^a_M$ rises while $L^a_N$ falls; $\sum_i z_{iM}$ falls while $\sum_i z_{iN}$ rises because $z_{ig}=w_{ig}/c_{ig}$. Aggregate raw attention rises in this example since the average reciprocal cost is larger for source 2. With $\xi_1=1$, $\xi_2=1/2$ and prices adjusted to hold the same effective costs, average raw attention instead falls, while the weights and expenditure remain unchanged.

\paragraph{Verification of the expenditure and raw-attention illustration.}
Use the primitives in ``\nameref{ex:acquisitioncorner}''. For $0\leq\gamma<1$, $M$ uses only source 1 and $N$ uses both, with
\[
 d_M=1,\qquad d_N=\frac{\gamma/2-1/2}{1-\gamma/2},\qquad
 d_g=w_{1g}-w_{2g}.
\]
Indeed, $d_N$ lies in $[-1/2,0)$ and satisfies the interior condition $d_N=\gamma(1+d_N)/2-1/2$, while $\gamma(1+d_N)/2+2\geq1$ verifies $M$'s corner. Thus by the unique equilibrium these are the weights. Using $w_{1N}=(1+d_N)/2$, we obtain
\[
 \frac{\dd w_{1N}}{\dd\gamma}=\frac{1}{8(1-\gamma/2)^2}>0,\qquad
 L^a=\tfrac12+\tfrac14w_{1N},\qquad
 \frac{\dd L^a}{\dd\gamma}=\frac{1}{32(1-\gamma/2)^2}>0.
\]
Equivalently $L^a=3/4-(1-d_N)/8$. Expenditure increases from $9/16$ at $\gamma=0$ to $5/8$ in the limit $\gamma\uparrow1$. However $z_{1M}=3$, $z_{1N}=(6/7)w_{1N}$, and $z_{2N}=6(1-w_{1N})$, so
\[
 \sum_{i,g}\pi_g z_{ig}=\tfrac12\{3+(6/7)w_{1N}+6(1-w_{1N})\},\qquad
 \frac{\dd}{\dd\gamma}\sum_{i,g}\pi_g z_{ig}=-\frac{18}{7}\frac{\dd w_{1N}}{\dd\gamma}<0.
\]
Raw attention falls from $27/7$ to $45/14$.

For the technology comparisons preceding the proposition and the clarity result in (c), the global own-weight comparison in Proposition~\ref{prop:sourceprimitives}(c), together with $z_{ig}=\xi_i w_{ig}/\sqrt{p_{ig}}$, proves the global own-price response, strictly if the initial weight is positive. On a fixed common support, $z_{jg}=\xi_j^2 w_{jg}/c_{jg}$ and acquired precision is $w_{jg}/c_{jg}$. Apply the derivatives in Proposition~\ref{prop:sourceprimitives}, holding the other primitives fixed as specified. In particular $c_{ig}=\xi_i\sqrt{p_{ig}}$ and $z_{ig}=\xi_i w_{ig}/\sqrt{p_{ig}}$, so the product rule gives \eqref{eq:claritythreshold}. The own weight is affine in $\xi_i$ with negative slope for a support of at least two sources; hence own raw attention is a concave quadratic there (linear in the single-source case). A clarity improvement lowers $c_{ig}$ in every group and weakly raises $w_{ig}$ on the common support, so acquired receiver precision $w_{ig}/c_{ig}$ strictly increases on the active source.

\paragraph*{Proof of Theorem~\ref{thm:stronggeneral}.}

Define
\begin{equation}
 O=\argmin_{w\in\mathcal W}P^1(w),\quad
 \Sigma_\ell=\argmin_{\D}J_\ell.
 \label{eq:strongdefs}
\end{equation}

If the common cheapest
source $i^*$ is unique for every group, the whole population chooses it for
all sufficiently large $\gamma$: at the common vertex the KKT inequalities
reduce to $c_{i'g}-c_{i^*g}\geq(1-\gamma)\kappa_{i^*}^2$ for
$i'\ne i^*$. The finite set of strict gaps has a positive minimum. For a
continuum the same finite-threshold claim requires a positive essential
infimum of those gaps; the limiting theorem itself does not.

The limiting potential $P^1$ is proper, weakly
lower semicontinuous and convex on the weakly compact set $\mathcal W$. Its
minimiser set $O$ is nonempty, convex and weakly compact. Applying \eqref{eq:directionalconvexity} at $\gamma=1$ shows that
if $w,w'\in O$, then $\tilde w=\tilde w'$. The mean map takes
$O$ to a compact convex subset of $\D$; strict convexity of $L^c$ in
the mean gives a unique minimum mean. Together with the unique centred
profile this identifies a unique $w^1\in O$ minimising $L^c$.

Equilibrium minimises $P^1+(1-\gamma)L^c$,
so comparison with $w^1$ gives
\begin{equation}
 0\leq P^1(w^\gamma)-\min P^1
 \leq (1-\gamma)[L^c(w^1)-L^c(w^\gamma)]
 \leq(1-\gamma)(\max_i\kappa_i^2-L^c(w^{\mathrm{mv}})),
 \label{eq:limitvalue}
\end{equation}
since $L^c(w^1)\leq \max_i\kappa_i^2$ and $L^c(w^\gamma)\geq L^c(w^{\mathrm{mv}})$ by the collective-accuracy
bounds of Section~\ref{sec:model}. In particular $L^c(w^\gamma)\leq L^c(w^1)$. Fix a sequence $\gamma_k\uparrow1$. Since
$L^2([0,1];\R^n)$ is separable, the weak topology is metrisable on the bounded set $\mathcal W$,
so every subsequence of $(w^{\gamma_k})$ has a weakly convergent further subsequence. Every
such weak limit belongs to $O$ by weak lower semicontinuity and has no larger $L^c$
by weak continuity of the mean, so it equals $w^1$. Hence every subsequence has a
further subsequence converging weakly to $w^1$, the whole sequence converges weakly,
and the means converge. Taking $w=w^1$ and
$w'=w^\gamma$ in \eqref{eq:directionalconvexity} at $\gamma=1$, using
minimality of $w^1$ and the same segment argument as for \eqref{eq:equilibriumgap}, gives
\begin{equation}
 \|\tilde w^\gamma-\tilde w^1\|_{L^2_\kappa}^2\leq P^1(w^\gamma)-\min P^1.
 \label{eq:centeredrate}
\end{equation}
By \eqref{eq:limitvalue} the right-hand side tends to zero. Mean convergence
and centred convergence imply strong convergence of the full profile. In
particular the limiting exposure dispersion is uniquely determined.

Suppose that a common implementation optimum $q\in\D$ exists. Since
$J_\ell(q)\leq J_\ell(w^{\mathrm f}_\ell)$, the constant profile has
finite loss. It attains the minimum possible $\bar J$ and has $L^e=0$, so
it belongs to $O$. Every member of $O$ has the same centred
profile and therefore zero exposure dispersion. Its common weights minimise the
pointwise implementation losses almost everywhere since the integral of the nonnegative
excess implementation loss is zero. The $L^c$ minimisation selects among these
common optima.

Conversely, if a minimiser of $P^1$ has $L^e=0$, it is a constant profile $q$.
Let $w^*_\ell\in \Sigma_\ell$ be a measurable selection; it has finite $\bar J$
by comparison to $w^{\mathrm f}$. If $q\notin \Sigma_\ell$ on a set of positive
measure, $\delta\bar J=\bar J(q)-\bar J(w^*)>0$. The convex combination
$w(t)=(1-t)q+tw^*$ is feasible and
\[
 P^1(w(t))\leq t^2L^e(w^*)+(1-t)\bar J(q)+t\bar J(w^*)
 =P^1(q)-t\delta\bar J+t^2L^e(w^*).
\]
For sufficiently small $t>0$, this is strictly less than $P^1(q)$, a
contradiction. Thus $q\in \Sigma_\ell$ almost everywhere. If no common optimum
exists then $L^e(w^1)>0$. These arguments prove part (a). For part (b), the minimum of a linear function on the simplex is attained on the face supported on its cheapest coordinates. These faces share a portfolio precisely when they share a vertex. The equivalence in (a) therefore gives the stated characterisation.

Finally, combining \eqref{eq:centeredrate} and \eqref{eq:limitvalue} with the reverse triangle inequality gives
\begin{equation}
 \left|\sqrt{L^e(w^\gamma)}-\sqrt{L^e(w^1)}\right|
 \leq\sqrt{(1-\gamma)(\max_i\kappa_i^2-L^c(w^{\mathrm{mv}}))}.
 \label{eq:finitegamma}
\end{equation}
If $L^e(w^1)>0$, then $L^e(w^\gamma)>L^e(w^1)/4$ whenever $1-\gamma<L^e(w^1)/[4(\max_i\kappa_i^2-L^c(w^{\mathrm{mv}}))]$.

\paragraph*{Proof of Proposition~\ref{prop:publicityranking}.}

For an active source the first-order condition and \eqref{eq:withinpublinear} yield
\[
 \rho_{i,gg}=1-\frac{c_{ig}}{\lambda_g+\gamma\kappa_i^2\bar w_i}.
\]
Substitute $(1-\gamma)\kappa_i^2\bar w_i=\bar\lambda-\bar c_i$ and
$\lambda_g=\bar\lambda+\tilde\lambda_g$ to obtain \eqref{eq:publicityranking}.
The denominator is positive for active sources, increases weakly as $\bar c_i$ falls,
and is otherwise common across sources within $g$. The first ordering follows.
For arbitrary supports use the cost-dominance ordering proved for Proposition~\ref{prop:interiorneutrality}(d). The within-group coefficient $\kappa_i^2w_{ig}/(\kappa_i^2w_{ig}+c_{ig})$ increases in the numerator and decreases in cost at fixed numerator, including zero weight. The geometric-mean identity transfers the order to every pair. Part (b) uses the additive-cost comparison above. For (c), differentiation of the same within-group coefficient and \eqref{eq:weightcoordresponse} gives the stated sign; summing the within-group odds with weights $\pi_gc_{ig}/\bar c_i$ gives \eqref{eq:aggregatepublicityodds} by the averaged active condition.
For the homogeneous benchmark, \eqref{eq:MWbenchmarkpublicity} follows from
\(\xi_i^2/z_i=c_i/w_i\) and \eqref{eq:MWbenchmarkweights}. For fixed
\(\lambda\), its derivative with respect to \(c_i\) is
\(- (1-\gamma)\lambda/(\lambda-\gamma{c}_i)^2<0\).

\emph{Part (d).} Differentiating $\rho_{j,gg}=\kappa_j^2w_{jg}/(\kappa_j^2w_{jg}+c_{jg})$ at fixed
costs gives \eqref{eq:publicityaccuracyderivative} using
$\partial(\kappa_j^2w_{jg})/\partial\kappa_i^2=w_i^{\mathrm{mv}}w_{ig}$.
At fixed variances, \eqref{eq:sourcecostderivative} gives weakly increasing weight
on the improved source and weakly decreasing weights elsewhere for a weak reduction
of its costs in every group. The within-group formula adds the direct positive effect
of a reduction in own effective cost. With positive coordination and at least two
active sources the weight changes are strict whenever any group's cost strictly falls.
All active within-group coefficients are positive, so the geometric-mean identity
transmits their signs to every group pair.

\paragraph*{Proof of Proposition~\ref{prop:differential}.}

The equilibrium path is locally Lipschitz in $L^2_\kappa$ on $[0,1)$; $L^c,L^e,\bar J,L^d+L^a$ and $P^0(w^\gamma)$ are locally Lipschitz as well. The equilibrium value $P^\gamma(w^\gamma)$ is continuously differentiable (from the right at zero). We establish these regularity claims and its envelope identity
\begin{equation}\label{eq:envelope}
 \frac{\mathrm d}{\mathrm d\gamma}P^\gamma(w^\gamma)=-L^c(\gamma).
\end{equation}
Apply the directional equilibrium gap in Theorem~\ref{thm:generalcost}(a) to the equilibria at $\gamma$ and $\gamma'$, in both directions. Write $\delta w=w^{\gamma'}-w^\gamma$ and $\delta L^c=L^c(\gamma')-L^c(\gamma)$. Adding the two inequalities and using $P^\gamma=P^0-\gamma L^c$ gives
\begin{equation}\label{eq:twosided}
 (2-\gamma-\gamma')\|\delta\bar w\|_\kappa^2
 +2\|\delta\tilde w\|_{L^2_\kappa}^2
 \leq (\gamma'-\gamma)\delta L^c.
\end{equation}
In particular, $L^c$ is nondecreasing. Since $\bar w^\gamma\in\D$ and $\|\bar w^\gamma\|_\kappa\leq\max_i\kappa_i$, we have
\[
 |\delta L^c|\leq 2\max_i\kappa_i\|\delta\bar w\|_\kappa.
\]
Since $0<2-\gamma-\gamma'\leq2$, the orthogonal decomposition of the profile norm and \eqref{eq:twosided} therefore imply
\begin{equation}\label{eq:lipschitz}
 \|w^{\gamma'}-w^\gamma\|_{L^2_\kappa}
 \leq\frac{2\max_i\kappa_i}{2-\gamma-\gamma'}|\gamma'-\gamma|.
\end{equation}
(The case of zero profile difference is immediate.) This bound is uniform on each compact subinterval of $[0,1)$. The profile, mean and centred profile are bounded, so their squared norms are locally Lipschitz. In particular, so are $L^c$ and $L^e$.

For $\gamma'>\gamma$, the two optimality comparisons yield
\begin{align*}
 -(\gamma'-\gamma)L^c(\gamma')
 &\leq P^{\gamma'}(w^{\gamma'})-P^\gamma(w^\gamma)\\
 &\leq -(\gamma'-\gamma)L^c(\gamma).
\end{align*}
Divide by $\gamma'-\gamma$ and use continuity of $L^c$; the left derivative follows in the same way at interior points. This proves \eqref{eq:envelope} and continuous differentiability (from the right at zero). Finally,
\[
 \bar J(w^\gamma)=P^\gamma(w^\gamma)-(1-\gamma)L^c(\gamma)-L^e(\gamma)
\]
is locally Lipschitz, as are $L^d+L^a=L^e+\bar J$ and $P^0(w^\gamma)=P^\gamma(w^\gamma)+\gamma L^c$. Local Lipschitz continuity implies absolute continuity on compact intervals and almost-everywhere differentiability; the corresponding statement for the profile uses the Hilbert-space version of this standard result.

Monotonicity follows from \eqref{eq:twosided}. Differentiate \eqref{eq:potentialJ} and use \eqref{eq:envelope} to obtain Proposition~\ref{prop:differential}. Under linear costs, $L^r=L^a$, and substitution into \eqref{eq:ADK} gives Proposition~\ref{cor:differentiallinear}(a).

For $0\leq\gamma_1<\gamma_2<1$, write $\delta L^c=L^c(w^{\gamma_2})-L^c(w^{\gamma_1})$, and define other changes analogously. Optimality of $w^{\gamma_1}$ and $w^{\gamma_2}$ for their respective potentials gives $\delta P^1+(1-\gamma_1)\delta L^c\geq0$ and $\delta P^1+(1-\gamma_2)\delta L^c\leq0$. Combining these inequalities gives \eqref{eq:tradeoff}. Adding $\delta L^c$ gives $\gamma_1\delta L^c\leq\delta P^0\leq\gamma_2\delta L^c$.

Substitution of $L^e+\bar J=L^d+L^a$ in \eqref{eq:tradeoff} gives $\delta L^d\leq0$ when $\delta L^a\geq0$, and
\begin{equation}
 \delta L^d>0\quad\Longrightarrow\quad
 -\delta L^a\geq\delta L^d+(1-\gamma_2)\delta L^c>0.
 \label{eq:disagreementrequiresresources}
\end{equation}
Absolute continuity also gives the exact integral forms of the differential relations:
\begin{align*}
 \delta(L^d+L^a)&=-\int_{\gamma_1}^{\gamma_2}(1-\gamma)\frac{\mathrm dL^c}{\mathrm d\gamma}\dd\gamma,\\
 \delta P^0&=\int_{\gamma_1}^{\gamma_2}\gamma\frac{\mathrm dL^c}{\mathrm d\gamma}\dd\gamma.
\end{align*}
For linear costs, substitute $\bar J=2L^r$ in \eqref{eq:tradeoff}, solve for $\delta L^r$, and use $\delta L^d=\delta L^e+\delta L^r$ and $\delta\mathrm{MSE}=\delta L^c+\delta L^d$. This gives
\begin{align}
 -\tfrac12[\delta L^e+(1-\gamma_1)\delta L^c]
 &\leq\delta L^r\leq-\tfrac12[\delta L^e+(1-\gamma_2)\delta L^c],\\
 \tfrac12[\delta L^e-(1-\gamma_1)\delta L^c]
 &\leq\delta L^d\leq\tfrac12[\delta L^e-(1-\gamma_2)\delta L^c],\\
 \tfrac12[\delta L^e+(1+\gamma_1)\delta L^c]
 &\leq\delta\mathrm{MSE}\leq\tfrac12[\delta L^e+(1+\gamma_2)\delta L^c].
 \label{eq:accuracybounds}
\end{align}
Since $\delta L^c\geq0$ and $\gamma_2<1$, a strict increase in exposure dispersion implies $\delta L^r=\delta L^a<0$ and $\delta\mathrm{MSE}>0$. A strict increase in disagreement requires $\delta L^e>0$.

\paragraph*{Proof of Proposition~\ref{cor:differentiallinear}.}
Part (a) follows from the proof of Proposition~\ref{prop:differential}.

\emph{Part (b).} Independent sampling of group memberships implies that the average covariance is
$\sum_i\kappa_i^2(\sum_g\pi_g w_{ig})^2=L^c$, while conditional means are all $\theta$,
so the population variance is MSE. Apply the quotient rule and substitute
\eqref{eq:differentialaccuracy} and $\mathrm{MSE}=L^c+L^d$ to obtain
\eqref{eq:populationcorrelationresponse}. By Proposition~\ref{prop:differential},
$L^c$ is nondecreasing. By neutrality $L^e$ is constant on a fixed common support;
the stated sign follows. The ratio is locally Lipschitz since MSE is bounded below by
the positive minimum of $L^c$.

\emph{Part (c).} On a fixed common support $\dd w_{ig}/\dd\gamma=\dd\bar w_i/\dd\gamma$, and
$\sum_i\dd\bar w_i/\dd\gamma=0$. From
the active condition
\[c_{ig}=\lambda_g-(1-\gamma)\kappa_i^2\bar w_i-\kappa_i^2\tilde w_{ig}\]
and $L^r_g=\sum_i c_{ig}w_{ig}$, it follows that
\begin{equation*}
 \frac{\dd L^r_g}{\dd\gamma}=-\frac{1-\gamma}{2}\frac{\dd L^c}{\dd\gamma}
 -\sum_i\kappa_i^2\tilde w_{ig}\frac{\dd\bar w_i}{\dd\gamma}.
\end{equation*}
Using independence of sender and receiver noise gives \eqref{eq:actioncovariance}
and \eqref{eq:actionvariance}. Differentiating the covariance and using neutrality,
\begin{align*}
 \frac{\dd}{\dd\gamma}\Cov(a_{g\ell},a_{g'\ell'}\mid\theta)
 &=\frac{\dd L^c}{\dd\gamma}
 +\sum_i\kappa_i^2(\tilde w_{ig}+\tilde w_{ig'})\frac{\dd\bar w_i}{\dd\gamma}\\
 &=\gamma\frac{\dd L^c}{\dd\gamma}-\frac{\dd(L^r_g+L^r_{g'})}{\dd\gamma}.
\end{align*}
Set $g'=g$ for the within-group covariance of distinct players, and add
$\dd L^r_g/\dd\gamma$ to obtain \eqref{eq:groupvarresponse}.

\emph{Part (d).} For the disagreement calculation, the gap $1-d_N$ lies in $(0,2)$ and
\begin{align}
 L^r=L^a&=\pi_Mc_{1M}+(1-\pi_M)c_{1N}-\tfrac12\kappa^2(1-\pi_M)\alpha_N(1-d_N),\\
 \frac{\mathrm dL^d}{\mathrm d\gamma}&=-\kappa^2(1-\pi_M)\bigl(\pi_M(1-d_N)-\alpha_N/2\bigr)\frac{\mathrm dd_N}{\mathrm d\gamma}.
 \label{eq:actualminority}
\end{align}

With $w_{2N}=(1-d_N)/2$ and $w_{1N}=(1+d_N)/2$, the linear formula for $L^r$ and
$c_{1N}-c_{2N}=\kappa^2\alpha_N$ give the receiver-noise expression in \eqref{eq:actualminority}.
Differentiation using \eqref{eq:minoritygap} gives the disagreement derivative, with
$\mathrm dd_N/\mathrm d\gamma=-((1-\pi_M)\alpha_N-\pi_M)/(1-(1-\pi_M)\gamma)^2$.
When $\mathrm dd_N/\mathrm d\gamma<0$ the sign criterion follows directly. When $\mathrm dd_N/\mathrm d\gamma\geq0$, the gap $1-d_N$ is nonincreasing in
$\gamma$ and its formula in \eqref{eq:minoritygap} equals $\alpha_N/\pi_M$ at $\gamma=1$, so $2\pi_M(1-d_N)\geq2\alpha_N\geq\alpha_N$ if $\alpha_N\geq0$,
while $\pi_M(1-d_N)-\alpha_N/2>0$ trivially if $\alpha_N<0$; hence $\mathrm dL^d/\mathrm d\gamma\leq0$. For the MSE
claim, $L^c=\kappa^2(\bar w_1^2+\bar w_2^2)$ with $\bar w_2=(1-\pi_M)(1-d_N)/2$ gives
$\mathrm d\,\mathrm{MSE}/\mathrm dd_N=\kappa^2(1-\pi_M)(d_N+\alpha_N/2)$. When $\mathrm dd_N/\mathrm d\gamma<0$, $d_N$
falls from its value $-\alpha_N$ at $\gamma=0$, so $d_N+\alpha_N/2\leq-\alpha_N/2<0$ and MSE
strictly increases. In the one-fifth-minority example of Figure~\ref{fig:disagreement}, $\pi_M=1/5$, $\alpha_N=1/2$ and the gap $1-d_N$ rises from $3/2$ to $2$ for $0\leq\gamma\leq5/6$, so $2\pi_M(1-d_N)\geq3/5>\alpha_N$ throughout the one-sided-corner regime.

Part (e) follows from the additive-cost comparison in the proof of Proposition~\ref{cor:levelshift}(c).

\paragraph*{Proof of Proposition~\ref{prop:beliefaccuracy}.}

\emph{Part (a).} Differentiate \eqref{eq:beliefvariance} using the neutrality in Proposition~\ref{prop:interiorneutrality}(b) to obtain \eqref{eq:beliefresponse}. At $\gamma=0$ the first-order condition on the support
becomes $\kappa_i^2w_{ig}+c_{ig}=\lambda_g$. Since weights sum to one, the denominator
in \eqref{eq:beliefresponse} is $1/\lambda_g^2$ and the numerator is
$\lambda_g^{-2}\sum_i c_{ig}\dd\bar w_i/\dd\gamma$. This proves
\eqref{eq:beliefresponsezero}. Averaging across groups gives $-\dd L^r/\dd\gamma$ at
zero, which equals $\tfrac12\dd L^c/\dd\gamma$ by \eqref{eq:receiver} and neutrality.

\emph{Part (b).} On a common support, extend the affine portfolio path in $\gamma/(1-\gamma)$ back to zero,
using \eqref{eq:acmean} and \eqref{eq:comparativeadvantagebody}. The continued weights at zero
sum to one and obey $\kappa_i^2w_{ig}+c_{ig}=\lambda_g$, where
$\lambda_g=(\sum_{i\in S}\kappa_i^{-2})^{-1}+\sum_{i\in S}w_i^{\mathrm{mv}}c_{ig}>0$.
Even if some continued weights are negative, their denominators are positive at zero and
at the equilibrium point, hence on the segment joining them. The function
$w\mapsto w/(\kappa_i^2w+c_{ig})$ has second derivative
$-2c_{ig}\kappa_i^2/(\kappa_i^2w+c_{ig})^3<0$ there. The sum of these functions is positive
at zero (it equals $1/\lambda_g$) and at the equilibrium point, and remains positive by
concavity. Its reciprocal is convex along the affine path and strictly convex if weights
vary. At zero the derivative of the continued population variance with respect to
$\gamma/(1-\gamma)$ is
\[
 -\sum_{i,g}\pi_gc_{ig}\frac{c^{\mathrm{mv}}-\bar c_i}{\kappa_i^2}
 =\sum_{i\in S}\frac{(\bar c_i-c^{\mathrm{mv}})^2}{\kappa_i^2}\geq0.
\]
Convexity therefore gives the asserted sign at each point of the common-support regime.
The continuation is an algebraic device, so it need not describe an equilibrium outside
that regime.

\emph{Part (c).} Use a dot for the right derivative at zero. Piecewise rationality gives the right derivative,
including at a support boundary at zero: the support immediately to the right contains every
positive weight at zero, and its entering sources satisfy the equality condition there by
continuity. On this support $\kappa_i^2w_{ig}+c_{ig}=\lambda_g$ at zero and $w^b_{ig}=w_{ig}$.
Differentiation yields
\[
 \dot w^b_{ig}=\dot w_{ig}-\frac{w_{ig}}{\lambda_g}
 \left(\kappa_i^2\dot w_{ig}-\sum_j w_{jg}\kappa_j^2\dot w_{jg}\right).
\]
Outside the right-hand support both derivatives vanish. By \eqref{eq:activecomparative},
$\kappa_i^2\bar w_i=\kappa_i^2\dot w_{ig}-\dot\lambda_g$ on that support. Both sets of
weight derivatives sum to zero within each group. Consequently half the derivative of
\eqref{eq:beliefpopcov} is
\[
 \sum_g\pi_g\left[\sum_i\kappa_i^2\dot w_{ig}^{\,2}
 -\frac{\sum_i w_{ig}(\kappa_i^2\dot w_{ig})^2
 -(\sum_i w_{ig}\kappa_i^2\dot w_{ig})^2}{\lambda_g}\right].
\]
The numerator of the fraction is at most its first term. Since
$w_{ig}\kappa_i^2<\lambda_g$ on the right-hand support (including zero-weight entrants),
the bracket is nonnegative and strictly positive when $\dot w_g\ne0$.

For two sources the scalar best response is
\[
 w_{1g}=\left[\gamma\bar w_1+(1-\gamma)w_1^{\mathrm{mv}}+
 \frac{c_{2g}-c_{1g}}{\kappa_1^2+\kappa_2^2}\right]_{[0,1]}.
\]
On an interval with fixed supports, the interior groups satisfy
$\dd w_{1g}/\dd\gamma=\bar w_1-w_1^{\mathrm{mv}}+\gamma\dd\bar w_1/\dd\gamma$;
corner groups have zero derivative. Thus
\[
 \frac{\dd\bar w_1}{\dd\gamma}=
 \frac{\sum_{g:0<w_{1g}<1}\pi_g}{1-\gamma\sum_{g:0<w_{1g}<1}\pi_g}
 (\bar w_1-w_1^{\mathrm{mv}}).
\]
The sign of $\bar w_1-w_1^{\mathrm{mv}}$ is preserved by continuity and the scalar
linear differential equation on each interval. Every interior weight moves in that
same direction. The posterior weight $w^b_{1g}$ is strictly increasing in $w_{1g}$, since
$\psi_{1g}$ increases and $\psi_{2g}$ decreases with it. Thus $\sum_g\pi_gw^b_{1g}$
moves weakly in the same direction starting from $\bar w_1(0)$, because $w^b_g(0)=w_g(0)$.
The quadratic $\kappa_1^2(\sum_g\pi_gw^b_{1g})^2+\kappa_2^2(1-\sum_g\pi_gw^b_{1g})^2$
is minimised at $w_1^{\mathrm{mv}}$ and therefore weakly increases, including across transitions.

\emph{Group comovement illustration.} For the economy in ``\nameref{ex:groupcorrelation}'', the posterior-weight derivative above and the quotient rule applied to \eqref{eq:beliefcovcorr} give right derivatives at zero of approximately $0.001723$ for between-group belief covariance, $0.000617$ for between-group belief correlation and $-0.000617$ for between-group action correlation.

\emph{Population belief covariance with three sources.}
Take equal group masses, sender variances $(8,8,1/4)$ and $\gamma=3/4$. Costs and portfolios are
\[
 (c_{ig})_{g,i}=\begin{pmatrix}4&6.25&9\\4&0.025&0.1078125\end{pmatrix},\qquad
 (w_{ig})_{g,i}=\begin{pmatrix}0.65&0.35&0\\0&0.25&0.75\end{pmatrix}.
\]
The active conditions hold with strict inactive inequalities. Equation~\eqref{eq:activecomparative}
gives the derivative of the portfolio matrix as
\[
 \frac1{1135}\begin{pmatrix}-157&157&0\\0&599&-599\end{pmatrix}.
\]
Differentiating the posterior weights, the derivative of the weight on source 2 is approximately
$0.083549$ in the first group and $0.012509$ in the second. The derivative of
\eqref{eq:beliefpopcov} is approximately $-0.063732$. Greater reliance on the shared source
coexists with less exposure of population beliefs to common sender noise. The sign depends
on the redistribution of posterior weights over the whole menu.

\paragraph*{Proof of Proposition~\ref{prop:beliefdirection}.}

With sums over the fixed common support $S$, put $t=\gamma/(1-\gamma)$, $h_i=c^{\mathrm{mv}}-\bar c_i$,
$a_i=\kappa_i^{-2}$, $A=\sum_i a_i$, $m=1/A$, and
$b_g=m+\sum_i w_i^{\mathrm{mv}}c_{ig}$. Then $\sum_i a_i h_i=0$.
From \eqref{eq:acmean}, \eqref{eq:comparativeadvantagebody} and the active conditions,
\begin{align}
 \bar w_i&=a_i[m+(1+t)h_i], &\dot w_{ig}&=a_i h_i,\\
 D_{ig}:=\kappa_i^2w_{ig}+c_{ig}&=b_g+th_i,
 &\dot\psi_{ig}&=\frac{a_ic_{ig}h_i}{D_{ig}^2}.
 \label{eq:beliefconcentrationpath}
\end{align}
Dots in this proof denote derivatives with respect to $t$, a strictly increasing
function of $\gamma$. Write $Z_g=\sum_i\psi_{ig}$.

\emph{Part (a).} Let $\mu_g=\sum_iw^b_{ig}h_i$ and $\chi_{ig}=a_ic_{ig}/D_{ig}=a_i-\psi_{ig}>0$.
Differentiation gives
\[
 Z_g\dot\mu_g=\sum_i\chi_{ig}\frac{h_i(h_i-\mu_g)}{b_g+th_i},
 \qquad \sum_i\chi_{ig}h_i=-Z_g\mu_g.
\]
The function $f(x)=x(x-\mu_g)/(b_g+tx)$ is strictly convex on the interval spanned
by the $h_i$, because
\[
 f''(x)=\frac{2b_g(b_g+t\mu_g)}{(b_g+tx)^3}>0.
\]
The denominator is positive on that interval, and $b_g+t\mu_g$ is a posterior-weighted
mean of positive denominators. Jensen's inequality therefore yields
\[
 Z_g\dot\mu_g\geq \Big(\sum_i\chi_{ig}\Big)
 f\left(-\frac{Z_g\mu_g}{\sum_i\chi_{ig}}\right)\geq0.
\]
In the final expression the two factors in the numerator have the same sign (or are
both zero). Strict convexity yields strict inequality when the $h_i$ differ. Since
$\sum_i\bar c_iw^b_{ig}=c^{\mathrm{mv}}-\mu_g$, this proves \eqref{eq:beliefcostdirection}.
For \eqref{eq:beliefcheapmass}, partition total precision into the sum over $h_i>0$
and the complementary sum. The first increases and the second decreases weakly by
\eqref{eq:beliefconcentrationpath}; if $h$ is nonzero both sets contain a source with
strict change and have positive total precision. The ratio of the first sum to their
sum increases strictly. This proves the claim.

Since $\sum_i\dot{\bar w^b}_i=0$, half the derivative of population belief covariance is $\sum_i y_i\dot{\bar w^b}_i$.
Order the indices at the evaluation point so that $y_1\geq\cdots\geq y_{|S|}$.
Summation by parts also gives
\begin{equation}
 \sum_i y_i\dot{\bar w^b}_i=\sum_{k=1}^{|S|-1}(y_k-y_{k+1})
 \sum_{i=1}^k\dot{\bar w^b}_i.
 \label{eq:beliefsummationparts}
\end{equation}
Nonnegative leading sums (for any choice of ordering at ties) suffice for the
weighted majorisation comparison. In particular they imply the right derivative
inequality for the positive-part functional, including at thresholds equal to an
exposure, and for every convex differentiable exposure functional. The corresponding
inequality for a nondifferentiable convex function uses its right directional derivative.
\emph{Part (b)(i).} At zero, $w^b_g=w_g$ and $y_i=m+h_i$. Let $T$ be any initial segment in the
ordering by $h_i$ and write $H_T=\sum_{i\in T}a_i h_i$ and $A_T=\sum_{i\in T}a_i$.
At $t=0$ the active denominators equal $b_g=\lambda_g$. From the posterior derivative
in the proof of Proposition~\ref{prop:beliefcov}(c),
\[
 \sum_{i\in T}\dot{\bar w^b}_i=H_T-\sum_g\frac{\pi_g}{b_g}
 \sum_{i\in T,\,j\notin T}w_{ig}w_{jg}(h_i-h_j).
\]
Every cross difference is nonnegative. The inequality $w_{ig}/b_g<a_i$ on active
sources gives
\begin{align*}
 \sum_{i\in T}\dot{\bar w^b}_i
 &\geq H_T-\sum_{i\in T,\,j\notin T}a_i\bar w_j(h_i-h_j)\\
 &=H_T^2+A_T\sum_{j\notin T}a_j h_j^2\geq0,
\end{align*}
where the equality uses $\bar w_j=a_j(m+h_j)$ at zero. If $h\ne0$, every proper
nonempty leading sum $H_T$ is strictly positive. The conclusion follows even at ties.

\emph{Part (b)(ii).} With the common cost ranking, $c_{ig}$ decreases weakly and $D_{ig}$ increases weakly
with $h_i$. Thus $\kappa_i^2\psi_{ig}=1-c_{ig}/D_{ig}$, and hence $y_i$, increase
weakly with $h_i$. Where $h_i>h_j$ at least one group's cost comparison is strict,
so the population exposure ordering is strict. Also $c_{ig}/D_{ig}^2$ decreases
weakly with $h_i$; the weighted rearrangement inequality with $\sum_i a_i h_i=0$
implies $\dot Z_g\leq0$. Now
\[
 \frac{\dot w^b_{ig}}{w^b_{ig}}=\frac{c_{ig}h_i}{D_{ig}(D_{ig}-c_{ig})}
 -\frac{\dot Z_g}{Z_g}.
\]
For $h_i\geq0$ this is nonnegative. For negative $h_i$ the first term is
nondecreasing in $h_i$: its absolute numerator decreases and both positive
factors in the denominator increase. Thus the signs of $\dot w^b_{ig}$ change at
most once from negative to positive in the increasing ordering by $h_i$.
With $\sum_i\dot w^b_{ig}=0$, every leading sum in the decreasing ordering by $h_i$
is nonnegative. For equal $h_i$ the common ranking assumption forces equal
$c_{ig}$ within each group, so their derivative signs coincide. Averaging proves
all the leading-sum inequalities in the ordering by $y_i$. If $h$ is nonzero, the
leading set of sources with $h_i>0$ has a strictly positive derivative by
Proposition~\ref{prop:beliefdirection}(a) and is separated by a strict exposure gap.
Equation~\eqref{eq:beliefsummationparts} therefore gives a strictly positive covariance
derivative. Integration along the fixed-support interval proves the ordering throughout it.

Use the inner product $\langle f,k\rangle_a=\sum_i a_i f_i k_i$ and define
\[
 (\mathcal B_g f)_i=\rho_{i,gg}\left(f_i-\sum_j w^b_{jg}f_j\right),\qquad
 \mathcal M=I-\sum_g\pi_g \mathcal B_g.
\]
Here $\rho_{i,gg}=1-c_{ig}/D_{ig}=\kappa_i^2\psi_{ig}$, so $a_i\rho_{i,gg}=Z_gw^b_{ig}$.
Consequently $\mathcal B_g$ is self-adjoint and
\[
 \langle f,\mathcal B_g f\rangle_a=\sum_i a_i\rho_{i,gg}(f_i-\sum_jw^b_{jg}f_j)^2.
\]
The relation $w_{ig}=w^b_{ig}D_{ig}/\sum_j w^b_{jg}D_{jg}$ implies
$\kappa_i^2(w_{ig}-w^b_{ig})=t(\mathcal B_g h)_i$. Combining this with the affine population
portfolio gives the exact identities
\begin{equation}
 y-m\mathbf1=h+t\mathcal M h,\qquad \dot y=(\mathcal M+t\dot{\mathcal M})h.
 \label{eq:beliefoperator}
\end{equation}
All operators are evaluated along the common-support path.

\emph{Part (b)(iii).} At an equal-average-cost base profile $h=0$, $D_{ig}=b_g$, the portfolio is independent
of $t$, $w^b_g=w_g$, and $\bar w^b_i=ma_i$. Denote the base operator by $\mathcal M_0$ and put
$(\mathcal P f)_i=m\sum_j a_j f_j$, $\mathcal L=\mathcal M_0-\mathcal P$. For $i\ne j$,
\[
 \mathcal L_{ij}=\sum_g\pi_g\rho_{i,gg}w^b_{jg}-ma_j<0,
\]
since $\rho_{i,gg}<1$ and the base has $\bar w^b_j=ma_j>0$. The rows of $\mathcal L$ sum to
zero and $\mathcal L$ is self-adjoint, hence it is a weighted graph Laplacian with strictly
positive edge weights. It agrees with $\mathcal M_0$ on centred vectors. Near the base,
\eqref{eq:beliefoperator} and smoothness on the strictly positive restricted support give
\[
 y-m\mathbf1=(I+t\mathcal L)h+o(\|h\|_a),\qquad
 \dot y=\mathcal L h+o(\|h\|_a).
\]
Indeed, $\mathcal M\to \mathcal M_0$ and $\dot{\mathcal M}\to0$ at the base. These remainders are uniform over
compact coordination intervals preserving positivity. Hence
$\dot y=\mathcal K(y-m\mathbf1)+o(\|y-m\mathbf1\|_a)$, with $\mathcal K=\mathcal L(I+t\mathcal L)^{-1}$.
For $t>0$, the inverse is a strictly positive row-stochastic matrix: the row sums
follow from $(I+t\mathcal L)\mathbf1=\mathbf1$, and the discrete minimum principle applied
to $(I+t\mathcal L)x=e_j$ gives nonnegative entries, strictly positive by connectivity.
Thus $\mathcal K=t^{-1}[I-(I+t\mathcal L)^{-1}]$ is a self-adjoint weighted Laplacian with strictly
positive edge weights. At $t=0$ take $\mathcal K=\mathcal L$.
For any nonempty proper leading set $T$ in the ordering of $y$,
\[
 \sum_{i\in T}a_i(\mathcal K y)_i=\sum_{i\in T,\,j\notin T}a_i(-\mathcal K_{ij})(y_i-y_j)>0
\]
if $y$ is nonconstant. Uniformity of this strict bound relative to
$\|y-m\mathbf1\|_a$ follows by compactness of the centred unit sphere intersected
with the closed ordering cones, and the finite number of possible leading sets.
It also holds uniformly on compact $t$ intervals by continuity of $\mathcal K$ including
at zero. The remainder is therefore dominated in a sufficiently small neighbourhood
of the base. At $h=0$ all derivatives vanish. This proves the desired inequalities
for every leading set, including arbitrary choices at ties. The statement applies
to nearby profiles with the given common active support.

The leading-sum inequalities in the three cases imply nonnegative right directional
derivatives of every convex weighted exposure functional
$\sum_{i\in S}\kappa_i^{-2}\phi(y_i)$. In particular, the quadratic case
\eqref{eq:beliefpopcov} gives a nonnegative derivative of population belief covariance,
strictly positive when average effective costs differ across active sources (in (b)(iii),
within the stated neighbourhood). With a common ranking, the majorisation ordering
holds throughout the fixed-support interval, even if the size of comparative advantages
differs across groups. With crossed rankings, leading-source sums need not increase.

\emph{Limits of majorisation.}
Consider four unit-variance sources, group masses $(0.995,0.005)$,
$\gamma=0.9999$ and
\[
 (w_{ig})_{g,i}=\begin{pmatrix}0.032&0.032&0.056&0.88\\
 0.0005&0.0005&0.9985&0.0005\end{pmatrix}.
\]
Set $c_{ig}=\lambda_g+\gamma\bar w_i-w_{ig}$ with
$(\lambda_1,\lambda_2)=(0.004487,0.93781)$. All costs are positive and the active
conditions hold. In decreasing order of $\bar w^b_i=y_i$, the values and normalised
$\gamma$ derivatives are as follows (rounded):
\begin{center}
\begin{tabular}{rrrr}
Source & $\bar w^b_i$ & $(1-\gamma)\dd\bar w^b_i/\dd\gamma$ & Leading sum\\\hline
4 & 0.274803 & 0.141363 & 0.141363\\
1 & 0.242077 & -0.074659 & 0.066703\\
2 & 0.242077 & -0.074659 & -0.007956\\
3 & 0.241044 & 0.007956 & 0\\
\end{tabular}
\end{center}
The sum of the three largest posterior weights falls, although the normalised
derivative of population covariance is positive ($0.009236$). This gives a failure of
majorisation with equal sender variances and full common support.

\paragraph*{Proof of Proposition~\ref{prop:outgroup}.}

\emph{Part (a).} Equation~\eqref{eq:outgroup} minus the two half within-group variances in \eqref{eq:ingroup} gives the first identity in (a). Expanding squares on the right of \eqref{eq:pairdispersion} yields $\sum_i\kappa_i^2[\sum_g\pi_gw_{ig}^2-(\sum_g\pi_gw_{ig})^2]=L^e$.

\emph{Part (b), equal masses.} From \eqref{eq:crossedforcesbody}, $\alpha_M>|\alpha_N|$. The interior formulae in Section~\ref{sec:example} therefore give $d_M>|d_N|$, so $M$ reaches its source-1 corner first. When $\gamma-1<\alpha_N<1$, the condition for that corner in \eqref{eq:unequalmassregime}, evaluated at $\pi_M=1/2$ using \eqref{eq:minoritygap}, is $\alpha_M\geq T(\gamma,\alpha_N)$, where
\[
 T(\gamma,\alpha_N)=\frac{2-2\gamma+\gamma\alpha_N}{2-\gamma}.
\]
Below this threshold both groups are interior. The terminal conditions are $\alpha_N\geq1$ for opposite corners by \eqref{eq:unequalmasssegregation}, and $\alpha_N\leq\gamma-1$ for a common source-1 corner by the clipped conditions (the condition for $M$ follows from $\alpha_M+\alpha_N>0$). These branches exhaust the crossed-cost economy. Since $\partial T/\partial\gamma=2(\alpha_N-1)/(2-\gamma)^2$, an interior economy can enter the one-sided corner but cannot return to the interior. For $\alpha_N<0$ the corner may then become common; for $\alpha_N\geq0$ it persists.

In the interior $L^e=\kappa^2(\alpha_M+\alpha_N)^2/8$, or $(\xi_1+\xi_2)^2(\sqrt{p^H}-\sqrt{p^L})^2/(8\kappa^2)$ by \eqref{eq:crossedforcesbody}. It is constant there and at the terminal corners (respectively $\kappa^2/2$ and zero). In the one-sided corner, \eqref{eq:minoritygap} gives $L^e=\kappa^2[(1+\alpha_N-\gamma)/(2-\gamma)]^2/2$. The positive fraction has derivative $(\alpha_N-1)/(2-\gamma)^2<0$. Continuity from Proposition~\ref{prop:nestedsupports}(a) gives the global weak decrease. Taking limits gives zero for $\alpha_N\leq0$, $\kappa^2\alpha_N^2/2$ for $0<\alpha_N<1$, and $\kappa^2/2$ for $\alpha_N\geq1$.

The other action-polarisation comparisons in Section~\ref{subsec:polarisation} follow from the portfolio results:
for unequal masses the regime conditions and exposure derivative were established in the proof of
Proposition~\ref{prop:nestedsupports}, and common-support neutrality follows from
Proposition~\ref{prop:interiorneutrality}(b).

\paragraph{Measurement with coarser groups.}
Let an observed group $\mathcal G$ be a union of groups $g$, with
$\pi_{\mathcal G}=\sum_{g\subseteq \mathcal G}\pi_g$, mean portfolio $\bar w_{\mathcal G}=\sum_{g\subseteq \mathcal G}\pi_gw_g/\pi_{\mathcal G}$,
average receiver-noise loss $\bar L^r_{\mathcal G}=\sum_{g\subseteq \mathcal G}\pi_gL^r_g/\pi_{\mathcal G}$ and exposure
dispersion within $\mathcal G$, $L^e_{\mathcal G}=\sum_{g\subseteq \mathcal G}(\pi_g/\pi_{\mathcal G})\|w_g-\bar w_{\mathcal G}\|_\kappa^2$. For two members
drawn independently from $\mathcal G$ and $\mathcal G'$, the expected squared action difference is
$\bar L^r_{\mathcal G}+\bar L^r_{\mathcal G'}+\E\|w_g-w_{g'}\|_\kappa^2=\bar L^r_{\mathcal G}+\bar L^r_{\mathcal G'}+L^e_{\mathcal G}+L^e_{\mathcal G'}+\|\bar w_{\mathcal G}-\bar w_{\mathcal G'}\|_\kappa^2$.
For two members of $\mathcal G$ it is $2\bar L^r_{\mathcal G}+2L^e_{\mathcal G}$. Hence
$\widehat{X}_{\mathcal G\mathcal G'}=\|\bar w_{\mathcal G}-\bar w_{\mathcal G'}\|_\kappa^2$, and the variance identity used above,
applied to the observed groups, gives
$\widehat{L}^e=\sum_{\mathcal G}\pi_{\mathcal G}\|\bar w_{\mathcal G}-\bar w\|_\kappa^2=L^e-\sum_{\mathcal G}\pi_{\mathcal G}L^e_{\mathcal G}$.

The identity identifies the dispersion between observed group means and is therefore a lower bound on full exposure dispersion. If members of a group share a component of receiver noise $\varepsilon_g$ centred and independent of sender noise conditional on the fundamental, excess between-group variation instead includes $\operatorname{Var}(\varepsilon_g-\varepsilon_{g'}\mid\theta)$. Independent receiver noise is thus essential for interpreting the action-based statistic as a lower bound on the value of specialisation. With the maintained common objectives, Theorem~\ref{thm:specialisationvalue} converts exposure dispersion into the welfare bound.

\paragraph*{Proof of Proposition~\ref{prop:polarisation}.}
For (a), action polarisation is constant by Proposition~\ref{prop:interiorneutrality}(b).
The two examples in the text have the same action weights by Proposition~\ref{cor:levelshift}(c).
At zero, their posterior weights equal their action weights. Applying the derivative of
$w^b_{ig}$ in the proof of Proposition~\ref{prop:beliefcov}(c) to the two examples yields the
reported opposite signs (the exact derivatives are $-56/8125$ and $56/8125$).

For (b), with $w_{1M}=1$ the pairwise action distance equals $2\kappa^2w_{2N}^2$,
and the belief distance equals $2\kappa^2(\psi_{2N}/\sum_j\psi_{jN})^2$.
Equation~\eqref{eq:minoritygap} gives strictly increasing $w_{2N}$ under the stated condition.
The posterior weight on source 2 strictly increases with $w_{2N}$, since its own precision
increases and the other precision decreases. Moreover in this regime
\[
 \bar d=\frac{\pi_M-(1-\pi_M)\alpha_N}{1-(1-\pi_M)\gamma}<0.
\]
Thus $\bar w_2>\bar w_1$. The active conditions for $N$ give
$\kappa^2w_{iN}+c_{iN}=\lambda_N+\gamma\kappa^2\bar w_i$. At positive $\gamma$ the
denominator for source 2 is strictly larger, so its posterior weight is strictly smaller than
its action weight as long as both are positive. This proves the strict comparison of
polarisation. At opposite corners the posterior and action weights coincide and their pairwise
distances both equal $2\kappa^2$.

\paragraph*{Proof of Theorem~\ref{thm:specialisationvalue}.}

Write $w=w^\gamma$, so that $\bar w=\bar w^\gamma$. Applying
\eqref{eq:equilibriumgap} to a constant profile $q$ of finite loss gives
\eqref{eq:specialisationbound}, since $\tilde q=0$ and
$\|\tilde w\|_{L^2_\kappa}^2=L^e(w)$. For infinite-loss $q$ the bound holds
in the extended sense. If some constant profile has finite
loss, convex lower semicontinuity of the integral functional on the compact
simplex gives attainment. Taking the infimum establishes $J^q(\gamma)\geq L^e(w)$.
If $J^q(\gamma)=0$, then $L^e(w)=0$; conversely, if $L^e(w)=0$ the equilibrium itself
is a constant profile of finite loss, so the restricted minimum equals the
unrestricted one.

For linear costs and common support $S$, the averaged active conditions from the proof of Proposition~\ref{prop:interiorneutrality}(b) are the first-order conditions for the common-portfolio problem on $S$.
The mean minimises the common part on the whole simplex: for $i\notin S$ every group has
$w_{ig}=0$ and hence $\bar w_i=0$, so the inequality in \eqref{eq:generalKKT} reads
$c_{ig}\geq \lambda_g$; averaging with weights $\pi_g$ gives $\bar{c}_i\geq\bar\lambda$,
which is the KKT condition for minimising the common part at $q=\bar w$, while averaging the equalities
for $i\in S$ gives $(1-\gamma)\kappa_i^2\bar w_i+\bar{c}_i=\bar\lambda$. Strict convexity makes
$\bar w$ the unique optimum.
The centred identity $\sum_{g,i}\pi_g\tilde c_{ig}\tilde w_{ig}=-L^e(w)$ established in that proof gives the relative part of the potential as $-L^e(w)$, compared with zero under the restriction. This proves \eqref{eq:specialisationexact}.
Since $L^c$ is unchanged, the restriction eliminates
$L^e$ but increases $L^r$ and $L^a$ each by $L^e$, by $L^r=L^a=\sum_{g,i}\pi_gc_{ig}w_{ig}$
and \eqref{eq:interiorD}, applied on $S$. Thus $L^d$ and MSE are unchanged. Finally, substituting \eqref{eq:pairdispersion} into the bound gives \eqref{eq:measurablegain}.

\paragraph*{Proof of Proposition~\ref{prop:protocol}.}
Fix a player, a portfolio of finite loss and an optimal attention vector $z^*$, with
receiver-noise loss $L^r_\ell$ and cost of attention $L^a_\ell$. For $t>0$ the vector $tz^*$ has finite
cost, receiver-noise loss $L^r_\ell/t$ and cost of attention $t^\beta L^a_\ell$. Optimality of $z^*$
requires $L^r_\ell/t+t^\beta L^a_\ell$ to be minimised at $t=1$, so its derivative there, $-L^r_\ell+\beta L^a_\ell$, is zero.
Integrating over players gives $L^r=\beta L^a$ and $L^r=\beta\bar J/(1+\beta)$ for every
profile. By \eqref{eq:ADK}, $P^\gamma=(1-\gamma)L^c+L^e+\bar J$, so
Theorem~\ref{thm:specialisationvalue} gives
$(1-\gamma)\delta L^c-L^e+\delta\bar J\geq{L^e}+(1-\gamma)\|q-\bar w^\gamma\|_\kappa^2$,
where $L^e=L^e(w^\gamma)$ and the constant profile has zero exposure dispersion. Since
$L^d=L^e+L^r$,
\[
 \delta{L^d}=\frac{\beta}{1+\beta}\delta\bar J-L^e
 \geq\frac{2\beta}{1+\beta}L^e-L^e+\frac{\beta(1-\gamma)}{1+\beta}
 \big(\|q-\bar w^\gamma\|_\kappa^2-\delta L^c\big),
\]
which is \eqref{eq:protocolbound}. For (a), $q=\bar w^\gamma$ gives $\delta L^c=0$ and
$\|q-\bar w^\gamma\|_\kappa=0$, and $\mathrm{MSE}=L^c+L^d$. For (b), dropping the
nonnegative terms in \eqref{eq:protocolbound} gives
$0>\delta{L^d}\geq-\beta(1-\gamma)\delta L^c/(1+\beta)$, so $\delta L^c>0$ and
$\delta\mathrm{MSE}=\delta L^c+\delta{L^d}\geq(1+\beta\gamma)\delta L^c/(1+\beta)$.

\paragraph*{Proof of Proposition~\ref{prop:equalise}.}
For both interventions the affine full-menu solution remains a convex combination of positive portfolios, as shown below; stationarity on the affine hull and strict convexity therefore identify the equilibrium.

For part (a), on the affine hull of the full menu, the formulae of Proposition~\ref{prop:interiorneutrality}(b) give an invariant mean and relative weights scaled by $t$ under \eqref{eq:equalise}. The proposed weights are
$w_g(t)=(1-t)\bar w(1)+t w_g(1)$, a convex combination of strictly positive portfolios,
so the common argument applies. The interior identity \eqref{eq:interiorD} applies throughout the path. Both averages on the right are unchanged along the compression. These identities,
$L^a=L^r$, and $\mathrm{MSE}=L^c+L^d$ prove the remaining claims. By \eqref{eq:ADK},
the increase in the equilibrium value of the potential is the increase in $L^a$.

For part (b), multiplying prices by $t^2$ multiplies every effective cost by $t$. The unconstrained full-menu formula in Proposition~\ref{prop:interiorneutrality}(b) therefore scales relative weights by $t$ and gives $\bar w(t)-w^{\mathrm{mv}}=t(\bar w(1)-w^{\mathrm{mv}})$ by \eqref{eq:acmean}. Hence $w_g(t)=(1-t)w^{\mathrm{mv}}+t\,w_g(1)$, a convex
combination of strictly positive portfolios, so the same argument applies. Exposure dispersion scales by $t^2$. Since
$\sum_i\kappa_i^2w^{\mathrm{mv}}_i(\bar w_i-w^{\mathrm{mv}}_i)=L^c(w^{\mathrm{mv}})\sum_i(\bar w_i-w^{\mathrm{mv}}_i)=0$, we have
$L^c(\bar w)=L^c(w^{\mathrm{mv}})+\|\bar w-w^{\mathrm{mv}}\|_\kappa^2$, which gives $L^c(t)=L^c(w^{\mathrm{mv}})+t^2\big[L^c(1)-L^c(w^{\mathrm{mv}})\big]$. The interior
solution also gives $\bar{c}_i=c^{\mathrm{mv}}-(1-\gamma)\kappa_i^2(\bar w_i(1)-w^{\mathrm{mv}}_i)$, so
$\sum_i\bar{c}_i(\bar w_i(1)-w^{\mathrm{mv}}_i)=-(1-\gamma)\big[L^c(1)-L^c(w^{\mathrm{mv}})\big]$. By \eqref{eq:interiorD} with
effective costs $t\bar{c}_i$,
\[
 L^d(t)=t\sum_i\bar{c}_i\big(w^{\mathrm{mv}}_i+t(\bar w_i(1)-w^{\mathrm{mv}}_i)\big)=t\,c^{\mathrm{mv}}-t^2(1-\gamma)\big[L^c(1)-L^c(w^{\mathrm{mv}})\big].
\]
The remaining expressions follow from $L^r=L^a=L^d-L^e$ and $\mathrm{MSE}=L^c+L^d$. Finally,
$\partial\mathrm{MSE}/\partial t=c^{\mathrm{mv}}+2t\gamma \big[L^c(1)-L^c(w^{\mathrm{mv}})\big]>0$, and at $t=1$,
$\partial{L^d}/\partial t=c^{\mathrm{mv}}-2(1-\gamma)\big[L^c(1)-L^c(w^{\mathrm{mv}})\big]=L^d(1)-(1-\gamma)\big[L^c(1)-L^c(w^{\mathrm{mv}})\big]$, which is negative precisely
when $(1-\gamma)\big[L^c(1)-L^c(w^{\mathrm{mv}})\big]>L^d(1)$.


\footnotesize
\begin{thebibliography}{99}
\newcommand{\enquote}[1]{``#1''}
\expandafter\ifx\csname natexlab\endcsname\relax\def\natexlab#1{#1}\fi

\bibitem[\protect\citeauthoryear{Alonso, Dessein, and Matouschek}{Alonso
  et~al.}{2008}]{AlonsoDesseinMatouschek2008}
\textsc{Alonso, R., W.~Dessein, and N.~Matouschek} (2008): \enquote{When Does
  Coordination Require Centralization?} \emph{American Economic Review}, 98,
  145--179.

\bibitem[\protect\citeauthoryear{Angeletos and Pavan}{Angeletos and
  Pavan}{2007}]{AngeletosPavan2007}
\textsc{Angeletos, G.-M. and A.~Pavan} (2007): \enquote{Efficient Use of
  Information and Social Value of Information,} \emph{Econometrica}, 75,
  1103--1142.

\bibitem[\protect\citeauthoryear{Banerjee, Qu, and Zhao}{Banerjee
  et~al.}{2022}]{BanerjeeQuZhao2022}
\textsc{Banerjee, S., H.~Qu, and R.~Zhao} (2022): \enquote{Clarity Trumps
  Content: An Experiment on Information Acquisition in Beauty Contests,}
  \emph{Journal of Economic Behavior \& Organization}, 195, 381--407.

\bibitem[\protect\citeauthoryear{Bholat, Broughton, Ter~Meer, and Walczak}{Bholat
  et~al.}{2019}]{BholatEtAl2019}
\textsc{Bholat, D., N.~Broughton, J.~Ter~Meer, and E.~Walczak} (2019):
  \enquote{Enhancing Central Bank Communications Using Simple and Relatable
  Information,} \emph{Journal of Monetary Economics}, 108, 1--15.

\bibitem[\protect\citeauthoryear{Blankespoor, deHaan, and Marinovic}{Blankespoor
  et~al.}{2020}]{BlankespoorDeHaanMarinovic2020}
\textsc{Blankespoor, E., E.~deHaan, and I.~Marinovic} (2020): \enquote{Disclosure
  Processing Costs, Investors' Information Choice, and Equity Market Outcomes: A
  Review,} \emph{Journal of Accounting and Economics}, 70, 101344.

\bibitem[\protect\citeauthoryear{Bolton and Dewatripont}{Bolton and Dewatripont}{1994}]{BoltonDewatripont1994}
\textsc{Bolton, P. and M.~Dewatripont} (1994): \enquote{The Firm as a Communication Network,}
  \emph{Quarterly Journal of Economics}, 109, 809--839.

\bibitem[\protect\citeauthoryear{Colombo, Femminis, and Pavan}{Colombo
  et~al.}{2014}]{ColomboFemminisPavan2014}
\textsc{Colombo, L., G.~Femminis, and A.~Pavan} (2014): \enquote{Information
  Acquisition and Welfare,} \emph{Review of Economic Studies}, 81, 1438--1483.

\bibitem[\protect\citeauthoryear{Cr{\'e}mer, Garicano, and Prat}{Cr{\'e}mer
  et~al.}{2007}]{CremerGaricanoPrat2007}
\textsc{Cr{\'e}mer, J., L.~Garicano, and A.~Prat} (2007): \enquote{Language and the
  Theory of the Firm,} \emph{Quarterly Journal of Economics}, 122, 373--407.

\bibitem[\protect\citeauthoryear{Dessein, Galeotti, and Santos}{Dessein
  et~al.}{2016}]{DesseinGaleottiSantos2016}
\textsc{Dessein, W., A.~Galeotti, and T.~Santos} (2016): \enquote{Rational
  Inattention and Organizational Focus,} \emph{American Economic Review}, 106,
  1522--1536.

\bibitem[\protect\citeauthoryear{Dessein and Santos}{Dessein and Santos}{2006}]{DesseinSantos2006}
\textsc{Dessein, W. and T.~Santos} (2006): \enquote{Adaptive Organizations,} \emph{Journal of
  Political Economy}, 114, 956--985.

\bibitem[\protect\citeauthoryear{Dewan and Myatt}{Dewan and
  Myatt}{2008}]{DewanMyatt2008}
\textsc{Dewan, T. and D.~P. Myatt} (2008): \enquote{The Qualities of Leadership:
  Direction, Communication, and Obfuscation,} \emph{American Political Science
  Review}, 102, 351--368.

\bibitem[\protect\citeauthoryear{Diether, Malloy, and Scherbina}{Diether
  et~al.}{2002}]{DietherMalloyScherbina2002}
\textsc{Diether, K.~B., C.~J. Malloy, and A.~Scherbina} (2002): \enquote{Differences of
  Opinion and the Cross Section of Stock Returns,} \emph{Journal of Finance}, 57, 2113--2141.

\bibitem[\protect\citeauthoryear{Fan}{Fan}{2026}]{Fan2026}
\textsc{Fan, J.} (2026): \enquote{Information Acquisition and the Value of Public
  Information in Network Games,} working paper, September, SSRN 6718718,\newline \url{https://doi.org/10.2139/ssrn.6718718}.

\bibitem[\protect\citeauthoryear{Fuster, Perez-Truglia, Wiederholt, and Zafar}{Fuster
  et~al.}{2022}]{FusterEtAl2022}
\textsc{Fuster, A., R.~Perez-Truglia, M.~Wiederholt, and B.~Zafar} (2022):
  \enquote{Expectations with Endogenous Information Acquisition: An Experimental
  Investigation,} \emph{Review of Economics and Statistics}, 104, 1059--1078.

\bibitem[\protect\citeauthoryear{Galperti and Trevi{\~n}o}{Galperti and
  Trevi{\~n}o}{2020}]{GalpertiTrevino2020}
\textsc{Galperti, S. and I.~Trevi{\~n}o} (2020): \enquote{Coordination Motives
  and Competition for Attention in Information Markets,} \emph{Journal of
  Economic Theory}, 188, 105039.

\bibitem[\protect\citeauthoryear{Garicano}{Garicano}{2000}]{Garicano2000}
\textsc{Garicano, L.} (2000): \enquote{Hierarchies and the Organization of Knowledge in Production,}
\emph{Journal of Political Economy}, 108, 874--904.

\bibitem[\protect\citeauthoryear{Habermacher}{Habermacher}{2025}]{Habermacher2025}
\textsc{Habermacher, D.} (2025): \enquote{Authority and Specialization Under Informational Interdependence,}
\emph{RAND Journal of Economics}, 56, 562--586.

\bibitem[\protect\citeauthoryear{Harris and Raviv}{Harris and Raviv}{1993}]{HarrisRaviv1993}
\textsc{Harris, M. and A.~Raviv} (1993): \enquote{Differences of Opinion Make a Horse Race,}
  \emph{Review of Financial Studies}, 6, 473--506.

\bibitem[\protect\citeauthoryear{H{\'e}bert and La'O}{H{\'e}bert and
  La'O}{2023}]{HebertLaO2023}
\textsc{H{\'e}bert, B. and J.~La'O} (2023): \enquote{Information Acquisition,
  Efficiency, and Nonfundamental Volatility,} \emph{Journal of Political
  Economy}, 131, 2666--2723.

\bibitem[\protect\citeauthoryear{Hellwig and Veldkamp}{Hellwig and
  Veldkamp}{2009}]{HellwigVeldkamp2009}
\textsc{Hellwig, C. and L.~Veldkamp} (2009): \enquote{Knowing What Others Know:
  Coordination Motives in Information Acquisition,} \emph{Review of Economic
  Studies}, 76, 223--251.

\bibitem[\protect\citeauthoryear{Kandel and Pearson}{Kandel and
  Pearson}{1995}]{KandelPearson1995}
\textsc{Kandel, E. and N.~D. Pearson} (1995): \enquote{Differential Interpretation of
  Public Signals and Trade in Speculative Markets,} \emph{Journal of Political Economy},
  103, 831--872.

\bibitem[\protect\citeauthoryear{Leister}{Leister}{2020}]{Leister2020}
\textsc{Leister, C.~M.} (2020): \enquote{Information Acquisition and Welfare in
  Network Games,} \emph{Games and Economic Behavior}, 122, 453--475.

\bibitem[\protect\citeauthoryear{Ma{\'c}kowiak, Mat{\v{e}}jka, and Wiederholt}{Ma{\'c}kowiak
  et~al.}{2023}]{MackowiakMatejkaWiederholt2023}
\textsc{Ma{\'c}kowiak, B., F.~Mat{\v{e}}jka, and M.~Wiederholt} (2023):
  \enquote{Rational Inattention: A Review,} \emph{Journal of Economic Literature}, 61,
  226--273.

\bibitem[\protect\citeauthoryear{Marschak and Radner}{Marschak and Radner}{1972}]{MarschakRadner1972}
\textsc{Marschak, J. and R.~Radner} (1972): \emph{Economic Theory of Teams}. New Haven: Yale
  University Press.

\bibitem[\protect\citeauthoryear{Monderer and Shapley}{Monderer and Shapley}{1996}]{MondererShapley1996}
\textsc{Monderer, D. and L.~S. Shapley} (1996): \enquote{Potential Games,} \emph{Games and
  Economic Behavior}, 14, 124--143.

\bibitem[\protect\citeauthoryear{Morris and Shin}{Morris and
  Shin}{2002}]{MorrisShin2002}
\textsc{Morris, S. and H.~S. Shin} (2002): \enquote{Social Value of Public
  Information,} \emph{American Economic Review}, 92, 1521--1534.

\bibitem[\protect\citeauthoryear{Myatt and Wallace}{Myatt and
  Wallace}{2012}]{MyattWallace2012}
\textsc{Myatt, D.~P. and C.~Wallace} (2012): \enquote{Endogenous Information
  Acquisition in Coordination Games,} \emph{Review of Economic Studies}, 79,
  340--374.

\bibitem[\protect\citeauthoryear{Myatt and Wallace}{Myatt and
  Wallace}{2014}]{MyattWallace2014}
---\hspace{-.1pt}---\hspace{-.1pt}--- (2014): \enquote{Central Bank Communication
  Design in a Lucas--Phelps Economy,} \emph{Journal of Monetary Economics}, 63,
  64--79.

\bibitem[\protect\citeauthoryear{Myatt and Wallace}{Myatt and
  Wallace}{2019}]{MyattWallace2019}
---\hspace{-.1pt}---\hspace{-.1pt}--- (2019): \enquote{Information Acquisition
  and Use by Networked Players,} \emph{Journal of Economic Theory}, 182,
  360--401.

\bibitem[\protect\citeauthoryear{Nimark and Sundaresan}{Nimark and
  Sundaresan}{2019}]{NimarkSundaresan2019}
\textsc{Nimark, K.~P. and S.~Sundaresan} (2019): \enquote{Inattention and
  Belief Polarization,} \emph{Journal of Economic Theory}, 180, 203--228.

\bibitem[\protect\citeauthoryear{Pavan}{Pavan}{2025}]{Pavan2025}
\textsc{Pavan, A.} (2025): \enquote{Attention, Coordination, and Bounded
  Recall,} \emph{Journal of Economic Theory}, 227, 106013.

\bibitem[\protect\citeauthoryear{Perego and Yuksel}{Perego and Yuksel}{2022}]{PeregoYuksel2022}
\textsc{Perego, J. and S.~Yuksel} (2022): \enquote{Media Competition and Social
  Disagreement,} \emph{Econometrica}, 90, 223--265.

\bibitem[\protect\citeauthoryear{Prat}{Prat}{1996}]{Prat1996}
\textsc{Prat, A.} (1996): \enquote{Shared Knowledge vs Diversified Knowledge in Teams,}
  \emph{Journal of the Japanese and International Economies}, 10, 181--195.

\bibitem[\protect\citeauthoryear{Qu, Williams, Zhao, and Kwasnica}{Qu
  et~al.}{2025}]{QuWilliamsZhaoKwasnica2025}
\textsc{Qu, H., J.~Williams, R.~Zhao, and A.~Kwasnica} (2025):
  \enquote{Coordinated Inattention and Disclosure Complexity,} \emph{Management
  Science}, 71, 1581--1599.

\bibitem[\protect\citeauthoryear{Radner}{Radner}{1962}]{Radner1962}
\textsc{Radner, R.} (1962): \enquote{Team Decision Problems,} \emph{Annals of Mathematical
  Statistics}, 33, 857--881.

\bibitem[\protect\citeauthoryear{Rockafellar and Wets}{Rockafellar and
  Wets}{1998}]{RockafellarWets1998}
\textsc{Rockafellar, R.~T. and R.~J.-B. Wets} (1998): \emph{Variational Analysis}.
  Berlin: Springer.

\bibitem[\protect\citeauthoryear{Sun}{Sun}{2006}]{Sun2006}
\textsc{Sun, Y.} (2006): \enquote{The Exact Law of Large Numbers via Fubini
  Extension and Characterization of Insurable Risks,} \emph{Journal of Economic
  Theory}, 126, 31--69.

\bibitem[\protect\citeauthoryear{Sun and Zhang}{Sun and Zhang}{2009}]{SunZhang2009}
\textsc{Sun, Y. and Y.~Zhang} (2009): \enquote{Individual Risk and Lebesgue Extension
  without Aggregate Uncertainty,} \emph{Journal of Economic Theory}, 144, 432--443.

\bibitem[\protect\citeauthoryear{Ui}{Ui}{2009}]{Ui2009}
\textsc{Ui, T.} (2009): \enquote{Bayesian Potentials and Information Structures: Team
  Decision Problems Revisited,} \emph{International Journal of Economic Theory}, 5, 271--291.

\bibitem[\protect\citeauthoryear{Van~Nieuwerburgh and Veldkamp}{Van~Nieuwerburgh
  and Veldkamp}{2010}]{VanNieuwerburghVeldkamp2010}
\textsc{Van~Nieuwerburgh, S. and L.~Veldkamp} (2010): \enquote{Information
  Acquisition and Under-Diversification,} \emph{Review of Economic Studies}, 77,
  779--805.

\end{thebibliography}
\end{document}